%% file: paper.tex
\documentclass{aa}  

\usepackage{graphicx}
\usepackage{txfonts}
\usepackage[dvipsnames]{xcolor}
\usepackage[breaklinks, colorlinks, citecolor=Cerulean]{hyperref}
\usepackage{color}
\newcommand{\SII}{[S~{\sc ii}]}
\newcommand{\SIII}{[S~{\sc iii}]}
\newcommand{\OIII}{[O~{\sc iii}]}
\newcommand{\OII}{[O~{\sc ii}]}
\newcommand{\NII}{[N~{\sc ii}]}
\newcommand{\HII}{H~{\sc ii}}
\newcommand{\HeI}{He~{\sc i}}
\newcommand{\HeII}{He~{\sc ii}}
\newcommand{\HI}{H~{\sc i}}
\newcommand{\Ha}{H$\alpha$}
\newcommand{\Hb}{H$\beta$}
\newcommand{\teoiii}{T_e(\text{O\ \textsc{iii}})}

\newcommand{\tesiii}{T_e(\text{S\ \textsc{iii}})}
\newcommand{\tenii}{T_e(\text{N\ \textsc{ii}})}
\newcommand{\nesii}{n_e(\text{S\ \textsc{ii}})}
\newcommand{\neoii}{n_e(\text{O\ \textsc{ii}})}
\newcommand{\kms}{\,\mbox{km}\,\mbox{s}^{-1}}
\newcommand{\ergs}{\,\mbox{erg}\,\mbox{s}^{-1}}

\newcommand{\SIIHa}{[S~{\sc ii}]/H$\alpha$}
\newcommand{\NIIHa}{[N~{\sc ii}]/H$\alpha$}
\newcommand{\OIIIHb}{[O~{\sc iii}]/H$\beta$}

\newcommand{\be}{\begin{equation}}
\newcommand{\ee}{\end{equation}}

\def\revone{}%\textbf}
\def\revtwo{}
\begin{document}

%%%%%%%%%%%%%%%%%%%%%%%%%%%%%%%%%%%%%%%%%%%%%%%%%%%%%%%%%%%%%%%%%%%%%%%%%%%

\title{SDSS-V LVM: Mapping chemical abundances, ionization, and kinematics of the Wolf-Rayet bubbles S~308 and NGC~3199}

\titlerunning{Wolf-Rayet bubbles S~308 and NGC~3199}

% \subtitle{}

\include{authors}

\date{\today} %Received AAAAAA BB, 2026; accepted XXXXX YY, 2026}

% \abstract{}{}{}{}{} 
% 5 {} token are mandatory

\abstract{Wolf--Rayet (WR) stars inject substantial amounts of mechanical energy and chemically processed material into the interstellar medium (ISM) through their
powerful stellar winds. Understanding how these materials propagate into the
ISM requires spatially resolved integral-field studies of the physical and
chemical properties of WR nebulae, which remain scarce. We present
optical integral-field observations from the SDSS-V Local Volume Mapper (LVM)
covering the full extent of the Galactic WR bubbles S\,308 and NGC\,3199,
surrounding WR\,6 and WR\,18, respectively. 
Their integrated spectra exhibit different degrees of N/O enhancement: strong and localized in S\,308, but mild in NGC\,3199. 
The spatially
resolved observations enable us to map weak auroral and other diagnostic
emission lines across the nebulae, revealing substantial inhomogeneities in the
electron temperature and chemical abundances. The regions of highest electron
temperature spatially coincide with the brightest soft X-ray emission. Localized N/O enhancements and corresponding O/H variations indicate inhomogeneous mixing of stellar ejecta with the surrounding ISM, with different mixing degrees in the two nebulae. In the bright limb of S\,308, the excess nitrogen exceeds the amount released by WR\,6 during its WR phase, suggesting an additional contribution from an earlier evolutionary stage. Our kinematic analysis reveals
expanding shells in both nebulae and a coherent blue-shifted arc along the
bright rim of NGC\,3199, which we attribute to the interaction of the stellar wind with a pre-existing inhomogeneous medium. 
We derive a relatively low coupling efficiency of up to $\sim15-20\%$ between the mechanical energy
injected by the WR winds and the kinetic energy of the expanding bubbles,
broadly consistent with measurements and numerical predictions for extragalactic
superbubbles. These resolved Galactic WR nebulae provide a local benchmark for
interpreting unresolved chemical and dynamical signatures of massive-star feedback in external galaxies, emphasizing the need for larger samples of spatially resolved WR nebulae.}
 
   \keywords{Stars: Wolf-Rayet -- ISM: bubbles -- ISM: abundances -- ISM: kinematics and dynamics -- Stars: individual: WR~6, WR~18 -- ISM: individual objects: S~308, NGC~3199
             \vspace{-10pt}  }

   \maketitle
   \nolinenumbers
%-------------------------------------------------------------------
\section{Introduction}

Wolf-Rayet (WR) stars are a short-lived evolutionary stage of some very massive stars, preceding the supernova explosion \cite[see][for a review]{Crowther2007}. Due to the very high energetics of the WR stars (in particular, their high luminosity and mass loss through the wind; see e.g. \citealt{Hamann2006}), they can have a significant impact onto the structure and kinematics of the surrounding interstellar medium (ISM). Through stellar winds, ionizing photons, and eventual supernova explosions, they inject momentum, energy, and freshly processed material into the ISM, thus shaping the structure of the \HII\ region, powering hot wind-blown bubbles, and contributing to the chemical and energetic budget of star-forming regions and galaxies \citep[e.g.][]{Kehrig2013, Sokal2016, Ramachandran2019}.

WR stars can contribute significantly to the chemical enrichment of galaxies \citep[e.g.][]{Maeder1992, Dray2003}. 
Spectroscopic observation of the nebulae around WR stars in our Galaxy \citep[e.g.][]{Esteban1992, Esteban2016, Stock2011, Stock2014} and Local Group galaxies \citep[e.g.][]{Naze2003} typically reveal their nitrogen and helium overabundance and, in some cases, underabundance of oxygen, compared to normal \HII\ regions around OB stars. At large scales in more distant galaxies, an elevated N/O is often observed in WR galaxies relative to non-WR galaxies, which is often interpreted as a consequence of a rapid enrichment of the ISM from WR winds \citep{Brinchmann2008, James2009, Miralles-Caballero2016, Liang2020, Pruijt2025}. Elevated N/O was also measured in some high-z systems, and presence of WR stars there is considered as one of the possible explanations \citep[e.g.][]{Cameron2023, Senchyna2024}. Meanwhile, clear signatures of localized ISM pollution associated with individual WR stars are scarce \citep[e.g.][]{Walsh1989, Lopez-Sanchez2011, Perez-Montero2013, Yarovova2023}. Nebular emission from the immediate surroundings of the WR stars is usually very localized, and often the emission of the \HII\ region around the cluster or association where the star was born has significantly larger spatial extent.  Therefore, the emission of WR star ejecta easily dilutes in non-resolved studies \citep[e.g.][]{Kehrig2013, Gonzalez-Tora2025}.

Nebulae around WR stars in our Galaxy provide a unique laboratory to study mixing of the ejected stellar material into the ISM. During their evolution off the Main Sequence, WR stars can pass through the Red Supergiant (RSG) or Luminous Blue Variable (LBV) phases, characterized by slow, dense winds. The much faster WR wind then interacts with pre-shaped circumstellar medium, consisting of these stellar ejecta and swept-up surrounding ISM, producing the ring-nebulae around WR stars visible in optical line emission \citep{Garcia-Segura1996a, Freyer2006, Toala2011, Hung2021}. Sub-parsec resolution, most easily accessible in our Galaxy, allows for resolving structures and measuring physical and dynamical properties of the gas in the stellar ejecta or swept-up shells \citep[e.g.][]{Chu1981, Esteban2016}. At the same time, such nearby objects have large angular sizes on the sky, making them challenging to observe with existing spectral instruments. 

The morphology and ionization structure of the nebulae around WR stars can be characterized from wide field-of-view images in the infrared bands and strong emission lines in the optical range \citep[e.g.][]{Chu1991, Gruendl2000, Toala2015, Hung2021, Tuquet2024, Fesen2025}. 
In the meantime, existing spectral studies typically rely on observations that probe only a tiny fraction of a nebula and thus cannot provide a detailed characterization of chemical and thermal variations. Such studies \citep[e.g.][]{Vilchez1991, Esteban1992, Esteban2016, Stock2011, Fernandez-Martin2012, Reyes-Perez2015} reveal a mixed picture: some WR nebulae show a clear nitrogen and helium enrichment consistent with CNO-processed material, while others have abundances close to local ISM values, implying a strong dilution and mixing with swept-up material. In general, chemical enrichment can be highly localized (in clumps or filaments) and sensitive to the amount of swept-up ISM and to the evolutionary stage of the WR bubble. This is consistent with X-ray spectral observations, existing for a handful WR nebulae, that reveal hints of nitrogen overabundance and temperature variations, and imply that the mixing of material is not equally efficient in all directions \citep[e.g.][]{Chu2003,Toala2012a,Toala2015_NGC2359,Toala2016}. However, the observed variations between the sparsely covered regions could also be explained solely by the local differences in ionization conditions in chemically homogeneous nebulae \citep[e.g.,][]{Reyes-Perez2015}. Mapping the temperature, chemical, and ionization structures within the entire WR nebulae and their surroundings is essential to characterize the temperature, density, and chemical inhomogeneities in WR nebulae, and the mixing of the metals ejected by WR star with the ISM. In particular, measurement of the chemical inhomogeneities of well-resolved Galactic WR nebulae is a key to understanding how `local' the WR pollution is, which is in turn essential for interpreting the extragalactic observations and informing chemical evolution models.

The development of the Local Volume Mapper Instrument \citep[LVM-I;][]{Konidaris2024} with an ultra-wide $\sim30$-arcmin field-of-view integral-field unit (IFU) enabled 2D spectroscopic mapping of very extended Galactic nebulae on the sky \citep{Kreckel2024, Kreckel2026, Sarbadhicary2026, Sattler2026, Villa-Durango2025, Singh2026, Orozco-Duarte2026}. The LVM-I instrument was developed specifically to conduct the SDSS-V Local Volume Mapper (LVM) survey, targeting the southern part of the Galactic plane as one of the first priority objects \citep{Drory2024, Blanc2026, Kollmeier2026}. 
Two well-known WR bubbles, S~308 and NGC~3199, are the only Galactic WR nebulae that can be easily accessed and densely sampled with LVM-I and that do not overlap significantly with the associated or background/foreground \HII\ regions\footnote{One additional resolved nebula around WR~128 located at the border of the LVM-accessible area was observed recently during the internal `open tile' call and will be presented elsewhere (Liang et al., in prep.)}. This is essential for isolating the effects of the WR stars on the ISM.

Both S~308 and NGC~3199 were observed with LVM during its commissioning as early science targets. In addition, NGC~3199 is also re-observed in the course of the LVM survey. 
Previous studies performed spectral observations of only tiny localized parts of these nebulae, often corresponding to the bright and dense clumps. In this paper, we present the first complete resolved 2D mapping of ionization structure, metal distribution, and ionized gas kinematics across S~308 and NGC~3199.
We provide an overview of these objects below in Section \ref{sec:intro:objects}. The details of the observations, data reduction, and analysis are given in Section~\ref{sec:obs_and_red}. The measurements obtained from the observations are provided in Section~\ref{sec:results}, which includes description of the observed ionization structure, ionized gas kinematics, and the physical conditions and chemical abundances (Sections \ref{sec:ionization}--\ref{sec:abund}, respectively). We discuss the results in Section~\ref{sec:disc}, focusing on the localized chemical and temperature inhomogeneities, revisiting the runaway status of the WR stars, evaluating coupling efficiency of mechanical stellar feedback, and putting the LVM observations of the Galactic WR nebulae into the extragalactic context. The results are summarized in Section~\ref{sec:summary}.

\section{Overview of the S~308 and NGC~3199 and their central WR stars}
\label{sec:intro:objects}

S~308 \citep{Sharpless1959}, also known as the Dolphin Nebula, and NGC~3199 \citep{Herschel1847} -- the Banana Nebula -- are among the first discovered and described Galactic ring nebulae around WR stars \citep[e.g.][]{Johnson1965, Crampton1971, Lozinskaya1981, Chu1981}. Both S~308 and NGC 3199 became benchmark WR ring nebulae in the Galactic context: nearby, relatively bright, and morphologically distinct objects that illustrate the impact of WR winds on the ISM. The central stars (WR~6 and WR~18) of both nebulae are classified as \revone{the WR stars of the nitrogen sequence (i.e. the WN subclass), namely} WN4 stars \citep{Hamann2006, Hamann2019, Lefever2026}. 
WR~6 might have a relatively low-mass companion ($3-5 M_\odot$;  \citealt{Firmani1980, Koenigsberger2020, Dsilva2022}), although the other works interpret the same signatures as resulting from co-rotating interaction regions \cite[e.g.][]{Barclay2024, Moffat2026}. WR~18 appears to be a single WR star \citep{Hamann2019, Deshmukh2024}. Table~\ref{tab:props} lists main properties of the stars and their nebulae, including galactic coordinates ($l$, $b$), distance to the objects $D$, stellar wind properties (the wind mass-loss rate, $\dot{M}_w$, and the terminal wind velocity, $\varv_\infty$), stellar masses ($M_*$) and effective temperatures ($T_*$) -- all taken from the literature. The galactocentric distances ($D_G$), circularized radii ($R_{circ}$) and expansion velocities ($V_{exp}$) of the nebulae are derived further in this paper.

\begin{table}
\caption{Properties of the WR nebulae and their central stars}

\centering
{
    \begin{small}
    \begin{tabular}{ccc}
    \hline
         Property & S~308 & NGC~3199 \\
        \hline
         Central star & WR~6 (EZ~CMa) &WR~18 \\
         $l$ [deg]$^{a}$ & 234.7568 & 283.5747 \\
         $b$ [deg]$^{a}$ & -10.083 & -0.966 \\
         $D$ [kpc]$^b$ & $1.51\pm0.09$ & $3.13\pm0.10$ \\
         $M_*$ [$M_\odot$]$^c$ & $10.3\pm0.27$ & $22.3\pm3.39$ \\
         $T_*$ [kK]$^c$ & $143\pm1.6$ & $140\pm1.6$ \\ 
         $\varv_\infty$ [$\kms$]$^c$ & $1759\pm179$ & $1603\pm216$ \\
         $\log(\dot{M}_\text{w})$ [$M_\odot~{\rm yr^{-1}}$]$^c$ & $-5.10\pm0.09$ & $-4.70\pm0.12$ \\
         $D_G$ [kpc]$^d$ & 9.1 &8.0 \\
         $R_{circ}$ [pc]$^d$ & 8.5 & 9.4 \\ 
         $V_{exp}$ [$\kms$]$^d$ & $55-65$ & $30-50$ \\
    
        \hline
    \end{tabular}
    \end{small}
    }
\begin{footnotesize}
References: 
$^{a}$\cite{Gaiadr3}; \\
$^{b}$\cite{Bailer-Jones2021};  
$^{c}$\cite{Lefever2026}; 
$^{d}$ this work
\end{footnotesize}
\label{tab:props}
\end{table}

\begin{figure*}
    \centering
    \includegraphics[width=0.47\linewidth]{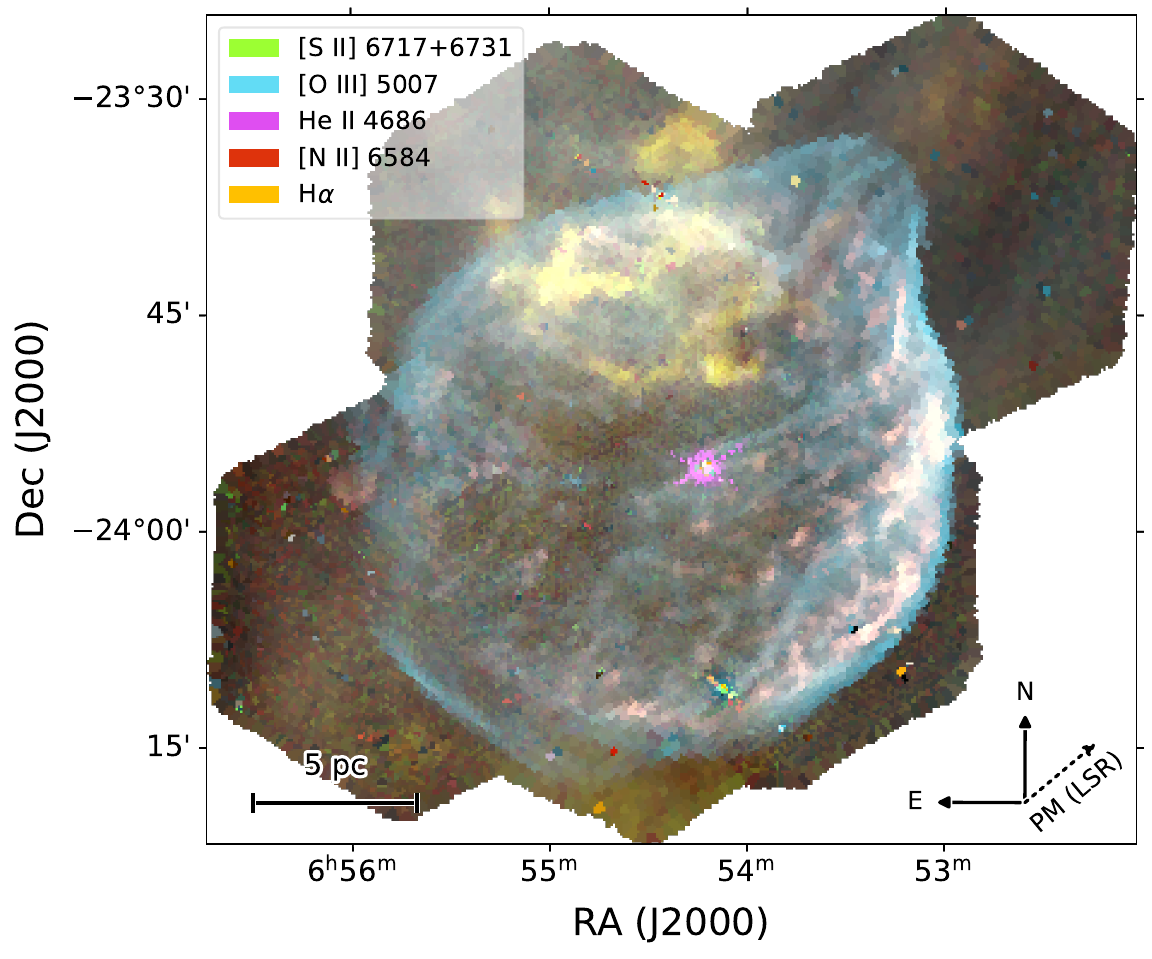}
    \includegraphics[width=0.42\linewidth]{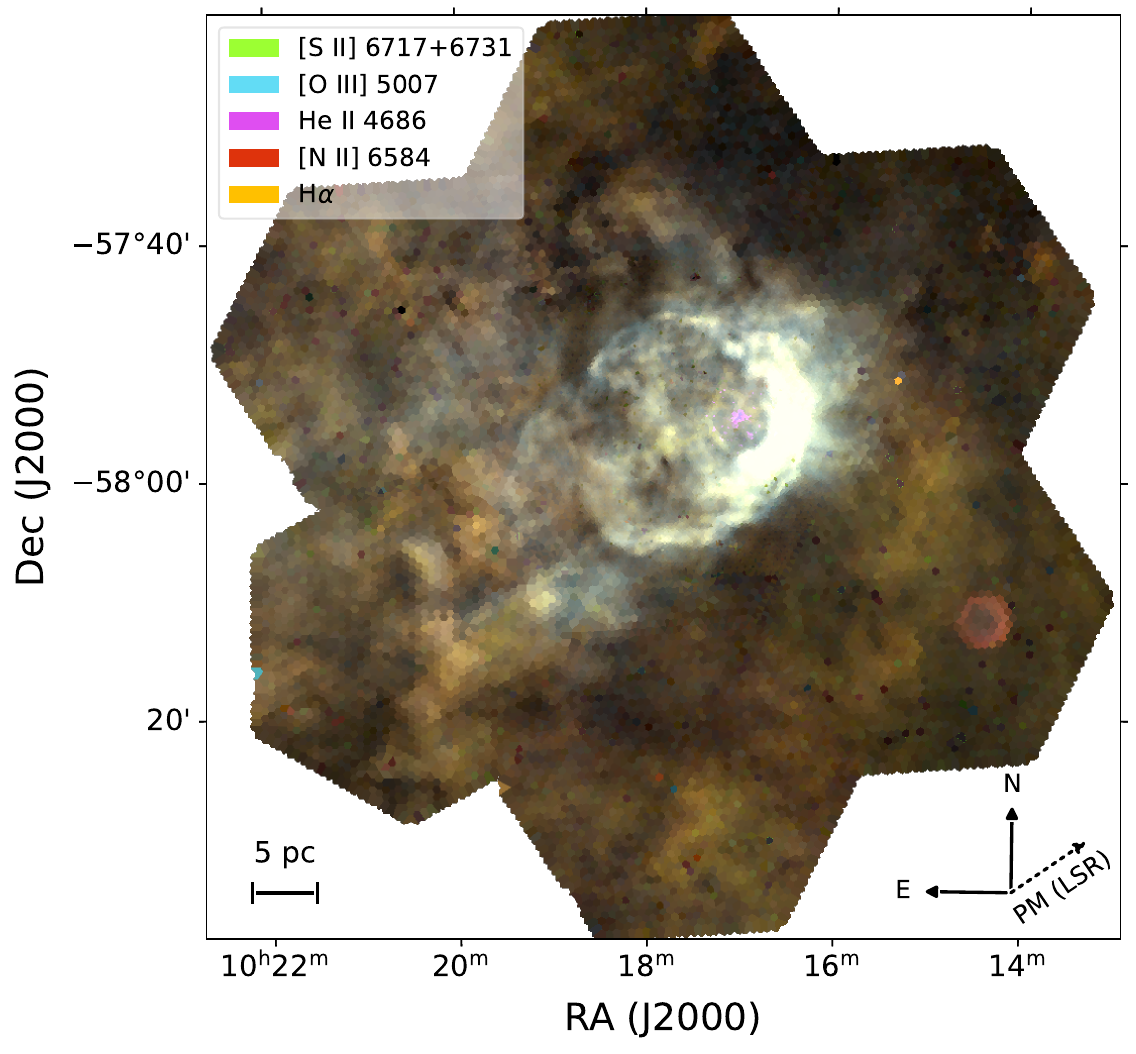}
    \caption{Multicolor LVM view on the \revone{S~308} (left) and NGC~3199 (right). The images combine emission maps in \Ha, \OIII, \NII, \SII, and \HeII\, emission lines, as reflected in the legend, \revone{provided in arbitrary flux units in asinh scale to enhance the nebular features. Dashed arrows indicate directions of the WR stars' proper motion from \textit{Gaia}~DR3 (not corrected for Galactic rotation; see details in Sec.~\ref{sec:disc:runaway}).}}
    \label{fig:color}
\end{figure*}

\begin{figure*}
    \centering
    \includegraphics[width=1.0\linewidth]{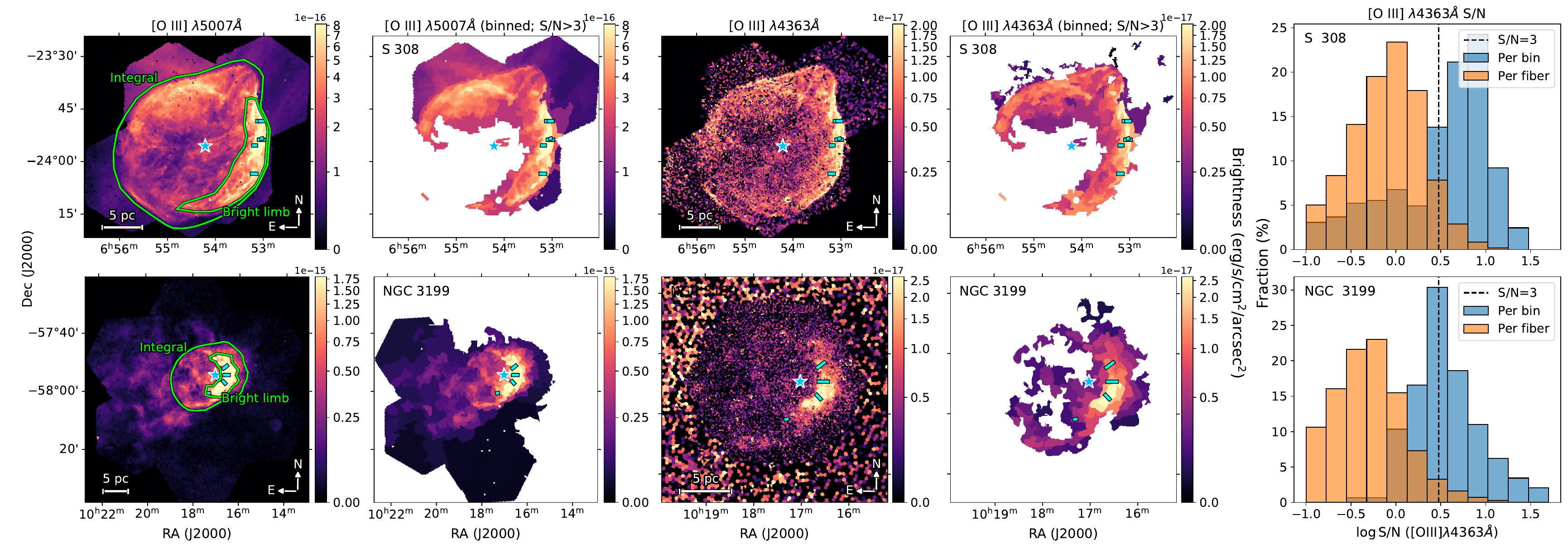}
    \caption{\OIII\ $\lambda5007$~\AA\ and $\lambda4363$~\AA\ maps for S~308 (top) and NGC~3199 (bottom) at the original scale and recovered from the bins obtained as results of \texttt{contbin} run \revone{(see Sec.~\ref{sec:red:specific})}. Histograms in the right panels show distribution of $S/N$ in \OIII\ $\lambda4363$~\AA\ line in the original fibers (orange color) and binned spectra (blue colors). Blue star sign shows the location of the WR~stars. Green contours show the areas where integrated spectra for entire nebulae and their brightest limbs are extracted. \revone{Cyan} straight lines show the localization of the slits during the previous spectral observations from the literature \citep{Esteban1992, Stock2011, Esteban2016}. \revone{Note that the lines are typically thicker than the width of the slits used there.} We compare our and these literature results in Appendix~\ref{app:comp_lit}.}
    \label{fig:o3maps_bins}
\end{figure*}

The morphologies of both S~308 and NGC~3199 were previously studied in strong optical emission lines based on narrow-band imaging observations \citep{Deharveng1974, Chu1982b, Whitehead1988, Miller1993, Gruendl2000, Chu2003, Toala2017} and in IR bands \citep{Mathis1992, Toala2015, Gvaramadze2020}. Fig.~\ref{fig:color} shows images of both nebulae created from our LVM observations, where magenta color (corresponding to \HeII\ $\lambda4686$~\AA\  emission) traces the position of the WR stars, shown also explicitly in Fig.~\ref{fig:o3maps_bins}. Both nebulae appear as asymmetric bubbles surrounding central WR stars, with clearly identifiable filamentary and clumpy structures superposed on the large-scale shells. The nearly spherical morphology of S~308 and the limb-brightened optical shell are consistent with an evolved wind bubble where the WR wind has nearly isotropically swept up the surrounding medium, while the pronounced asymmetry of NGC 3199 is explained by interaction with an inhomogeneous ISM, or by a star's motion through the ISM \citep[see, e.g.,][]{Dyson1989}. Overall, the appearance of both nebulae is consistent with the predictions from hydrodynamic simulations assuming the central stars have gone through an RSG phase, and the high-momentum WR wind is now interacting with the shells formed by a earlier higher-density RSG wind \citep{Garcia-Segura1996a, Toala2011, Dwarkadas2023}.

The asymmetrical appearance of WR nebulae is often explained by the motion of the ionizing WR stars through the ISM, even though the corresponding bow-shocks are typically faint and not detected \citep{Meyer2020}. S~308 nebula and WR~6 are located at $\sim 260$~pc from the Galactic plane, which makes WR~6 a candidate runaway star \citep{Firmani1980}, although this scenario was challenged by \citet{Chu1982a} because of the central position of the WR~6 within the bubble. Measurements of the proper motions from \textit{Hipparcos} and later \textit{Gaia} DR2 data by \citet{Moffat1998} and \citet{Gvaramadze2020} confirmed that the star is moving westward towards the bright edge of the \revone{S~308} nebula, although the exact direction differ substantially between these measurements. Given the nearly circular shape of the \revone{S~308} nebula, \citet{Gvaramadze2020} argued that it is co-moving with WR~6 and calculated the total space velocity of $\upsilon_{*} \sim 38.1^{+9.0}_{-6.5} \kms$, which is consistent with the scenario that this is a runaway star.

WR~18 has also been considered a runaway star for a long time due to the crescent-like appearance of the NGC~3199 nebula, which resembles a bow shock. \citet{Dyson1989} showed that the shape of the nebula and the location of the star close to the brightest part of the nebula can be explained if WR~18 is moving with $\upsilon_{*} \sim 60 \kms$ towards it. Direct Hipparcos measurements of proper motion \citep{Perryman1997} reveal a velocity close to this, but directed almost orthogonally from the brightest part of the nebula, raising a question about the runaway status of the WR~18 star \citep{Marston2001}. From further measurements based on \textit{Gaia} DR1, \citet{Toala2017} argued that proper motion of WR~18 is insufficient to produce a classical bow shock, and the asymmetric shape instead likely reflects ambient density gradients shaped before the WR phase. Therefore, it remains debatable whether WR~18 (and WR~6 as well) is a runaway star. 
We reconsider the runaway status of both WR~18 and WR~6 in this paper based on the LVM data and updated \textit{Gaia} DR3 proper motions and distances (see Sec.~\ref{sec:disc:runaway}).

S~308 and NGC~3199 are among the only four WR nebulae where diffuse X-ray emission has been detected so far \footnote{Two other nebulae are NGC~2359 and NGC~6888 around WR~7 and WR~136, respectively} \citep[e.g.][]{Chu2003, Wrigge2005, Zhekov2014, Toala2012a, Toala2016, Toala2017, Camilloni2024}. XMM-Newton and eRosita observations show soft, limb-brightened X-ray emission confined within the optical shell with characteristic plasma temperatures of $\sim1.1-1.2\times10^6$~K for the dominating component and signatures for nitrogen enhancement \citep{Toala2012a, Toala2017, Camilloni2024}. These measurements suggest that shocked WR-wind is mixed with the swept-up nebular material. Metal abundance variations across NGC~3199 from X-ray observations are reported by \citet{Toala2017}, with a lower plasma temperature in its Eastern region and nitrogen enrichment close to the western arc, suggesting spatially variable mixing of the stellar wind with ISM.

Both S~308 and NGC~3199 nebulae have long been considered to contain material ejected by their central stars during pre-WR evolutionary phases, mixed to varying degrees with swept-up interstellar gas \citep[e.g.][]{Lozinskaya1983, Chu1991, Marston2001, Stock2010}. In this scenario, supported by X-ray observations mentioned above, the fast WR wind expands into slower material expelled during the RSG stage while simultaneously sweeping up ambient ISM, producing a chemically and physically stratified shell. However, the relative contributions of stellar ejecta and swept-up ISM remain a matter of debate and appear to differ between objects and even between regions within a single nebula.

Existing slit spectroscopy of tiny, usually bright, apertures (straight green lines in Fig.~\ref{fig:o3maps_bins}, see also Appendix~\ref{app:comp_lit}) already suggested different mixing states. S 308 shows N (and He) enhancement, but published 
$\rm 12+log(O/H)$ and $\rm \log(N/O)$ vary by $\sim0.5$~dex between measurements \citep{Esteban1992, Esteban2016, Stock2014}. In contrast, NGC 3199 exhibits $\rm 12+log(O/H)$ and $\rm \log(N/O)$ close to Galactic \HII\ regions at similar $D_G$ \citep{Kwitter1984, Whitehead1988, Esteban1992, Stock2011}.  X-ray spectroscopy of both nebulae indicates N-rich shocked wind mixed unevenly with swept-up gas \citep{Toala2012a, Toala2017, Camilloni2024}. The LVM observations are designed to test whether those differences reflect chemical inhomogeneities or ionization structure.

%--------------------------------------------------------------------
\section{Observations and data processing}
\label{sec:obs_and_red}

\subsection{Observations}
\label{sec:obs}

The observations of the studied WR nebulae were carried out at the Las Campanas Observatory (LCO) with the LVM-I during its commissioning and early science period, from September to December 2023. The LVM-I consists of the four 16 cm telescopes \citep{Herbst2024} equipped with a wide-field ($\sim 30$ arcmin) hexagonal integral field unit (IFU), which is connected by bundles of 1801 \revone{fibers} with three DESI spectrographs. Each spectrograph covers spectral range $3700-9800$~\AA\ with resolution $R \sim 4000$ at \Ha. \revone{The angular resolution of a single exposure is set by the fiber size, which is 35.3~arcsec.
}. Only one of the four telescopes observes science fields, while the other telescopes simultaneously obtain spectra of pre-selected standard stars and two dark sky fields. The description of the LVM-I parameters, the SDSS-V LVM survey goals and observational strategy is provided in \citet{Drory2024, Kollmeier2026}, while the technical description of LVM-I is published by \cite{Konidaris2024}. The evaluation of the technical characteristics of LVM \revone{is provided in \citet{Blanc2026}}.

For S~308 and NGC~3199, we aimed to obtain much deeper data than in the survey to map the faint auroral \OIII\ $\lambda$4363~\AA\ line, which is a tracer of the electron temperature, across the entire extent of the nebulae. 
The final dataset for S~308 consist of  $21 \times 900$\,s exposures for S\,308, distributed over six
overlapping fields (Fig.~\ref{fig:footprints}), and $28 \times 900$\,s for
NGC\,3199, six of which cover the surrounding ISM. The tiling and dithering are
detailed in Appendix~\ref{app:obslog}.

\subsection{General data reduction and analysis}
\label{sec:reduction}

Data reduction of each exposure was performed with the LVM data reduction pipeline\footnote{\url{https://github.com/sdss/lvmdrp}} (DRP; Mej\'ia-Narv\'aez et al. in prep, see also \citealt{Drory2024, Sanchez2025}). The DRP extracts and calibrates spectra from individual fibers, removes instrumental signatures from the data, and produces wavelength- and flux calibrated row-stacked spectra (RSS). For the flux calibration, up to twelve pre-selected `standard' stars were observed by one of the telescopes simultaneously with the science observations. Sky subtraction was performed by modeling and extrapolating the simultaneous observations of the two sky fields to the science field. In the end, for each exposure, the DRP produces a reduced RSS fits file containing spectra and uncertainties for each fiber. The analysis presented here relies on the version 1.2.1 of the DRP \revone{-- the current working version}. 

The DRP provides two flux-calibration methods, based either on model fits to the
observed standard stars (`MOD') or on an average sensitivity curve anchored to
bright, isolated field stars (`SCI'); both will be described by Mejía-Narváez et al. (in prep.) and Egorova et al. (in prep.). We adopt \revone{the default `MOD'
calibration} for S\,308 and `SCI' for NGC\,3199, for which it matches the flux levels between the early-science and survey tiles noticeably better. 
Our results rest almost entirely on line ratios and are therefore insensitive to the absolute flux calibration.

The individual RSS files (DRP output) were combined into a single RSS for each object, containing information about fiber positions on the sky, as well as the corresponding calibrated spectra, associated errors, and line spread function (LSF) distribution for each fiber. The wavelength offsets arising from possible differences in the heliocentric correction among individual exposures were removed by interpolating the spectra onto a common wavelength grid. The fiber spectra, whose positions differed by less than 1~arcsec (roughly corresponding the average seeing), were stacked together using sigma-clipping rejection (with threshold $\sigma=2.5$) to increase signal-to-noise ratio (S/N). The remaining fibers were considered as independent, even if they partly overlap due to dithering or offsets between exposures. 

The resulting combined RSS files were analyzed with the LVM Data analysis pipeline\footnote{\url{https://github.com/sdss/lvmdap}} \citep[DAP; ][]{Sanchez2025}, version 1.1.0\revone{, used for the internal data release v1.2.1}. It fits the `resolved stellar population' (RSP) templates and single-component Gaussians to the spectra from each fiber. We used the default input RSP model grid, constructed from the MaStar empirical stellar library \citep{Yan2019}. In this paper, we considered only information about emission lines. From the DAP fit, we obtained fluxes and associated uncertainties, heliocentric line-of-sight velocity, and velocity dispersion in emission lines across all individual fibers. The DAP yields two sets of flux measurements: parametric (i.e., results of the Gaussian fit) and non-parametric (\revone{moment 0} for each line in the star-subtracted spectrum), which typically agree well with each other \citep{Sanchez2025}. However, parametric measurements are not accessible in the current DAP version for some of the faint emission lines (such as auroral lines) critical for the analysis in this paper, while non-parametric measurements suffer more from local artifacts or blending. We thus subtracted the best-fit RSP model from the observed spectra and fitted single-component Gaussians to measure all the emission lines with the routines described in the following subsection. The fluxes obtained are generally in a good agreement with those provided by the DAP.

\subsection{Additional data processing steps}
\label{sec:red:specific}

In addition to the standard DRP and DAP processing of the combined RSS spectra, we performed a dedicated analysis, including a two-component Gaussian fitting procedure, constructing the adaptive bins and integrating spectra within the apertures of these bins. All routines used for analysis, including stacking RSS spectra, defining a binning scheme to increase S/N, integrating spectra within apertures or adaptive bins, running DAP on the RSS files or on the extracted and binned spectra, performing Gaussian fitting on the RSP-subtracted spectra, and producing the maps, are contained in the bespoke Python scripts\footnote{\url{https://github.com/oegorov/LVM_scripts}}.

To construct the maps from our per-fiber measurements, we used the code that reprojects the measured parameters onto a regular grid by averaging the uncertainty-weighted measurements (line fluxes, velocities, abundances etc.) in individual fibers using Shepard's interpolation (similarly to \citealt{Sanchez2012})\footnote{See a detailed discussion on the applicability of the similar approach to LVM data for creating data cubes in \citet{Ibarra-Medel2026}}. The resulting maps in different emission lines are presented in Appendix~\ref{app:maps}. The maps were interpolated onto the regular 5 and 10 arcsec grids for NGC~3199 and S~308, respectively, with a better resolution of the former because of dithered observation that led to better spatial sampling. We note that the interpolated maps are used here mostly for visualization, while all analysis is completed on the level of individual fibers or bins.

Mapping electron temperature and chemical abundances across the nebulae require measuring faint auroral lines, in particular -- \OIII\ $\lambda4363$~\AA. The data obtained are already deep enough to detect this line with $S/N>3$ in 728 fibers for S~308 and 495 fibers for NGC~3199 (out of 15720 and 25422 unique, but partially overlapping fibers, respectively). However, in order to increase the S/N and better trace the spatial distribution of the physical and chemical properties, we applied the adaptive binning to the RSS data. The widely used for galaxies stellar population Voronoi binning scheme \citep[e.g.][]{Cappellari2004} 
 is not well suited to a nebula
with steeply varying ionization, since a single bin may then mix regions of
very different line ratios. We instead use the contour-binning technique of
\citet{Sanders2006}, which preserves both spectral and spatial information. 
As input, we used the maps of the fluxes and associated errors for the \OIII\ $\lambda5007$~\AA\ strong emission line, which is a hundred times brighter than the targeted auroral \OIII\ $\lambda4363$~\AA\ line and trace roughly the same ionization conditions within the nebula \citep[e.g.][]{Osterbrock2006}. We found empirically that requiring minimal S/N=60 (for S308) and 90 (for NGC 3199) in \OIII\ $\lambda5007$\AA\ line per bin leads to reasonably-sized bins avoiding steep changes of the ionization structure within them and still ensuring substantial increase in S/N in \OIII\ $\lambda4363$\AA.  
We ran the \texttt{contbin} package \citep{Sanders2006} with
\texttt{smoothsn}\,=\,20 and \texttt{constrainval}\,=\,1.5, obtaining 402 and
148 bins for S\,308 and NGC\,3199. The algorithm is sensitive to these
parameters, but the exact binning is not critical here, since we only require
bins that preserve the ionization conditions while raising the S/N.

For each bin, we selected all the spectra from the fibers whose centers fall in the derived borders, and integrated them weighted by their effective area (accounting for overlaps by assigning shared pixels fractionally) normalized by the total fiber area. To prevent the artificial broadening of the lines (and thus decreasing of S/N) due to velocity differences within the bin, we shifted all the initial spectra to the average heliocentric velocity for that bin (in \OIII\ $\lambda$5007\AA\, and \Ha, as the brightest lines for S~308 and NGC~3199, respectively) before combining them. The combined spectra were analyzed with the DAP and subsequent Gaussian fitting of the RSP-subtracted spectra as described above. The resulting spectra demonstrate a substantial increase in S/N of \OIII\ $\lambda$4363 \AA\, line (see histograms in Fig.~\ref{fig:o3maps_bins})

In the following, we consider the measurements obtained from individual fibers, from bins, or from integrated spectra over the large areas. As a rule of thumb, we use per-fiber measurements for the analysis of the ionization structure or gas kinematics, where only strong lines are involved. Chemical abundances and physical conditions involve faint auroral lines and are thus analyzed based on the binned data. The integrated spectra are used only where it is mentioned directly. All integrated spectra are obtained in the same way as described above (i.e. after correcting the initial spectra for the velocity offsets and weighting them by overlap fraction). 

Our objects are embedded in the extended diffuse ionized gas (DIG), which substantially contaminates the measurements in bins or apertures with low contrast over the background. This is particularly significant for the relatively faint region S308, for which accounting for DIG contamination considerably changes the measured line ratios and, therefore, derived physical properties. We derived the local DIG spectrum for each nebula as the median over the fibers outside its borders, excluding the $\sim60$\% brightest of them. To produce DIG-corrected spectra, we subtract this median spectrum from each fiber before integration in apertures or bins. In the following, we consider the observed  spectra for per-fiber analysis where DIG contamination is not critical, and DIG-corrected spectra for all analysis involving integrated spectra in apertures or bins. Evaluation of the DIG subtraction effect on the measurements is provided in Appendix~\ref{app:dig}.

\section{Results of observations}
\label{sec:results}

\subsection{Ionization structure and integral spectra}
\label{sec:ionization}

\subsubsection{Ionization structure}

The color images reconstructed from the LVM data (Fig.~\ref{fig:color}), as well as the images in individual emission lines (see Appendix~\ref{app:maps}, Figs.~\ref{fig:app:maps_s308}, \ref{fig:app:maps_ngc3199}) show that the ionization structures of the two nebulae in this study are substantially different. 
S~308 exhibits a well-defined bubble shape that is particularly clearly visible in Balmer lines and collision-excited emission lines corresponding to high-excitation ions (such as \OIII\ $\lambda$5007\AA, \SIII\ $\lambda$9069, 9532\AA, [Ne~\textsc{iii}]\ $\lambda$3869\AA, [Ar~\textsc{iii}]\ $\lambda$7136\AA). The western part of the bubble also exhibits weak high-excitation [Ar~\textsc{iv}]\ $\lambda$4711\AA\, and auroral \SIII\ $\lambda$6312\AA\, lines. The emission of lower-excitation ions (\OII\ $\lambda$3726,3729\AA, \NII\ $\lambda$6584\AA, \SII\ $\lambda$6717,6731\AA) is less regular and is observed mostly at the south-western part of the bubble \revone{itself}. \revone{Additionally,} a prominent cloud, bright in \SII\ and \OII\ lines, is visible in the northern part of the region. A large fraction of this emission might correspond to a background or foreground nebula, which is quite evident from wider field of view amateur photos of the region\footnote{For example, see this photo of the Dolphin nebula on the NASA Astronomy Picture of the Day: \url{https://apod.nasa.gov/apod/ap240607.html}}. 

In contrast, the ionization structure of NGC~3199 is visually more homogeneous. Its structure looks similar and clearly defined in Balmer and Paschen hydrogen emission lines as well as in the collisional excited lines tracing different ionization states (\OIII\ $\lambda$5007\AA, \SIII\ $\lambda$9069,9532\AA, [Ne~\textsc{iii}]\ $\lambda$3869\AA, [Ar~\textsc{iii}]\ $\lambda$7136\AA, \NII\ $\lambda$6584\AA\, \SII$\lambda$6717,6731\AA, \OII\ $\lambda$3727,3729\AA). The nebula is not as well isolated from other \HII\ regions as S~308 -- it is clearly embedded in a surrounding ISM that is emitting in various emission lines and particularly bright in \Ha, \SII, and \NII. The bright western rim of NGC~3199 exhibits emission in faint high-excitation lines ([Ar~\textsc{iv}]\ $\lambda$4711\AA, [Cl~\textsc{iii}]\ $\lambda$5517,5537\AA), but also in neutral nitrogen [N~\textsc{i}]$\lambda\ $5200\AA\, and iron [Fe~\textsc{iii}]\ $\lambda$5270\AA\, lines. 
The prominent filaments in \OIII\ are visible in the western part of the nebula, outside the brightest part of the shell. Fig.~\ref{fig:o3maps_bins} (left panels) shows images of both objects in the \OIII\ $\lambda$5007\AA\, line and the location of the WR stars -- it is evident that the \OIII\ filaments are extending from the WR~18 star and must be associated with it. 

The LVM data for both S~308 and NGC~3199 allow us to trace the distribution of the \OIII\ $\lambda$4363\AA\ auroral line, which is sensitive to electron temperature (Fig.~\ref{fig:o3maps_bins}, middle panels). Its distribution is in agreement with that of the strong emission line \OIII\ $\lambda$5007\AA, which is, however, $\sim100$ times brighter than the auroral line. Due to its faintness, \OIII\ $\lambda$4363\AA\ is measured with $\rm S/N>3$ only in the shell of the bubbles, and only in the brightest western part for the NGC~3199. The adaptive binning applied allowed us to increase average S/N to map the temperatures and chemical abundances across a broader extent of the regions, as presented below. Other useful auroral lines -- \NII$\ \lambda5755$\AA\ and \SIII\ $\lambda6312$\AA\ -- are too faint. In S~308, they are measured reliably only in a few fibers and bins (\NII$\ \lambda5755$\AA\ is not measured in individual fiber spectra). In NGC~3199, these lines are brighter (due to higher metallicity and overall higher brightness) and clearly detected in the brightest rim, but not across the entire nebula (see Figs.~\ref{fig:app:maps_s308}, ~\ref{fig:app:maps_ngc3199}).

\subsubsection{Extinction}
\label{sec:extinction}
NGC~3199 is located on the outskirts of the IR-bright region \citep{Toala2015} and therefore has significant extinction \citep{Stock2011}. The availability of multiple hydrogen recombination lines across the wide wavelength range, together with high  extinction, enables us to constrain not only $E(B-V)$, but also $R_V$. For this, we selected all (101) bins throughout the field that have $S/N>5$ in  6 Balmer and Paschen Hydrogen lines: \Ha, \Hb, H$\gamma$, H$\delta$, Pa8, Pa9. Then, adopting the reddening law \citet{Cardelli1989}, electron density $n_e=50$~cm$^{-3}$ and electron temperature $T_e=10000$~K, we varied $R_V$ and $E(B-V)$ and minimized $\chi^2$ for the de-reddened and theoretical line ratios considering each bin as an independent measurement. The errors were estimated by varying the measured line fluxes with 500 Monte Carlo realizations. Furthermore, to make the errors more realistic, we impose minimum fractional uncertainties of 3\% for optical Balmer ratios and 5\% for Paschen ratios to account for residual flux-calibration, continuum-subtraction, and telluric/sky-subtraction systematics not captured by formal line flux errors. As result, the best-fit values for NGC~3199 are $E(B-V) = 0.88\pm0.02$, $R_V = 3.69\pm0.13$ (non DIG-subtracted and de-redenned line flux ratio distributions are shown in Fig.~\ref{fig:ebv}). Therefore, for a further detailed analysis of NGC~3199, we fix $R_V=3.69$ instead of the commonly used value 3.1. 

In contrast, the extinction towards S~308 is low, and the number of bins with sufficient $S/N$ in Paschen lines is small, which prevents us from measuring $R_V$ and $E(B-V)$ simultaneously. Therefore, we used the commonly used value of $R_V=3.1$. Taking into account only the Balmer lines \Ha, \Hb, H$\gamma$, H$\delta$, we found the best-fit $E(B-V)=0.092\pm0.004$ in the field. 

In the following analysis, to correct the observed line fluxes for reddening, we used the derived or adopted values of $R_V$, the reddening law of \citet{Cardelli1989}, and $E(B-V)$ derived from the \Ha / \Hb \ Balmer decrement for each bin, fiber, or integrated spectrum.

\subsubsection{He~\textsc{ii} emission and central WR star}
\label{sec:heii}

\begin{figure}
    \centering
    \includegraphics[width=0.95\linewidth]{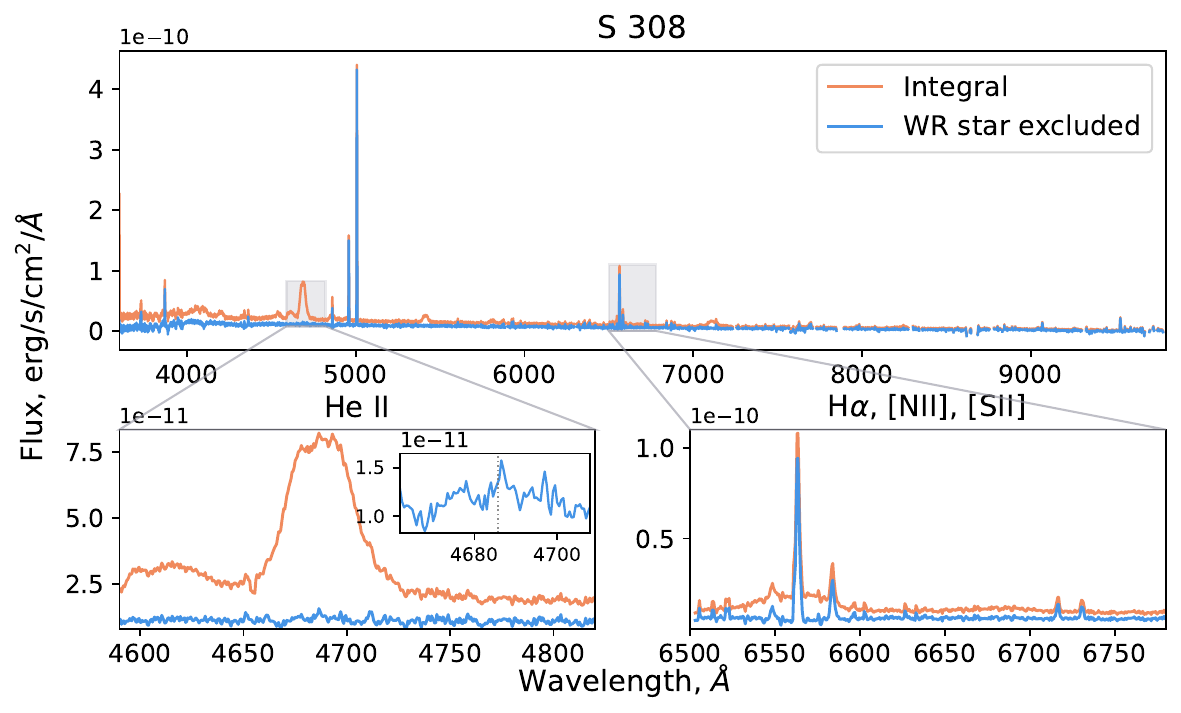}
    \includegraphics[width=0.95\linewidth]{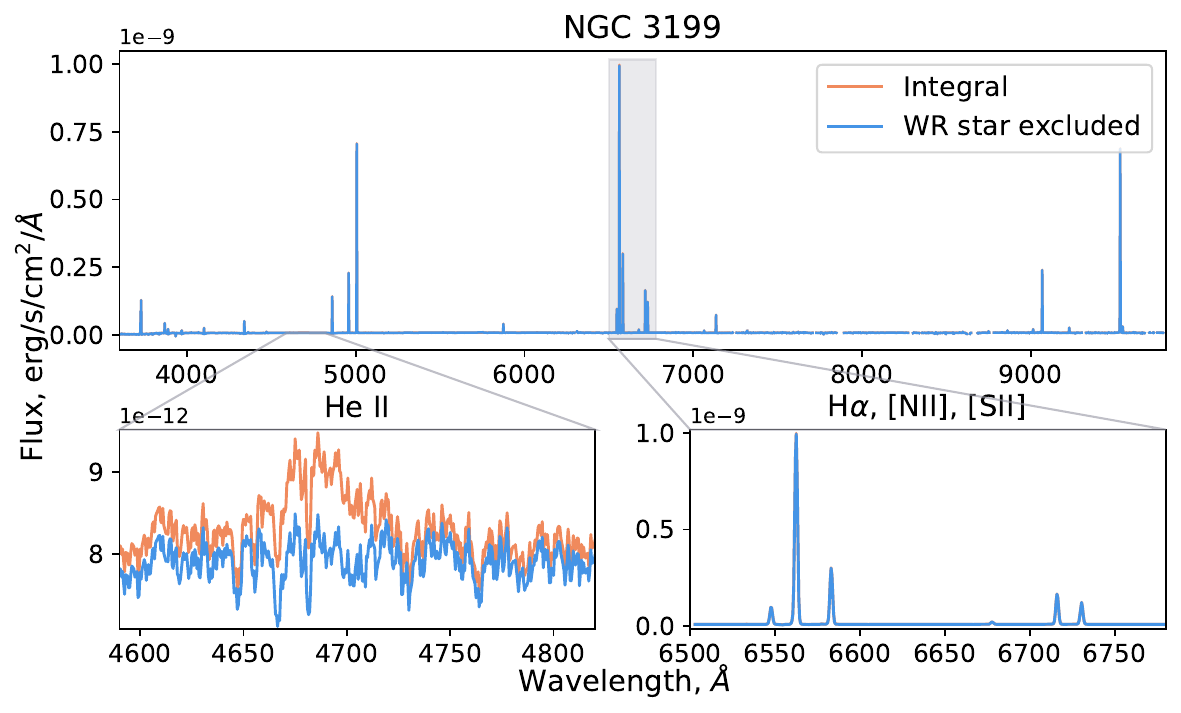}
    \caption{Integrated DIG-subtracted spectra of \revone{S~308} (top panels) and NGC~3199 (bottom panels) shown in the full spectral range of LVM with two additional panels providing zoom-in views at the blue and red wavelengths covering \HeII\ $\lambda$4686 \AA\, and \Ha--\SII\ $\lambda$6717,6731 \AA\, emission lines, respectively. Orange lines correspond to the spectra combining all the fibers within the  apertures encircling the nebulae (Fig.~\ref{fig:o3maps_bins}), while the spectra shown by blue line exclude the fibers within 1 arcmin around the central WR stars \revone{(they are barely distinguishable at most wavelengths for NGC~3199)}. Gaps in the spectra are the masked areas at the location of the bright night-sky lines. The inset panel for S~308 shows zoom-in at the marginally detected nebular \HeII\ $\lambda$4686~\AA\ line, with the vertical dotted line marking its expected centroid wavelength.}
    \label{fig:intspec}
\end{figure}

The bright \ion{He}{ii} emission at the center of S\,308 (magenta in
Fig.~\ref{fig:color}, left) appears extended, being detected up to
$\sim50$\,arcsec from WR\,6. This is instrumental artifact because WR~6 is a particularly bright star. The radial profile of this apparent `extended' structure shows only a marginal excess over that of comparably bright stars in other LVM tiles, so
it results from diffraction in the telescope optics \revone{(see Appendix~\ref{app:psf})}. All
bright \ion{He}{ii} emission in S\,308 originates from WR~6 alone.

For both objects, we do not detect resolved nebular (narrow) emission in the \HeII\ $\lambda$4686\AA\ line that would be clearly associated with the hot gas traced by X-ray observations, although weak nebular \HeII\ emission is measured in the integrated spectra over S~308 and its brightest limb (see Table~\ref{tab:fluxes}). The only prominent sources of the \HeII\ emission within both nebulae are their ionizing WR stars. The \HeII\ $\lambda$4686\AA\ line there is broad (FWHM$\sim45$~\AA, or $\sim2850\kms$) and very prominent in the integrated spectra of the regions, (orange lines in Fig.~\ref{fig:intspec}). In the case of S~308, \HeII\ emission from the WR~6 star is even among the dominant features in the integrated spectrum (together with \OIII, \NII, and broadened \Ha\ and \Hb\ lines). In Appendix~\ref{app:wr}, we compare LVM spectra extracted in 1~arcmin aperture centered on the WR stars with their spectral models. However, after excluding the fibers within 1~arcmin of the WR star, we still see a very faint nebular (narrow) \HeII\ line, but not a broad \HeII\ line or other WR-features in the integrated spectrum\footnote{In the case of NGC~3199 -- even only the fibers containing the WR star. A broader aperture is required for S~308 because of  scattered light affecting the adjacent fibers, as described above.} (see the blue line in Fig.~\ref{fig:intspec}). Therefore, we conclude that we would be able to classify similar objects in other galaxies as WR nebulae from the unresolved observations, but only because of the contribution of the star itself to the integral spectrum -- the dilution of the WR features \revone{from the stars of the WN subclass}, discussed by \citet{Gonzalez-Tora2025},  is still not significant at the scales where the nebulae can be separated from the surrounding ISM ($\sim10-20$~pc).

\subsubsection{Integrated spectra of the WR bubbles}

We analyzed spectra integrated over the entire nebula (excluding a 1~arcmin aperture around the WR star, as described above), and \revone{separately, over only the brightest \OIII\ limbs, whereas the literature typically covers only a small fraction of these bright regions} (see Fig.~\ref{fig:o3maps_bins}). We integrated the spectra within the apertures in the way described in Sec.~\ref{sec:red:specific}. Table~\ref{tab:fluxes} reports observed and reddening-correct fluxes for emission lines measured in the resulting spectra. We purposely do not report here measurement in the [O~\textsc{I}]$\lambda6300, 6364$~\AA\ lines because they are too affected by the imperfection of the airglow line subtraction, and [S~\textsc{iii}]$\lambda9069$~\AA\, -- it is affected by telluric line resulting in substantial systematic deviation from the theoretical [S~\textsc{iii}]$\lambda9069/9532$~\AA\, ratio, particularly for S~308. 

The integrated spectrum (shown in Fig.~\ref{fig:intspec}) is representative of how the object would look like if they were isolated extragalactic targets, while the spectrum of the brightest limb \revone{(Figs.~\ref{fig:app:digspec1}, \ref{fig:app:digspec2})} reflects the condition in the part of the nebula contributing the most to its surface brightness and is directly comparable with previous studies probing the small areas in these zones. Interestingly, some faint lines, such as [Fe~\textsc{iii}], were measured only in the brightest limb of NGC~3199, but are diluted in its integrated spectrum.

\subsubsection{BPT diagrams}

\begin{figure}
    \centering
    \includegraphics[width=0.95\linewidth]{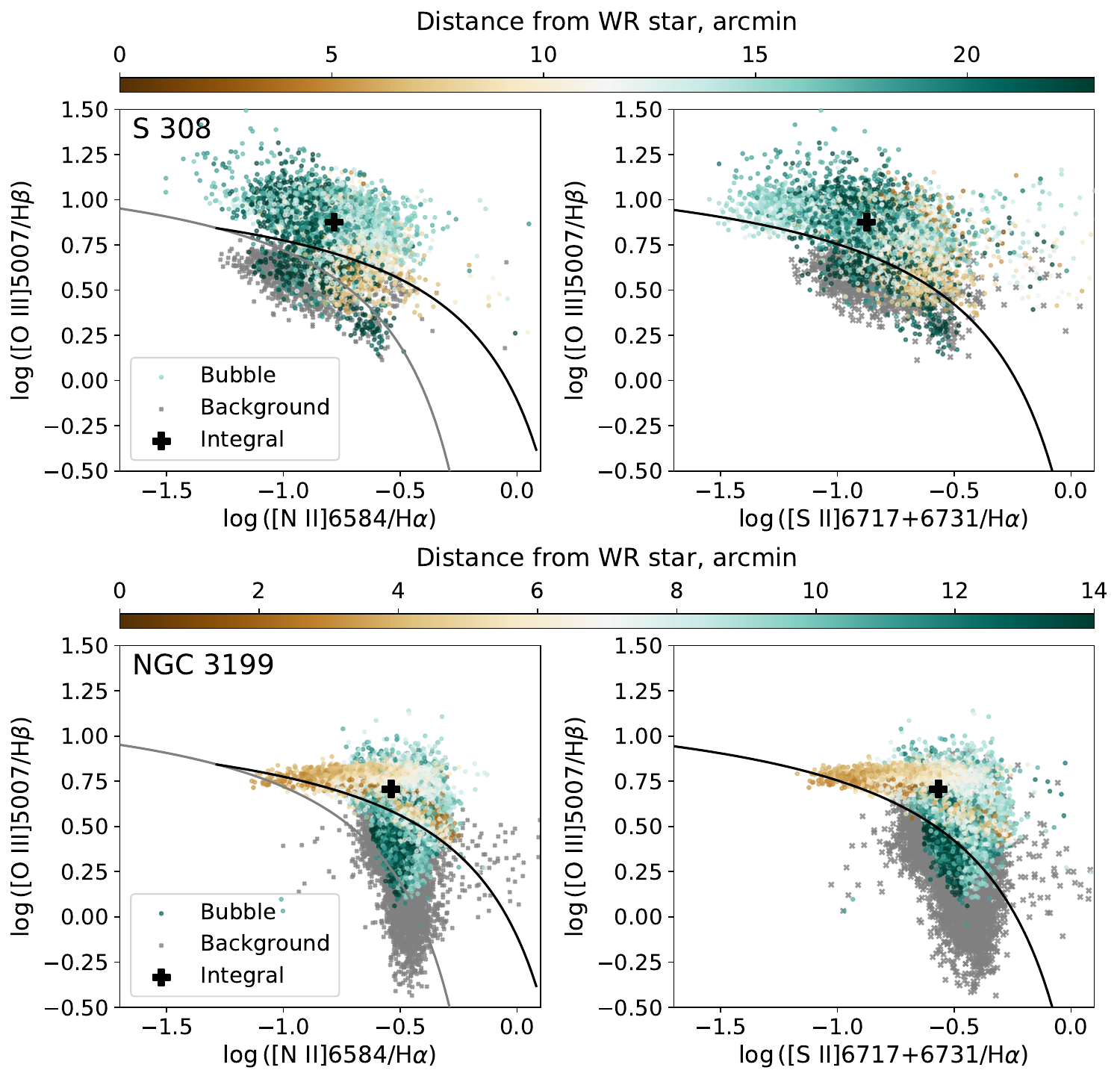}
    \caption{BPT diagnostic diagrams for the \revone{S~308} and \revone{NGC~3199}. Individual fibers within the nebulae color coded according to distance from the WR star, and gray dots correspond to the areas outside the nebulae. Black and gray lines are \citet{Kewley2001} and \citet{Kauffmann2003} demarcation lines. The bold cross shows the location of the integrated spectra in these diagrams.}
    \label{fig:bpt}
\end{figure}

\revone{Fig.~\ref{fig:bpt}} presents the position of the individual fibers on the so-called \revone{Baldwin-Phillips-Terlevich} (BPT) diagnostic diagrams, based on the \citet{BPT} line ratio comparisons and usually including their extensions from \citet{Veilleux1987}. These diagrams are particularly useful in extragalactic studies because they allow to distinguish between different ionizing mechanisms -- photoionization by AGNs, massive stars, shocks, composite mechanisms -- using the demarcation curves from \citet{Kewley2001, Kauffmann2003} and photoionization and shock model grids \citep[e.g.][]{Allen2008, Alarie2019}. In our case, both nebulae are resolved, and thus judging the ionization mechanisms in their sub-regions with these demarcation lines and models is incorrect because they are calibrated for integrated spectra. Nevertheless, they can still be informative for tracking the differences between the ionization zones within the nebula and for placing the region in an extragalactic context. 

Each point in Fig.~\ref{fig:bpt} is color-coded by the distance from the WR star. The gray points shown for reference correspond to the surrounding ISM outside the footprint of each bubble. In S~308, the radial differences of the ionization state are mild, and the most distant areas corresponding to the bubble edge show the most significant differences compared to the reference background or foreground gas. In contrast, the central regions of NGC~3199 clearly differ from its outer edge, and is characterized by lower \SIIHa\ and \NIIHa\ and higher \OIIIHb. However, all areas within the NGC~3199 footprint show a higher ionization state (higher \OIIIHb) compared to the surrounding ISM. The integrated spectra of both nebulae place them just above the \citet{Kewley2001} demarcation line, where objects with hard ionization, such as planetary nebulae and ring nebula around massive stars, are typically located \citep{Congiu2023, Mendez-Delgado2023}. Their location is consistent with what has been observed for extragalactic WR nebulae \citep[e.g.][]{Tuquet2024, Feltre2026}. In general, the appearance of both integrated spectra of WR nebulae and their individual parts differs substantially from that of \HII\ regions powered by OB stars and indicates the dominant contribution of the WR stars in the ionization.

\subsection{Ionized Gas kinematics}
\label{sec:kinematics}

The combination of the wide field of view of the LVM and the sufficiently high spectral resolution allows us to analyze the local gas kinematics in and around both nebulae. Unless otherwise  specified, we rely on non-parametric measurements (i.e. first statistical moments) in the brightest emission line providing highest S/N -- \OIII\ $\lambda5007$\AA\ for S~308 and \Ha\ for NGC~3199, although the kinematics between these two tracers is in general consistent. We prefer non-parametric measurements because they take into account potential non-Gaussian shapes of the line profiles due to the bubble expansion.

\begin{figure*}
    \centering
    \includegraphics[width=\linewidth]{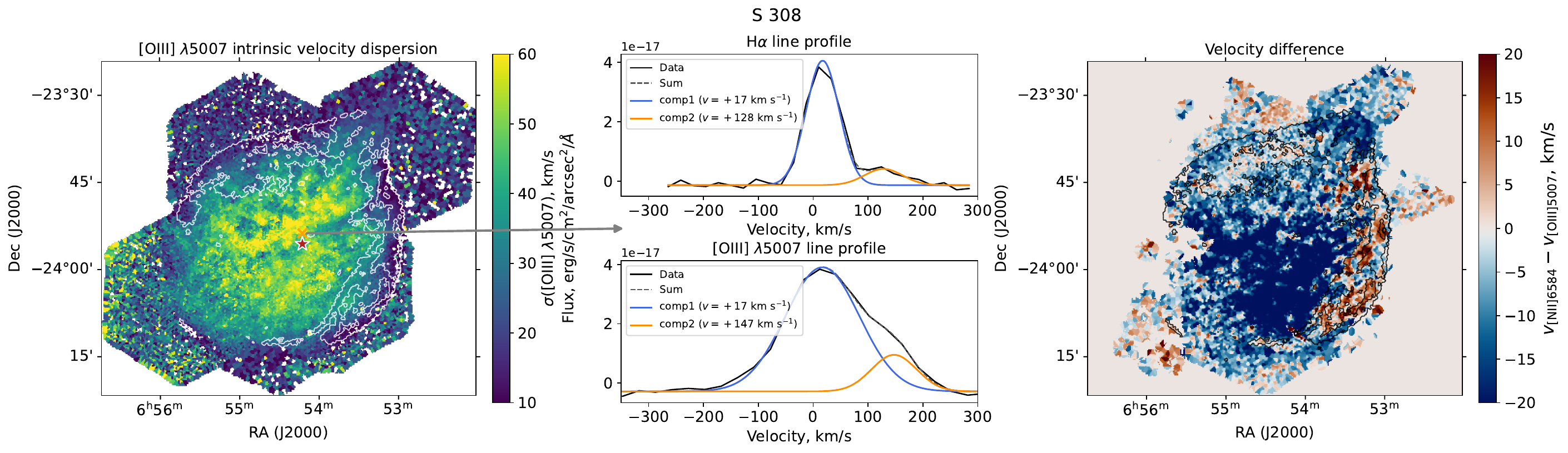}
    
    \includegraphics[width=\linewidth]{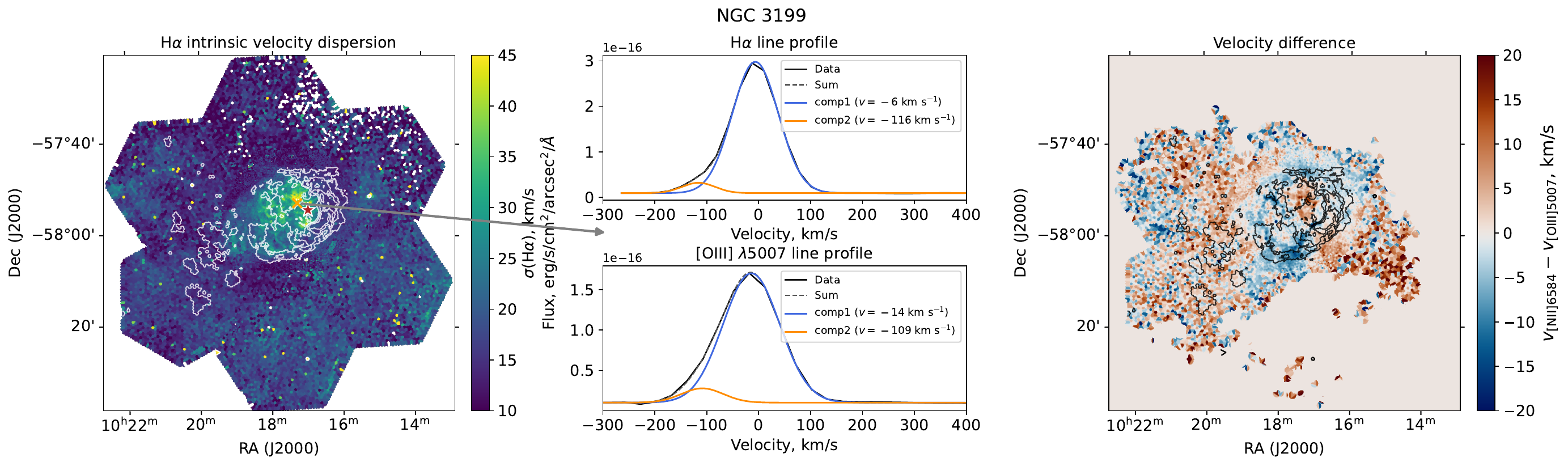}
    \caption{Ionized gas kinematics in S~308 (top panel) and NGC~3199 (bottom panel). The left panels show line-of-sight velocity dispersions calculated as second statistical moments of the \OIII\ $\lambda5007$~\AA\ (for S~308) and \Ha\ (for NGC~3199) line profiles. The middle panels show examples of line profiles in both \Ha\ and \OIII\ lines \revone{averaged over 1 arcmin-radius aperture} from the central region in the nebulae, and the results of their two-component Gaussian decomposition: \revone{`comp1', `comp2', and their sum are shown by solid blue, solid orange, and dashed black lines, respectively (the latter mostly coincides with the observed profile)}. The right panels show the differences in \revone{moment 1} velocity between low-ionization (\NII) and high-ionization (\OIII) ions. The contours in the images are isophotes in \OIII\ (for S~308) or \Ha\ (for NGC~3199) lines, \revone{corresponding to levels $\rm [3, 6, 12, 24] \times 10^{-16}$ or $\rm [8, 16, 32, 64] \times 10^{-16}\ erg\ s^{-1}\ cm^{-2}\ arcsec^{-2}$, respectively}.} 
    \label{fig:kinematics}
\end{figure*}

The left and middle panels of Fig.~\ref{fig:kinematics} show the distribution of the intrinsic (corrected for LSF\footnote{For LVM, $\sigma_{LSF} \sim 40 \kms$ in \OIII\ $\lambda5007$\AA, and $27 \kms$ in \Ha}) velocity dispersion of the ionized gas, and examples of the \Ha\ and \OIII\ line profiles in the central areas approximately corresponding to the highest velocity dispersion. The observed distribution of velocity dispersion ($\sigma$) is what is expected for expanding bubbles -- low (unperturbed) values $\sim15-20\kms$  outside the nebula and in the shell gradually increase towards the center of the bubble due to the contribution of  both its approaching and receding sides along the line-of-sight. Indeed, the \Ha\ and \OIII\ line profiles exhibit the presence of two Gaussian components in the central regions of both nebulae, although the second component is significantly fainter and the spectral resolution is not sufficient to create a spatially resolved map of both components.

We estimate the expansion velocity $V_{exp}$ in three ways. 
The first method fits two Gaussians \revone{to the asymmetric line profile observed at the center of the bubble, where its expansion should contribute most strongly to the line-of-sight projection. The decomposition onto two components is shown in Fig.~\ref{fig:kinematics}}. Then, assuming that these components correspond to its approaching and receding sides $V_{exp}$ can be estimated as half of the separation between the components. The second method relies on the radial distribution of the velocity dispersion. \citet{Smirnov-Pinchukov2021} parameterized the distribution of the velocity dispersion in the center of isotropic expanding bubble ($\sigma_c$) in turbulent ISM as a function of its expansion velocity, velocity dispersion in the `unperturbed' surrounding ISM ($\sigma_{ISM}$), and LSF of the instrument. From their Eq.~7, $V_{exp} \simeq 3.65\times(\sigma_{c}^2 - \sigma_{ISM}^2)^{0.39}-4.5$, valid for our measurements of $\sigma_{ISM}$ and LSF\footnote{The coefficients in this relation depend on $\sigma_{ISM}$ and LSF. See eqs.~7--10 in \citet{Smirnov-Pinchukov2021} for exact parameterization.}. Both $\sigma_{c}$ and $\sigma_{ISM}$ are corrected here for instrumental broadening. Finally, the third method considers half the range of line-of-sight velocities in individual fibers with $S/N > 10$ within the bubble boundaries as a proxy of $V_{exp}$, assuming that extreme values reflect the motion of the clumps on the approaching and receding sides. 

For S~308 the three methods agree and match the early estimates of $\sim 60 \kms$ made from Fabry-Perot interferometer observations by \cite{Chu1982a}. In particular, the two-component Gaussian fit gives $V_{exp} \sim 55-65 \kms$. The velocity dispersion measurements $\sigma_c \sim 50\pm6 \kms$ (median and standard deviation in circular 5~arcmin aperture), and $\sigma_{ISM} \sim 21\pm10 \kms$ in the \OIII\ line result in $V_{exp} \sim 66 \pm 11 \kms$. Individual velocity measurements within the bubble are spread over $\sim 110 \kms$, which gives us $V_{exp} \sim 55 \kms$.

For NGC\,3199, the first two methods give comparable
$V_{\rm exp} \sim 48-54$\,km\,s$^{-1}$ (from the $\sim95-108\kms$
separation between the central and blue-shifted components) and
$V_{\rm exp} \sim 48 \pm 7\kms$ ($\sigma_c \sim 33 \pm 4$ and
$\sigma_{\rm ISM} \sim 15 \pm 4\kms$ in H$\alpha$), whereas the third
gives only $V_{\rm exp} \sim 29 \kms$ (a velocity spread of
$\sim58\kms$). The latter is closer to the $\sim20-30\kms$
obtained from Fabry--Perot data \citep{Deharveng1974, Chu1982b}, whereas the
$\sim127\kms$ split found by \citet{Chu1988} in a small echelle
aperture supports the higher values -- although those authors could not
establish whether the blue-shifted component belongs to the approaching side of
the bubble or to an unrelated background, which is why the expansion of
NGC\,3199 has been regarded as irregular and possibly multi-component.

Our moderate spectral resolution does not allow unambiguously determine the expansion velocity of NGC~3199. Previous high-resolution
studies sampled only a small fraction of the nebula, while our coarse angular
resolution may bias per-fiber velocities towards `unperturbed' values, since one
fiber can combine clumps on both sides of the shell. The latter effect is stronger in
NGC\,3199 than in S\,308 because of their different distances. This argues for
the higher estimate, $V_{\rm exp} \sim 50$\,km\,s$^{-1}$. However, the
velocity-dispersion map (Fig.~\ref{fig:kinematics}) does not rise monotonically
towards the center, as homogeneous expansion would require. The highest $\sigma$
is confined to the north-western filaments, which also show the largest blue-
and red-shifted velocities, and excluding those fibers flattens the $\sigma$
distribution. The bulk expansion is therefore probably slower,
$V_{\rm exp} \sim 30$\,km\,s$^{-1}$, with the filaments tracing individual
turbulent, possibly shock-heated clumps. This is consistent with the
kinematically distinct arc discussed in Sec.~\ref{sec:disc:runaway}, which may arise
from expansion into a pre-existing stratified medium with local acceleration of
the ionized gas at dense clumps. We consider both estimates below, but favor
the conservative value of $V_{\rm exp} \sim 30$\,km\,s$^{-1}$ as more consistent with the 2D kinematics.

We note that although the ionized gas kinematics in both nebulae are generally similar in different emission lines, the small-scale differences are prominent, especially between the high- and low-ionization lines in S~308. For instance, right panels in Fig.~\ref{fig:kinematics} show maps of velocity differences between \NII\ and \OIII\ kinematics in fibers where both \NII\ $\lambda6584$~\AA\ and \OIII\ $\lambda5007$~\AA\ are detected at $S/N > 5$ level. Strong local differences between \OIII\ and \NII\ kinematics in S~308 (up to $\sim 25 \kms$) are probably due to the stratification of the nebula: the morphology in high- and low-ionization lines is different, with a more clumpy structure and concentration towards the northern and south-western parts in the low-ionization ions (see Figs.~\ref{fig:color} and \ref{fig:app:maps_s308}). These regions with an enhanced low-ionization gas fraction show an excess of the red-shifted velocity in \NII\, which can be associated with the nitrogen-enriched material ejected by the WR star. In the central part, high red-shifted velocities in \OIII\ dominate over more moderate \NII\ velocities. Nevertheless, the overall distribution of \OIII\ and \NII\ velocities is similar, suggesting that the differences are likely driven by the clumpy structure of the ejecta. This effect is less prominent for NGC~3199, with the maximal differences between \NII\ and \OIII\  velocities reaching $\sim 10~\kms$. The maximal excess in \NII\ (\revone{blue-shifted, contrary to that for S~308}) is also observed at the areas with the excess of the nitrogen abundance (see Sections~\ref{sec:abund} and \ref{sec:disc:abund}). 
Finally, we note that in S~308, we do not see significant differences exceeding the observational errors in \NII\ or \SII\ velocities between the values in the northern area (with potential contamination along the line-of-sight) and in the rest of the shell.

\subsection{Physical conditions and chemical abundances}
\label{sec:abund}

\begin{table*}[]
    \caption{Physical properties, and chemical abundances for integrated DIG-subtracted spectra for entire \revone{S~308} and NGC~3199 and their bright limbs. \revone{Electron temperature and chemical abundance columns are split into two, corresponding to $\tenii$ and $\tesiii$, measured directly from observations (`Measured $T_e$'; unavailable for the integral spectrum of S~308), and derived from $\teoiii$ (`Empirical $T_e$'). Abundances marked with the DI14 index use the ICFs from \cite{Delgado-Inglada2014}; the others use those from \cite{Izotov2006}.} See Tables~\ref{tab:fluxes} and \ref{tab:ionic} for corresponding line fluxes and ionic abundances.}
    \centering
    \label{tab:phys_and_abund}
\begin{scriptsize}

\begin{tabular}{lcccccccc}
\hline
Quantity & \multicolumn{2}{c}{S 308: integral} & \multicolumn{2}{c}{S 308: bright limb} & \multicolumn{2}{c}{NGC 3199: integral} & \multicolumn{2}{c}{NGC 3199: bright limb} \\
 & \multicolumn{2}{c}{Empirical $T_e$} & \revone{Measured} $T_e$ & Empirical $T_e$ & \revone{Measured} $T_e$ & Empirical $T_e$ & \revone{Measured} $T_e$ & Empirical $T_e$ \\
\hline
$L({\rm H}\alpha)$, $10^{35}$ erg/s & \multicolumn{2}{c}{$0.76\pm0.06$} & \multicolumn{2}{c}{$0.25\pm0.01$} & \multicolumn{2}{c}{$168.94\pm4.13$} & \multicolumn{2}{c}{$118.87\pm1.90$} \\
Area, arcmin$^2$ & \multicolumn{2}{c}{481.52} & \multicolumn{2}{c}{77.24} & \multicolumn{2}{c}{152.47} & \multicolumn{2}{c}{34.47} \\
$E(B-V)$, mag & \multicolumn{2}{c}{$0.05\pm0.03$} & \multicolumn{2}{c}{$0.05\pm0.02$} & \multicolumn{2}{c}{$0.76\pm0.01$} & \multicolumn{2}{c}{$0.81\pm0.01$} \\
$\nesii$, cm$^{-3}$ & \multicolumn{2}{c}{$375\pm204$} & \multicolumn{2}{c}{$866\pm1080$} & \multicolumn{2}{c}{$116\pm12$} & \multicolumn{2}{c}{$123\pm8$} \\
$\neoii$, cm$^{-3}$ & \multicolumn{2}{c}{$236\pm194$} & \multicolumn{2}{c}{$496\pm387$} & \multicolumn{2}{c}{$285\pm77$} & \multicolumn{2}{c}{$172\pm37$} \\
$\teoiii$, K & \multicolumn{2}{c}{$18097\pm798$} & \multicolumn{2}{c}{$16604\pm453$} & \multicolumn{2}{c}{$9421\pm549$} & \multicolumn{2}{c}{$9637\pm163$} \\
$\tenii$, K & \multicolumn{2}{c}{$13152\pm940$} & -- & $12245\pm767$ & $8343\pm645$ & $8871\pm645$ & $9287\pm244$ & $9035\pm556$ \\
$\tesiii$, K & \multicolumn{2}{c}{$13846\pm2505$} & $10806\pm2196$ & $12368\pm2146$ & $8812\pm824$ & $8936\pm1706$ & $9109\pm306$ & $9146\pm1523$ \\
$12+\log({\rm O/H})$ & \multicolumn{2}{c}{$7.99\pm0.05$} & -- & $8.03\pm0.03$ & $8.66\pm0.11$ & $8.59\pm0.12$ & $8.54\pm0.03$ & $8.56\pm0.06$ \\
$12+\log({\rm He/H})$ & \multicolumn{2}{c}{$10.86\pm0.22$} & -- & $10.91\pm0.09$ & $10.86\pm0.02$ & $10.86\pm0.02$ & $10.95\pm0.01$ & $10.95\pm0.01$ \\

$\rm \log(N/O)$ & \multicolumn{2}{c}{$-0.40\pm0.05$} & -- & $0.08\pm0.13$ & $-0.87\pm0.07$ & $-0.82\pm0.05$ & $-0.83\pm0.02$ & $-0.84\pm0.04$ \\
$\rm \log(Ne/O)$ & \multicolumn{2}{c}{$-0.56\pm0.02$} & -- & $-0.53\pm0.01$ & $-0.54\pm0.05$ & $-0.52\pm0.04$ & $-0.49\pm0.01$ & $-0.49\pm0.01$ \\
$\rm \log(S/O)$ & \multicolumn{2}{c}{$-1.29\pm0.12$} & -- & $-0.87\pm0.21$ & $-1.63\pm0.12$ & $-1.57\pm0.15$ & $-1.57\pm0.04$ & $-1.60\pm0.15$ \\
$\rm \log(Ar/O)$ & \multicolumn{2}{c}{$-2.01\pm0.09$} & -- & $-1.85\pm0.14$ & $-2.33\pm0.15$ & $-2.27\pm0.21$ & $-2.24\pm0.04$ & $-2.26\pm0.18$ \\
$\rm \log(Cl/O)$ & \multicolumn{2}{c}{--} & -- & -- & $-3.42\pm0.20$ & $-3.39\pm0.26$ & $-3.52\pm0.07$ & $-3.56\pm0.26$ \\
$\rm \log(Fe/O)$ & \multicolumn{2}{c}{--} & -- & -- & -- & -- & $-2.65\pm0.25$ & $-2.71\pm0.26$ \\
$\rm \log(N/O)_{\rm DI14}$ & \multicolumn{2}{c}{$-0.34\pm0.07$} & -- & $0.31\pm0.21$ & $-0.65\pm0.15$ & $-0.55\pm0.10$ & $-0.47\pm0.04$ & $-0.52\pm0.09$ \\
$\rm \log(Ne/O)_{\rm DI14}$ & \multicolumn{2}{c}{$-0.59\pm0.05$} & -- & $-0.50\pm0.06$ & $-0.13\pm0.04$ & $-0.14\pm0.04$ & $-0.14\pm0.02$ & $-0.13\pm0.02$ \\
$\rm \log(S/O)_{\rm DI14}$ & \multicolumn{2}{c}{$-1.38\pm0.11$} & -- & $-1.19\pm0.16$ & $-1.67\pm0.12$ & $-1.62\pm0.16$ & $-1.63\pm0.06$ & $-1.66\pm0.15$ \\
$\rm \log(Ar/O)_{\rm DI14}$ & \multicolumn{2}{c}{$-2.19\pm0.21$} & -- & $-1.82\pm0.21$ & $-2.40\pm0.30$ & $-2.35\pm0.28$ & $-2.26\pm0.22$ & $-2.30\pm0.27$ \\
$\rm \log(Cl/O)_{\rm DI14}$ & \multicolumn{2}{c}{--} & -- & -- & $-3.42\pm0.21$ & $-3.37\pm0.28$ & $-3.49\pm0.09$ & $-3.51\pm0.26$ \\
\hline
\end{tabular}

\end{scriptsize}

\end{table*}

We analyze extinction, electron temperature, density, and chemical abundances in integrated spectra (for entire nebulae and their brightest rims) and in individual bins after DIG subtraction, as described in Sect.~\ref{sec:red:specific}. 
For this analysis, we used \textsc{pyneb} \citep{pyneb} with the particular setup described below. 

The electron density is derived from the [\ion{S}{ii}]~$\lambda6717/6731$
ratio, which is insensitive below $n_{\rm e} \lesssim 30$\,cm$^{-3}$
\citep{Osterbrock2006}. We adopt that value as a low-density limit where no
robust measurement is possible. The [\ion{O}{ii}]~$\lambda3726/3729$ ratio
gives similar values, whereas the fainter [\ion{Ar}{iv}] and [\ion{Cl}{iii}]
diagnostics, where available, yield substantially higher densities, in agreement
with \citet{Mendez-Delgado2026}. Where possible we derive $n_{\rm e}$ and
$T_{\rm e}$ simultaneously with \texttt{getCrossTemDen}; otherwise we use
\texttt{getTemDen}, assuming $T_{\rm e} = 10\,000$\,K (NGC\,3199) or
$16\,000$\,K (S\,308) to obtain $n_{\rm e}$, and $n_{\rm e} = 50$\,cm$^{-3}$ to
obtain $T_{\rm e}$. Neither assumption is critical, since $T_{\rm e}$ is weakly
sensitive to $n_{\rm e}$ in the low-density regime
\citep[e.g.][]{Mendez-Delgado2023} and the $n_{\rm e}$ errors are dominated by
the flux uncertainties.

To measure $T_e$ in high, intermediate, or low ionization zones, we rely on \OIII\ $\lambda4363$/$\lambda5007$~\AA, \SIII\ $\lambda6312$/$\lambda9532$~\AA, and \NII\ $\lambda5755$/$\lambda6584$~\AA\ auroral-to-nebular line ratios providing us with $T_{\rm high}=\teoiii$, $T_{\rm int}=\tesiii$, and $T_{\rm low}=\tenii$, respectively. In S~308 the \SIII\ $\lambda6312$~\AA\ and especially \NII\ $\lambda5755$~\AA\ auroral lines are too faint to be reliably measured across the nebula or in integrated spectra -- thus we rely on $T_{\rm high}$ only. We use empirical prescriptions from Table~2 in \citet{Mendez-Delgado2023} to obtain $T_{\rm low}$ and $T_{\rm int}$ from the measured $T_{\rm high}$ based on the \OIII\ $\lambda4363$ auroral line: 
\begin{equation}
    T_{\rm x} = aT_{\rm high} + b + \Delta,
    % T_{\rm low} = 0.65(\pm0.04)T_{\rm high} + 3640(\pm360),
    \label{eq:t}
\end{equation}
% \begin{equation}
%     T_{\rm int} = 1.06(\pm0.10)T_{\rm high} - 640(\pm1070).
%     \label{eq:ts}
% \end{equation}
where $a=0.65\pm0.04$, $b=3640\pm360$ for $T_{\rm x} = T_{\rm low}$, $a=1.06\pm0.10$, $b=-640\pm1070$ for $T_{\rm x} = T_{\rm int}$, and $\Delta$ value is the additional empirical offset from the original \citet{Mendez-Delgado2023}, as derived below. 
For NGC~3199, we measured \SIII\ $\lambda6312$~\AA\ and \NII\ $\lambda5755$~\AA\ in more than half bins where \OIII\ $\lambda4363$ is detected. Nevertheless, we still use this empirical relation for further per-bin abundance measurements, for getting complete coverage of the nebula. 

\begin{figure}
    \centering
    \includegraphics[width=\linewidth]{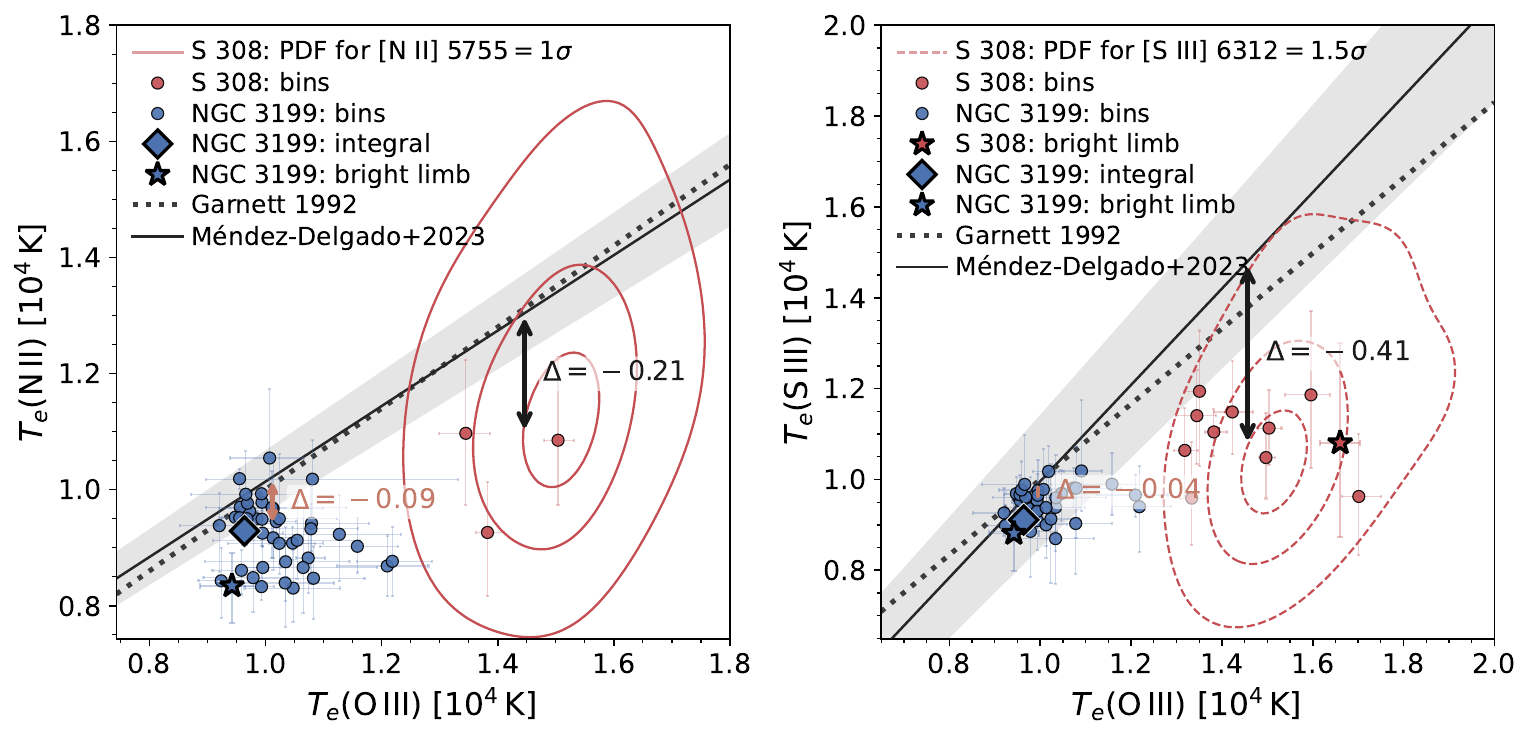}
    \caption{Comparison of different measured electron temperatures: $\tenii$ (left) and $\tesiii$  (right) with $\teoiii$. Symbols show individual bins, and integrated measurements; contours indicate the \revone{probability density (PDF)} for S 308, implying upper limits for undetected auroral lines. The lines mark the empirical relations from \citet{Garnett1992} (dotted line) and \citet{Mendez-Delgado2023} (solid line; shaded area denotes the uncertainties of the calibration). $\tenii$ and $\tesiii$ derived from \citet{Mendez-Delgado2023} relations for NGC~3199 shows generally good agreement, whereas those for S~308 are systematically overestimated without object-specific offsets ($\Delta$ in this plot and in Eq.~\ref{eq:t})}
    \label{fig:te_te}
\end{figure}

We note that the conversions adopted between $T_e$ in different zones were calibrated for integrated spectra of \HII\ regions, and their validity for spatially resolved measurements, as well as for the nebulae having different ionization structure than the \HII\ regions ionized by OB stars, is not evident \citep[see e.g.][as example when these relations do not work]{Pruijt2025}. Our data exhibit a slight discrepancy between the measured and empirical temperatures, with the empirical values being higher than the observed ones (Fig.~\ref{fig:te_te}). Such discrepancy is stronger for $\tesiii$ in S~308. The classical \citet{Garnett1992} empirical calibration gives us similar $T_e$ values as the revised version from \citet{Mendez-Delgado2023}, and thus the discrepancy is not related to a particular calibration. 

In addition to the resolved nature of our data and differences in the ionization structure between our objects and typical \HII\ regions, two other factors can affect the calibration. In high-metallicity regions, \OIII\ $\lambda4363$~\AA\ might be contaminated by the faint line [Fe~\textsc{ii}] $\lambda4360$~\AA, resulting in an overestimation of $\teoiii$ compared to what is expected from other auroral lines  \citep[e.g.][]{Curti2017}. However, we do not detect the [Fe~\textsc{ii}] $\lambda4288$~\AA \ line in our spectra, which is $\sim1.37$ times brighter than [Fe~\textsc{ii}] $\lambda4360$~\AA\ \citep{Mendoza2023}, and thus we can exclude significant contamination by the [Fe~\textsc{ii}] line. Another possible explanation is the presence of slow shocks, which could enhance auroral \OIII\ $\lambda4363$~\AA\ emission without significantly affecting brighter nebular \OIII\ lines. \citet{RickardsVaught2024} argued that this scenario is a plausible explanation for the similar discrepancy between $T_e$ at high and low-ionization ions in their study of extragalactic \HII\ regions. They also found higher values of $\teoiii-\tenii$ and $\teoiii-\tesiii$ in regions exhibiting high velocity dispersion in the molecular gas, which is a possible signature of shocks. The effect of such slow shocks onto strong line ratios is rather weak to make them appear in BPT diagrams.

Independently of the particular reason behind the discrepancy between the empirical and measured $\tenii$ and $\tesiii$ values, conversion from the more precise and ubiquitous $\teoiii$ remains the only way to estimate $T_e$ in different zones throughout our nebulae. Fig.~\ref{fig:te_te} shows the distribution of measured $\tenii$, $\tesiii$, and  $\teoiii$ in individual bins and from integrated spectra, together with the \citet{Mendez-Delgado2023} calibration derived by Eq.~\ref{eq:t} (assuming $\Delta=0$). For NGC~3199, measured $\tesiii$ deviates only by $\Delta_{\rm int} \sim -400$~K on average from the values derived from $\teoiii$, which is within typical uncertainties. Deviation is more significant for $\tenii$, $\Delta_{\rm low} \sim -900$~K, although it is still comparable with the uncertainties of individual measurements. The situation is more complicated for S~308 due to a small number of direct measurements. In particular, auroral [N~\textsc{ii}]$\lambda5755$\AA\, is only marginally detected ($S/N \sim 3$) in three bins, and is not measurable in all other bins. We estimate its upper limit per bin as 1$\sigma$ noise level integrated over the $2.5\times \text{FWHM}$ of LSF at the corresponding wavelength. A small number of bins have \SIII $\lambda6312$\AA\, at $S/N > 3$ level, while other bins exhibit a marginal signal with $S/N \sim 1.5$ at the corresponding wavelength. We thus adopt 1.5$\sigma$ as an upper limit for \SIII\ auroral line. The contours in Fig.~\ref{fig:te_te} show the density distribution of the `measured' $\tenii$ and $\tesiii$ adopting such upper limits per-bin, excluding those bins where the lines are measured. This plot shows that Eq.~\ref{eq:t} with $\Delta=0$ gives significantly overestimated $T_{\rm low}$ and $T_{\rm int}$ for S~308 -- we would be able to measure \NII\ and \SIII\ auroral lines if the real temperatures were such high. Taking into account the few bins with available measurements and derived upper limits, we found that the average $\Delta_{\rm low} \sim -2100$~K and $\Delta_{\rm int} \sim -4100$~K are required to make the measured and derived temperatures consistent on average with each other for S~308. We therefore apply these purely empirical object-specific offsets to derive $T_{\rm low}$ and $T_{\rm int}$ from Eq.~\ref{eq:t}. Although the real temperature structure may not be fully described by such conversion, it provides at least a reasonable agreement for those bins where different temperatures can be measured directly. We also note that adopting $\Delta=0$ everywhere (i.e., using \citealt{Mendez-Delgado2023} calibration as is) does not affect our qualitative conclusions, although it has a mild effect on the absolute values of chemical abundances.

Following the recommendations in \citet{Izotov2006}, we adopted the measured $T_{\rm high}$ as $T_e$ for calculating ionic abundances of high-ionization ions (O$^{2+}$, Ne$^{2+}$), the estimated $T_{\rm int}$ for intermediate-ionization ions (S$^{2+}$, Ar$^{2+}$, Cl$^{2+}$), and $T_{\rm low}$ for low-ionization ions (N$^+$, S$^{+}$, O$^+$, Fe$^{2+}$). To account for the higher, non-observable ionization states, we applied ionization correction factors (ICFs). There is no ICF family developed specifically for the nebulae ionized by WR stars, and proper accounting for variations of the ionization conditions requires a consistent spectral modeling of the nebulae and ionizing sources \citep[e.g.][]{Reyes-Perez2015} -- we envision performing and publishing it elsewhere. Here we adopt the \citet{Izotov2006} ICFs developed for \HII\ regions ionized by massive stars, and additionally recompute abundances with the \citet{Delgado-Inglada2014} ICFs suitable for PNe (with harder \revone{spectral energy distributions}, higher density different and different geometry than our WR nebulae) as a sensitivity check on ICF systematics. These ICFs depend on the ionic fraction of $\rm O^+$ and $\rm O^{2+}$ (in some cases also on $\rm He^{+}$ and $\rm He^{2+}$) and are already included as \textsc{pyneb} recipes. 

The ionic helium abundances $12+\log({\rm He^+/H})$ and $12+\log({\rm He^{2+}/H})$ are computed with \textsc{pyneb} from optical recombination lines \HeI\ $\lambda$4471, $\lambda$5876, $\lambda$6678, and \HeII\ $\lambda4686$~\AA\, when detected, and the total helium abundance is derived as the direct sum of them. When several \HeI\ lines are available, their ionic abundances are averaged. We do not correct for neutral helium. For S~308 the correction based on S$^+$/S or O$^+$/O \citep{Peimbert1992, Izotov2007} is negligible. For NGC~3199, it would formally increase He/H by up to 0.1 dex. However, \citet{Delgado-Inglada2014} demonstrated that the correction for neutral helium is important only for ionizing sources with $T_{eff} \lesssim 50 000$~K, which is not our case \revone{(Table~\ref{tab:props})}. We therefore treat measured He/H in the lower excitation parts of NGC 3199 as a lower limit with a systematic uncertainty of up to 0.1 dex, which may also account for the lower He/H of the integrated spectrum relative to the bright limb. 

\begin{figure}
    \centering
    \includegraphics[width=1.0\linewidth]{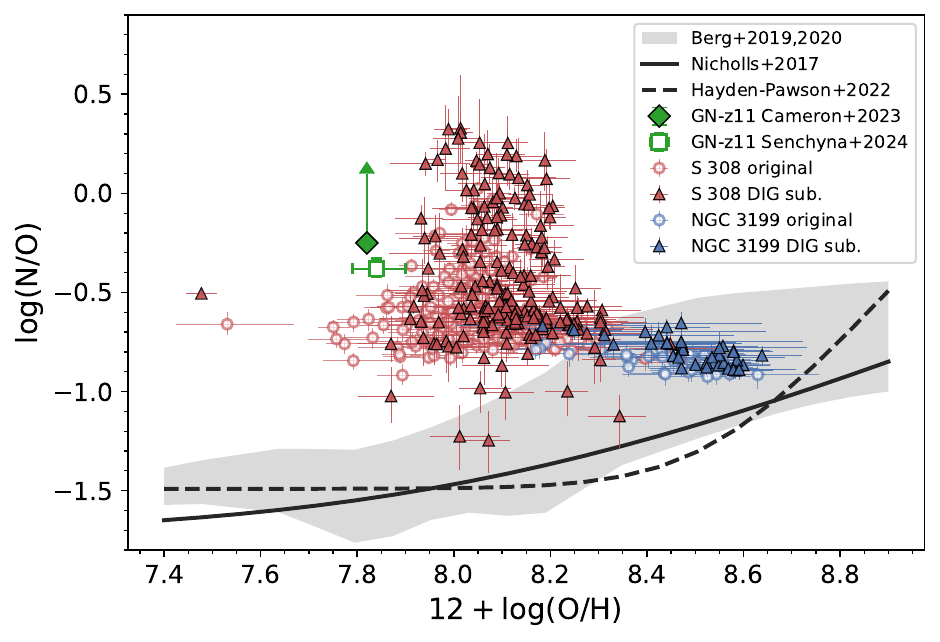}
    \caption{Distribution of the $\rm \log(N/O)$ vs $\rm 12+\log(O/H)$ measurements for individual bins in S~308 (red symbols) and NGC~3199 (blue symbols) compared to the expectation from the chemical evolution models by \citet{Nicholls2017} (solid line), averaged relation for the Local Universe galaxies from \citet{Hayden-Pawson2022} \revone{(dashed line)}, and distribution of the individual \HII\ regions in nearby galaxies from \citet{Berg2019, Berg2020} \revone{(shaded area)}. Filled symbols correspond to the DIG-subtracted measurements, and open symbols show the measurements from the original spectra. DIG subtraction does not substantially affect the distribution. Green symbols show location of the high-z galaxy GN-z11 from \citet{Cameron2023, Senchyna2024}, as discussed in Sec.~\ref{sec:disc:context}}
    \label{fig:no_oh}
\end{figure}

In the end, we calculated the abundances of several chemical elements per bin or in integrated spectra: O, N, S, Ar, Ne, He for both nebulae, and also Cl and Fe for NGC~3199. 
In Table~\ref{tab:phys_and_abund}, we report both measured (from observations, \revone{when available}) and empirical (from temperature-temperature relations) $T_e$ values and the corresponding abundances for the integrated spectra. The propagated errors for the empirical values account for the uncertainty of the coefficients in Eq.~(\ref{eq:t}), but do not account for uncertainty in the systematic offset from the original relations. 
Figs.~\ref{fig:s308_chem}, \ref{fig:ngc3199_chem} in Appendix~\ref{app:maps} show the reconstructed chemical abundance maps. Fig.~\ref{fig:no_oh} compares obtained nitrogen and oxygen abundances with other reference \HII\ regions. \revone{The distribution of measured physical parameters ($E(B-V)$, $n_e$, $T_{\rm high}$) in individual bins is shown in panels (a--c) of Figs.~\ref{fig:s308_phys}, \ref{fig:ngc3199_phys}. The radial and azimuthal distributions of the chemical abundances are given in Figs.~\ref{fig:S308_radial_abund}, \ref{fig:NGC3199_radial_abund}.}  All these figures are analyzed and discussed in the next Section.

\section{Discussion}
\label{sec:disc}

\subsection{Resolved physical properties and chemical abundances}
\label{sec:disc:abund}
\subsubsection{Localized enrichment of the ISM by WR stars}

One way to distinguish if the WR stars have caused localized chemical enrichment is to consider their elemental abundances relative to the expected Galactic radial gradient. 
The two nebulae are located at relatively similar Galactocentric distances, 
at which the characteristic abundances of oxygen and nitrogen are $\rm 12+\log(O/H) = 8.46$ and 8.51 for S~308 and NGC~3199, respectively, and $\rm log(N/O) = -0.85$ for both nebulae,  according to the gradients derived by  \citet{Esteban2018}. 

The oxygen abundance measured for NGC~3199 is similar to or slightly higher (depending on the adopted temperature, see Table~\ref{tab:phys_and_abund}) than expected for its position in the Galaxy. In contrast, S~308 has significantly lower oxygen abundance than its surroundings, by $\sim 0.4$~dex. This may be a consequence of its location as it is $\sim 260$~pc above the Galactic plane, so the average value at its galactocentric distance may not be representative of the local environment above the plane. Alternatively, this could indicate that the material of S~308 is mostly ejecta not yet mixed with the surrounding ISM. NGC~3199, in turn, might exhibit material that is at least partially mixed with the ISM.

Chemical evolution models that imply both primary and secondary nitrogen production predict $\rm \log(N/O) \sim -1.2$ and $-1.5$ for the oxygen abundances measured for NGC~3199 and S~308, respectively \citep[][see Fig.~\ref{fig:no_oh}]{Nicholls2017}, or $\sim -1.2$ for both nebula assuming that the `true' oxygen abundance corresponds to their galactocentric distance. This expectation is consistent with the empirical parameterization of N/O vs O/H by \citet{Hayden-Pawson2022} in the Local Universe. Based on this, $\rm N/O$ is enhanced for both NGC~3199 (by $\sim 0.3$~dex) and S~308 (by up to $0.8-1.1$~dex for the integral spectrum of the region, and $1.3-1.6$~dex in its brightest limb; see Table~\ref{tab:phys_and_abund}).

On the other hand, measurements of N/O in individual \HII\ regions from Local Volume galaxies \citep{Berg2019, Berg2020} reveal systematically higher nitrogen abundances than the parameterization from \cite{Nicholls2017}, and also exhibit a large scatter \citep[see also][]{ValeAsari2016, Vincenzo2016}. Using measurements from \citet{Berg2019, Berg2020} as reference (shaded area in Fig.~\ref{fig:no_oh}), we find that the measured $\rm \log(N/O)$ values for integrated spectra and individual bins in NGC~3199 are generally consistent with what is expected for normal \HII\ regions with their metallicity. The average value of $\rm \log(N/O)$ at the galactocentric distance corresponding to the location of NGC~3199 from \citet{Esteban2018} is also in good agreement with our measurements. Therefore, the average nitrogen abundance for NGC~3199 does not seem to be enhanced with respect to the surrounding ISM or counterpart \HII\ regions. In contrast, S~308 exhibits strong nitrogen overabundance both with respect to \HII\ regions of similar metallicity and to the local ISM given its galactocentric distance in the Galaxy. The S/O abundance is also elevated in the brightest rim of S~308, but in better agreement with typically expected values when measured in integrated spectra. We find that using ICFs from \citet{Delgado-Inglada2014} results in a more homogeneous distribution of S/O, which indicates its variations are likely due to ionization differences, not a real abundance variations. The abundance of other elements (Ne/O, Ar/O, He/H for both nebula and Fe/O, Cl/O for NGC~3199) is consistent with what is typically observed in Galactic and extragalactic nebulae \citep[e.g.][]{Rodriguez2002, Izotov2006, Berg2020, Orte-Garcia2025}. In particular, we do not see He/H enrichment in S~308, contrary to what was reported by \citet{Esteban1992}. 

We find a clear enhancement in the absolute nitrogen abundance, $12+\log({\rm N/H})$, only in the brightest limb of S~308 (see Table~\ref{tab:phys_and_abund}). In the integrated spectrum of S~308, the inferred nitrogen abundance, $12+\log({\rm N/H})_{\rm obs} = 12+\log({\rm O/H})+\log({\rm N/O}) \sim 7.59$, is very similar to the expected ISM value at the corresponding Galactocentric distance, based on \citet{Esteban2018}. We find a similar agreement for both the integrated spectrum and the brightest limb of NGC~3199. This suggests that the CNO-processed material is substantially diluted when averaged over the entire nebular extent, and thus its excess cannot be measured directly, even though the enhanced N/O ratio still produces a clear contrast with the surrounding ISM. In contrast, the brightest limb of S~308 has $12+\log({\rm N/H})_{\rm obs} \sim 8.11$, which is $\sim0.5$ dex higher than the expected ISM value. We can therefore estimate whether the nitrogen produced and released by the WR star alone can account for the observed nitrogen overabundance in this region.

 %Following a similar approach as in \citep{Brinchmann2008}, 
 We estimate the mass of excess nitrogen in the nebula relative to the surrounding ISM as
\begin{equation}
    \Delta M_{\rm N} = \frac{m_{\rm N}}{m_{\rm H}}X_HM_{\rm ion}\Delta({\rm N/H}),
    \label{eq:mass_n}
\end{equation}
where $m_{\rm N}$, $m_{\rm H}$ are the masses of the nitrogen and hydrogen atoms, $X_H \sim 0.7$ -- the mass fraction of hydrogen in ISM, $M_{\rm ion}$ is the total mass of the ionized gas and $\Delta({\rm N/H}) = ({\rm N/H})_{\rm obs}-({\rm N/H})_{\rm ISM}$ is the difference between the measured nitrogen abundance and that corresponding to the local, unperturbed ISM. With this definition, $\Delta M_{\rm N}$ represents the excess nitrogen relative to a cloud containing the same mass of hydrogen but having the chemical composition of the surrounding ISM.  
The mass of ionized gas within the aperture correlates with the \Ha\ brightness and is estimated for the entire nebula in Sec.~\ref{sec:disc:coupling}. Assuming that the brightest limb has the same density as the volume-averaged nebula, we obtain an excess nitrogen mass of $\Delta M_{\rm N} \sim 0.055~M_\odot$. This should be regarded as an upper limit, since the density in the bright limb is likely higher than the volume-averaged density and the corresponding gas mass is therefore likely lower (according to Eq.~\ref{eq:mass_ion}). 
We can estimate the mass of material injected by WR~6 over the lifetime of the bubble as $M_{\rm ej} \sim \dot{M}_{w}t$, where $t \sim 0.85 \times 10^5$~yr (see Sec.~\ref{sec:disc:coupling}). Adopting the chemical composition of the WR ejecta corresponding to the surface abundance of a rotating solar-metallicity star in the middle of the \revone{late WN (WNL)} stage, based on the model grids of \citet{Georgy2012}, with a nitrogen mass fraction of $\log(X_{\rm N}) \sim -2.1$ from their Fig.~6, we estimate the total mass of nitrogen ejected by WR~6 as $M_{\rm N,ej}
=
X_{\rm N}M_{\rm ej}
\sim 0.007~M_\odot$. 
This value is significantly lower than the inferred $\Delta M_{\rm N}$. Therefore, unless the bright limb is substantially denser than the volume-averaged nebula, as emphasized below, and hence contains considerably less ionized gas, the current WR ejecta alone cannot account for the observed nitrogen excess in the bright limb of S~308. The observed enrichment therefore likely requires a contribution from material ejected during an earlier evolutionary phase, such as the RSG phase.

\subsubsection{Temperature, density and chemical abundance inhomogeneities}
\label{sec:disc:inhomogeneities}

\begin{figure}
    \centering
    \includegraphics[width=\linewidth]{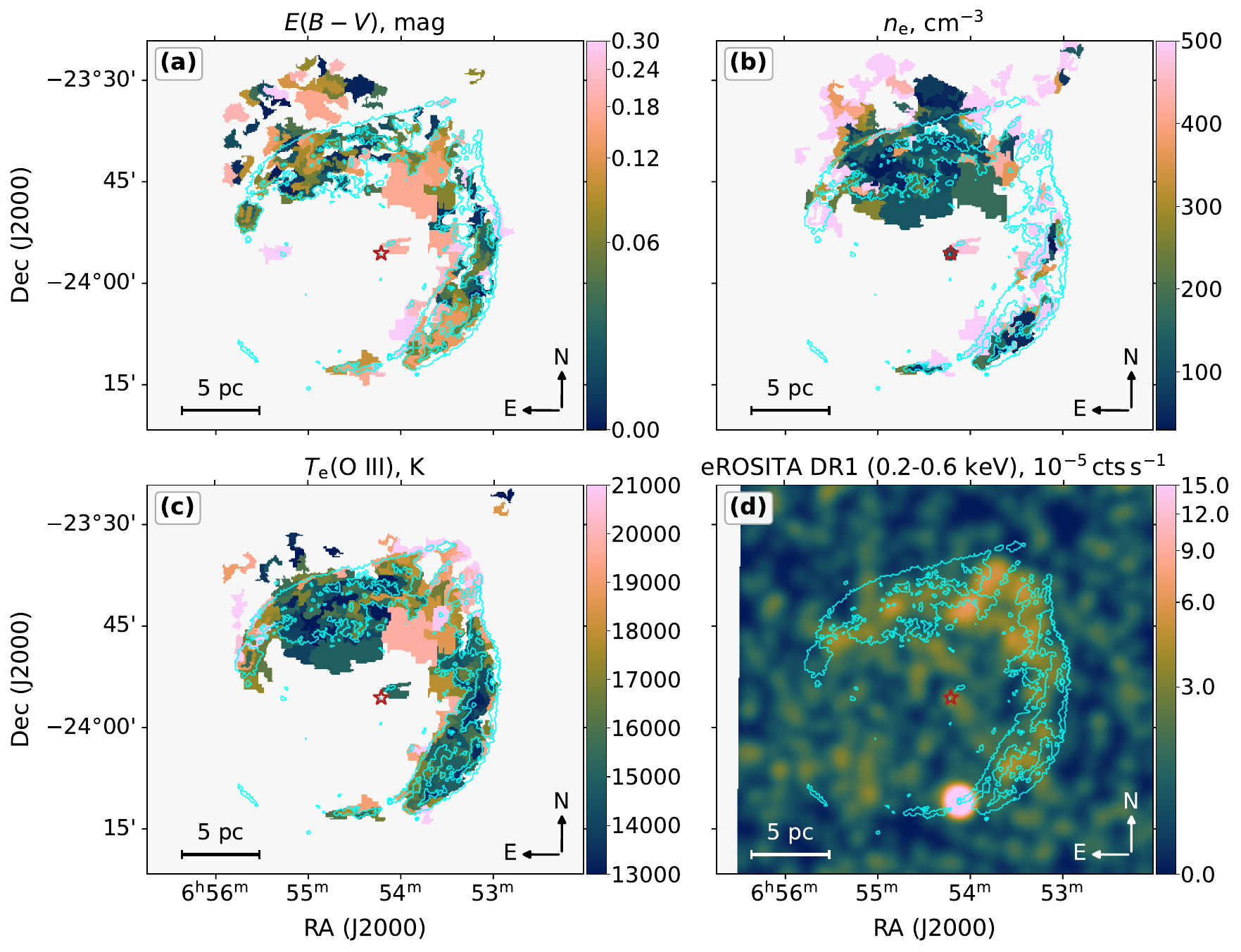}
    \caption{Physical properties of S~308 measured in bins: E(B-V), electron density and temperature (panels a--c). Only bins with $S/N>3$ in involved emission lines are shown. Panel d shows the soft X-ray emission from eRosita.  Contours show the \OIII\ \revone{brightness distribution, corresponding to levels $\rm [3, 6, 12, 24] \times 10^{-16}\ erg\ s^{-1}\ cm^{-2}\ arcsec^{-2}$}. Star sign denotes the location of the WR star.}
    \label{fig:s308_phys}
\end{figure}

\begin{figure}
    \centering
    \includegraphics[width=\linewidth]{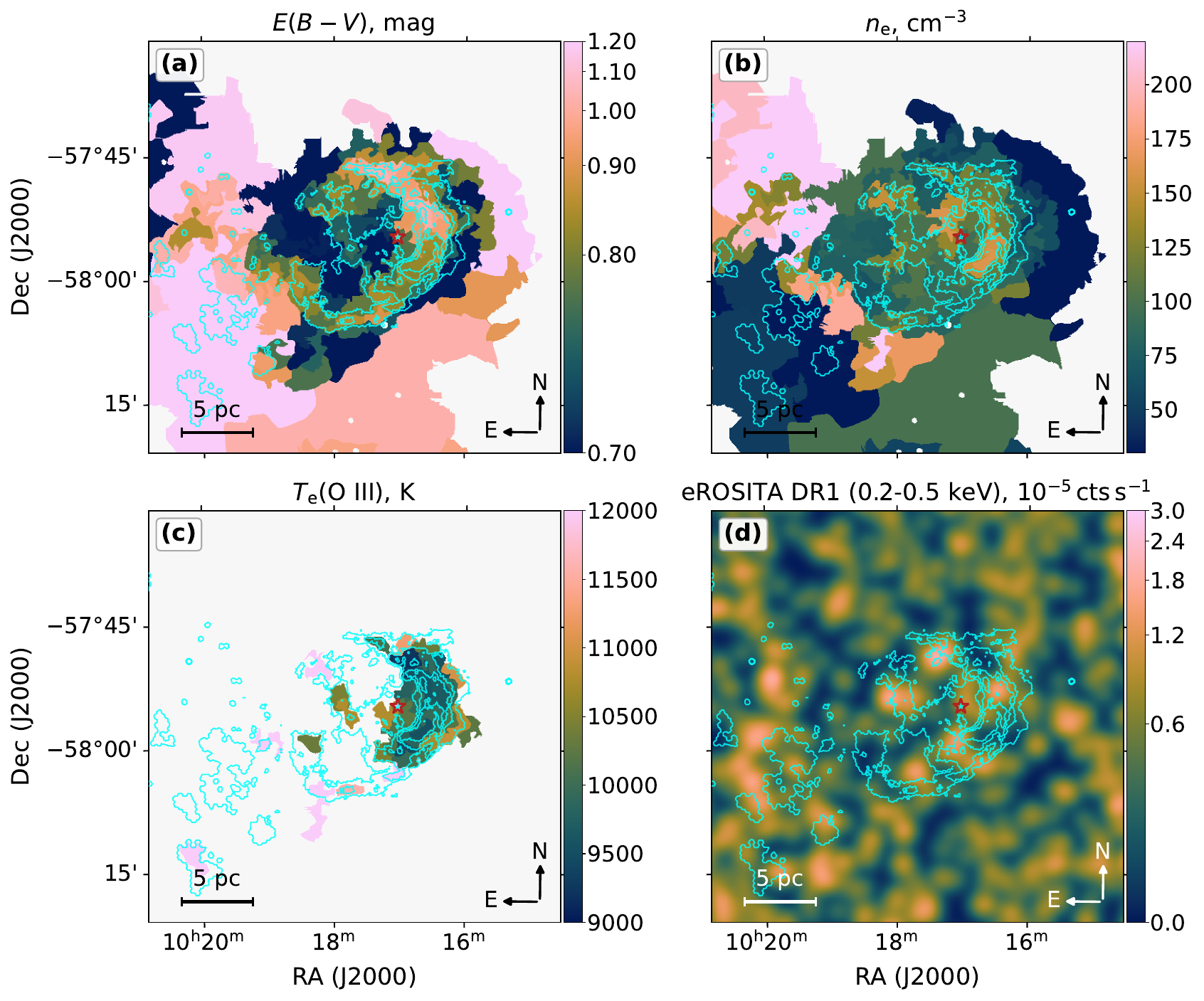}
    \caption{Same as in Fig.~\ref{fig:s308_phys}, but for NGC~3199. Contours show the \Ha\ \revone{brightness distribution, corresponding to levels $\rm [8, 16, 32, 64] \times 10^{-16}\ erg\ s^{-1}\ cm^{-2}\ arcsec^{-2}$}. }
    \label{fig:ngc3199_phys}
\end{figure}

\begin{figure*}
    \centering
    \includegraphics[width=0.8\linewidth]{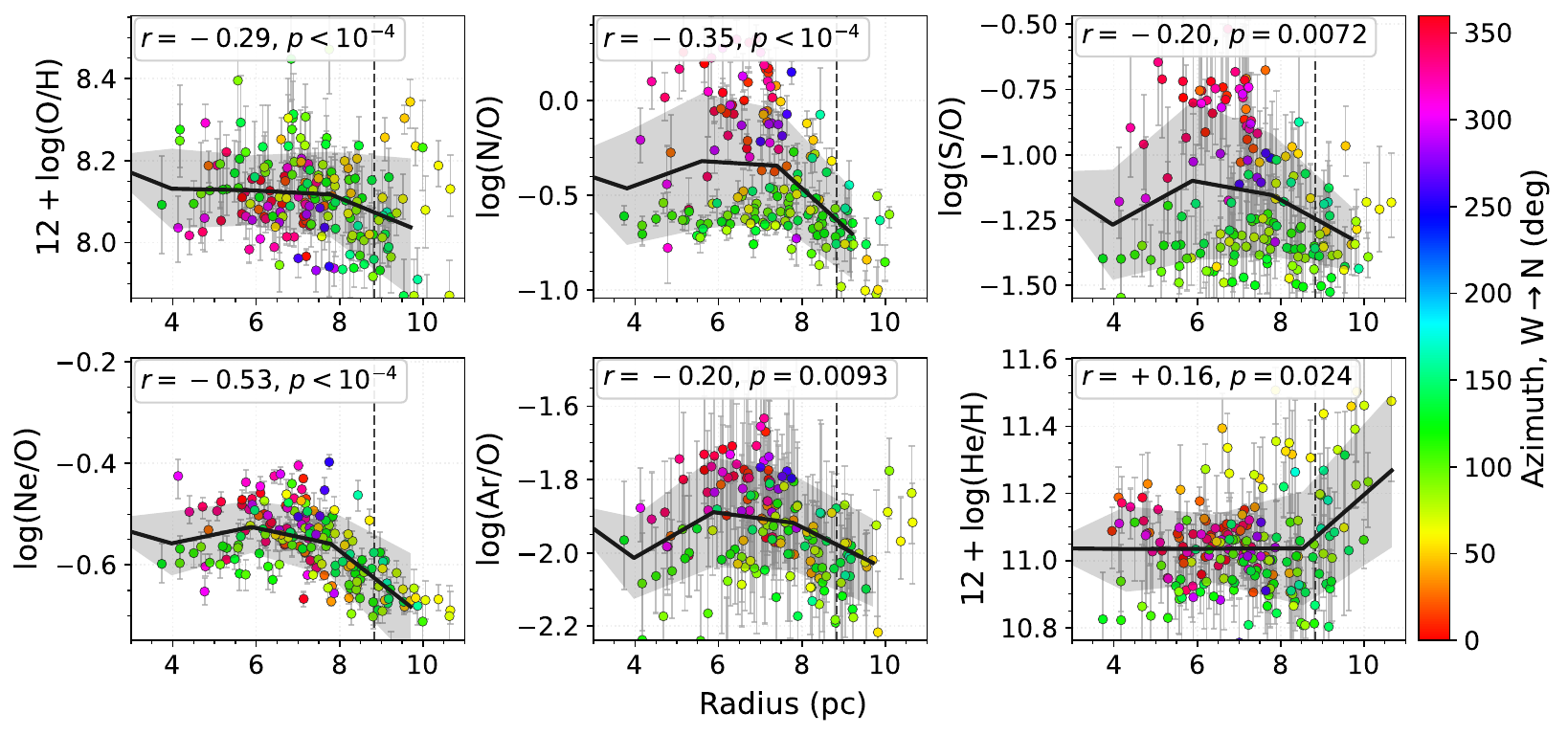}
    \caption{Radial distribution of abundances for S~308 bins from WR star position color coded according to their azimuth (from West to North direction). Pearson correlation coefficient $r$ and p-value are provided. Black solid line and gray shaded areas show the average distribution and standard deviation. Vertical line denotes the radius of the nebula.}
    \label{fig:S308_radial_abund}
\end{figure*}

\begin{figure*}
    \centering
    \includegraphics[width=0.95\linewidth]{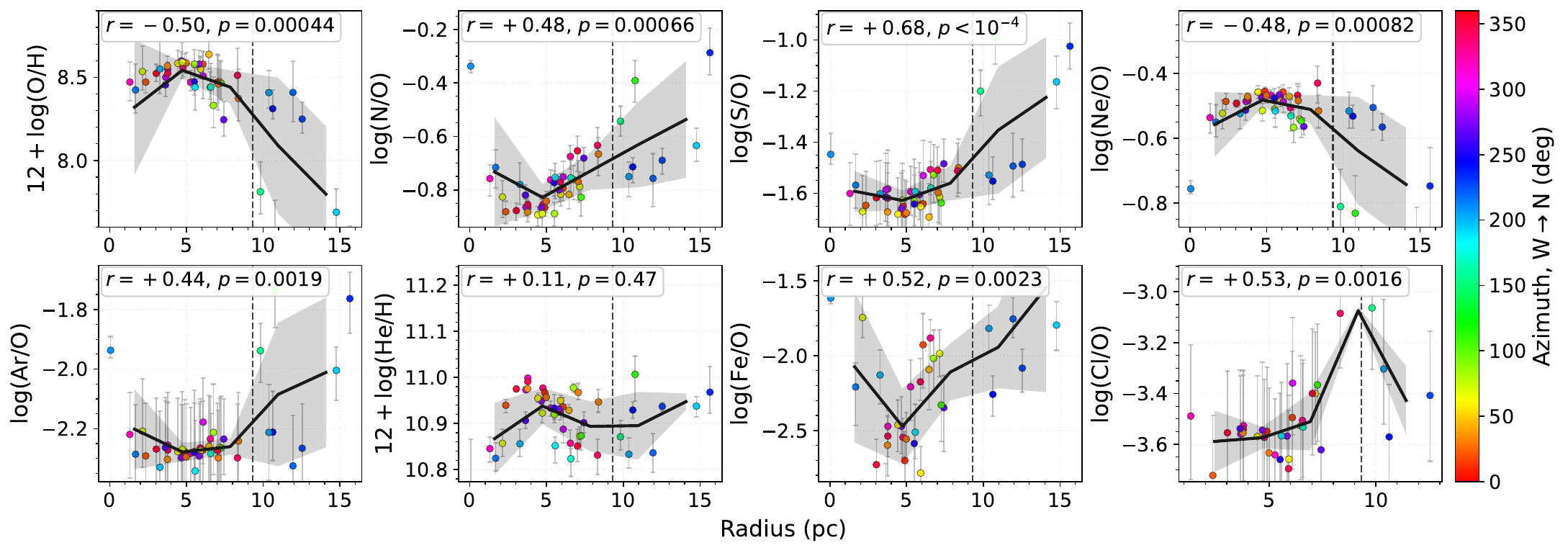}
    \caption{Same as in Fig.~\ref{fig:S308_radial_abund} but for NGC~3199.}
    \label{fig:NGC3199_radial_abund}
\end{figure*}

The physical structure and chemical composition of both nebulae is clearly inhomogeneous, as follows from Figs.~\ref{fig:s308_phys}--\ref{fig:NGC3199_radial_abund}. Considering the spatial distribution of the physical properties, we emphasize several features. First, the electron temperature in S~308 has a clear peak in the northwest part of the nebula (Fig.~\ref{fig:s308_phys}c), where a structure resembling the blowout of the hot gas is observed. Such a peak in temperature distribution is observed also in the original, non-DIG-subtracted data, and even in the non-binned measurements from individual fibers. Interestingly, this peak coincides with the brightest area of diffuse soft X-ray emission in \citet{Camilloni2024}. We show eRosita DR1 0.2-0.6 keV data underlying the analysis of that paper in Fig.~\ref{fig:s308_phys}d. The soft X-ray emission is observed in the bubble, with a clear peak at the same location where we identify a particularly hot region in our $T_e$ map. Therefore, this observed peak of temperature and presence of hot X-ray emitting plasma in the same area are likely related and could indicate the leakage of hot gas from the bubble. Interestingly, this hot region is also well aligned with the lowest local \HI\ density, which origin was interpreted by \citet{Arnal1996} as indication of the non-isotropic stellar wind. The temperature distribution in NGC~3199 is more homogeneous, although a slight increase of $T_e$, by $\sim 500-900$~K, is seen in its eastern (fainter) part in Fig.~\ref{fig:ngc3199_phys}c. We do not see soft X-ray emission in eRosita data (panel d), but deeper XMM-Newton observations by \citet{Toala2017} clearly revealed it in this eastern area of the bubble (see their Fig.~3). Therefore, again, the slight temperature increase is consistent with the X-ray observations. 

The electron density measured for the shell of S~308 from the non-DIG-subtracted data is typically close to the low-density limit and does not exhibits measurable inhomogeneities. However, after DIG removal, the typical density of the shell appears to be high -- several hundreds of cm$^{-3}$ (Table~\ref{tab:phys_and_abund} and Fig.~\ref{fig:s308_phys}b). Nevertheless, the uncertainty of these estimates are comparable to the values themselves, so we cannot make a conclusion about the real density of the shell. 
The density structure in NGC~3199 is clearly inhomogeneous, with a small shell of denser gas surrounding the WR~18 star (Fig.~\ref{fig:ngc3199_phys}b) embedded in the more homogeneous lower-density gas. The extinction map for NGC~3199 (panel a) shows higher $E(B-V)$ values at the north-western part of the nebula. The more dusty and denser region corresponds to the bright limb and traces the swept-up gas. In contrast, extinction in S~308 is relatively low and more homogeneously distributed, with the local peaks having high uncertainties and thus not reliably tracing the dust variation.

The radial and azimuthal variation of chemical abundances are shown in Fig.~\ref{fig:S308_radial_abund}, \ref{fig:NGC3199_radial_abund} (see also spatial distribution per bin in Figs.~\ref{fig:s308_chem}, \ref{fig:ngc3199_chem}). In these plots, the radius corresponds to the separation between the bin's centers and the WR star, and azimuthal angle of each bin relative to the WR star is counted from West to North. For S~308, inhomogeneous distributions of N/O, S/O are evident, with the other elements distributed relatively homogeneously within the errors, although O/H and Ne/O exhibit slight radial gradient. Both N/O and S/O exhibit their highest values at the south-western rim of the bubble (shown in red), which are higher by $\sim 0.8$~dex than in the northern region (corresponds to green points). This northern region is probably highly contaminated by the background nebula (we think it is probably background because there is no excess in $E(B-V)$ in this direction). However, even in the radii that are not affected by it, the N/O and S/O are clearly lower than in the western brightest shell. For NGC~3199, the azimuthal distribution of the chemical abundances is uniform. At the same time, at larger radii, corresponding mostly the eastern (fainter) part of the nebula, we do see decrease of O/H accompanied by a slight increase of N/O and S/O. This could mean that the metals are more mixed with the ISM in NGC~3199 than in S~308. In S~308, we probably see the ongoing process of mixing proceeding asymmetrically, or resulting from the non-isotropic wind.  

The derived S/O variations seen in Figs.~\ref{fig:S308_radial_abund}, \ref{fig:NGC3199_radial_abund} likely resulted from the varying ionization structure of the nebulae, and not from the real abundance measurements. Indeed, we inspect the ionic $\rm S^+/O^+$ abundances and S/O derived with \citet{Delgado-Inglada2014} ICFs and found that they do not reveal such prominent variations. The behavior of relative abundances of other elements, including N/O, is more consistent between different ICFs.

\subsection{Are WR~18 and WR~6 runaway stars?}
\label{sec:disc:runaway}

\begin{figure}
    \includegraphics[width=\linewidth]{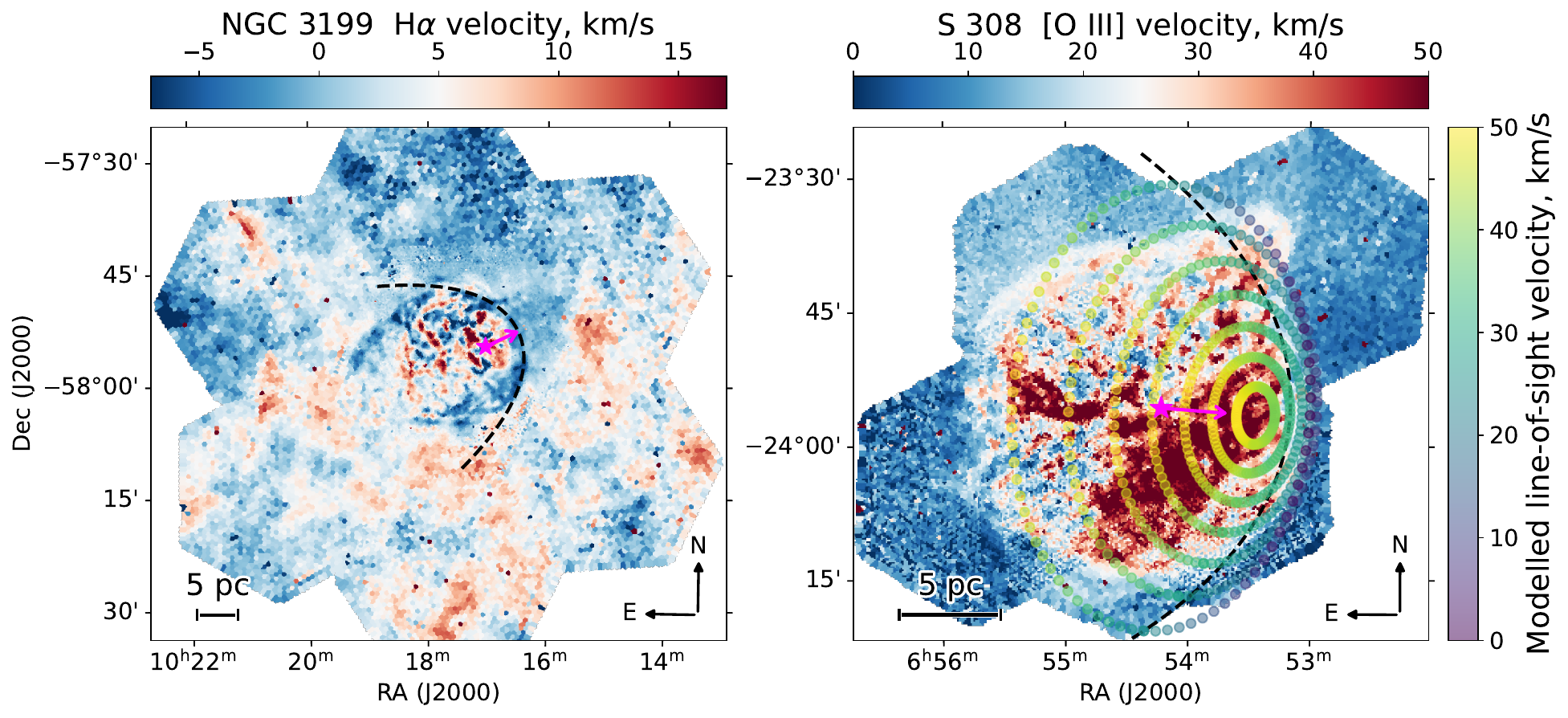}
    \caption{Observed velocity fields in the \Ha\ line for NGC~3199 (left) and the \OIII\ line for S~308 (right), together with the bow-shock fronts defined by Eq.~\ref{eq:bowshock_R} (dashed lines). Magenta stars mark the positions of WR~18 and WR~6. For WR~18/NGC~3199, we show the model best matching the blue-shifted arc, which requires the star to move with supersonic velocity and is therefore inconsistent with its measured peculiar motions (see text). For WR~6/S~308, we show the model corresponding to the measured proper motions. \revone{Magenta arrows show the directions of the stars' motion adopted for the models (coinciding with the observed and corrected for Galactic rotation proper motions for WR~18 and WR~6, respectively).} The colored circles in the right panel indicate the projected line-of-sight model velocities, assuming an amplitude and centroid similar to those of the observed velocities. 
     }
    \label{fig:bowshock}
\end{figure}

As outlined in Sec.~\ref{sec:intro:objects}, the runaway status of WR 18 and WR 6 remains disputed. The LVM velocity fields (first-moment maps) of NGC 3199 reveal a coherent arc-like structure that is blue-shifted by $\sim10-15$~km\,s$^{-1}$   relative to the systemic velocity of the nebula and seen in multiple emission lines, including \Ha\, shown in Fig.\ref{fig:bowshock}. This structure follows the bright western rim over more than $180\degr$ in azimuth, curves inward toward WR\,18, and is separated from the star by $R_0\simeq4.3$~pc. Both the shape and the velocity offset are what one expects for the leading edge of a wind bow shock driven by a moving star. This motivated us to perform a proper-motion analysis similar to those presented by \cite{Toala2017} and \citet{Gvaramadze2020} to assess whether their conclusions were not affected by the substantially larger uncertainties in the distance and proper-motion measurements of \textit{Gaia} DR1/DR2 relative to the latest DR3 release \cite{Gaiadr3}, and to consider WR stars' peculiar motions in the context of the ionized-gas kinematics.

Given the velocity and orientation of the WR stars' motion, one can predict
the shape of the bow shock produced as a star moves through an initially
homogeneous ISM. According to the analytical solution of \citet{Wilkin1996},
the shape of a stellar-wind bow shock in the thin-shell limit is described by
\begin{equation}
  R = R_0 \csc\theta \sqrt{3\,(1-\theta\cot\theta)},
  \label{eq:bowshock_R}
\end{equation}
where $R$ is the distance from the source at which the bow shock is observed
at an azimuthal angle $\theta$, measured relative to the direction of the
star's motion, $\theta_0$. Following the model of \citet{Baranov1971}, the stand-off radius $R_0$ (corresponding to $\theta = 0$) is determined by the
balance between the ram pressure of the stellar wind and the ram and thermal
pressures of the incoming ISM. It can be expressed as 
\begin{equation}
  R_0 = \sqrt{\frac{\dot{M}_{\rm w} \varv_\infty}{4\pi \rho_{\rm amb} \varv_*^2}},
  \label{eq:bowshock_R0}
\end{equation}
where $\varv_*$ is the space velocity of the star relative to the ambient
medium, and $\rho_{\rm amb} = \mu m_{\rm H} n_{\rm amb}$ with $\mu = 1.4$.

The stellar wind parameters $\dot{M}_{\rm w}$ and $\varv_\infty$, listed in
Table\ref{tab:props}, are taken from \citet{Lefever2026}, who assumed that both
WR stars are single. The ambient volume density $\rho_{\rm amb}$ is difficult to measure directly from optical observations. The ISM within the WR bubbles is
compressed by the stellar wind, whereas the electron density $n_{\rm e}$ of the
unperturbed medium outside the bubble is typically close to the low-density
limit and does not necessarily represent the volume-averaged density. We estimate
the ambient electron density $n_{\rm e,amb}$ by assuming that the material in
the brightest part of the shell consists of gas swept up by the expanding
bubble, while the gas outside the shell remains unperturbed and moves at the
sound speed of the ionized ISM, $c_{\rm s} \simeq 12~\kms$).
For
isothermal radiative shocks \citep[e.g.][]{Dyson1997}, this gives $n_{\rm e,shell}/n_{\rm e,amb} \simeq
(V_{\rm exp}/c_{\rm s})^2$. For NGC\,3199,
$n_{\rm e,shell} \sim 120$~cm$^{-3}$ and $V_{\rm exp} \simeq
30-50\kms$ (Sec.~\ref{sec:kinematics}) imply $n_{\rm e,amb} \simeq
7-19$~cm$^{-3}$. This density range is consistent with
the volume-averaged estimate (see Sec.~\ref{sec:disc:coupling}) and is also
consistent with the nebula's location near the Galactic plane and the dense,
dusty rim observed in the infrared \citep{Toala2015, Toala2017}.

By inverting Eq.~\ref{eq:bowshock_R0}, we estimate the stellar velocity needed
to produce the observed arc. The model given by Eqs.~\ref{eq:bowshock_R} and
\ref{eq:bowshock_R0} -- shown as the black dashed line in
Fig.~\ref{fig:bowshock} (left panel) -- matches the front of the arc when the stand-off radius
is $R_0 \simeq 4.3$~pc and $\theta_0 \simeq 25-35\deg$. Combined with the density
estimates, this requires $\varv_* \simeq 14-24 \kms$, and a peculiar transverse velocity of $\varv_{\rm tr,pec} \sim 10-17 \kms$, assuming that the star's motion is inclined by no more than 45$\degr$ relative to the
sky plane. Thus, a WN4 star moving at a velocity below $ 30\kms$ -- the threshold
typically adopted for runaway stars -- and only slightly above the sound speed can
produce a bow shock whose shape is consistent with our observations.

The proper motions of WR\,18 measured in \textit{Gaia} DR3 are
$(\mu_\alpha, \mu_\delta) = (-6.046\pm0.013, 3.625\pm0.011)$~mas\,yr$^{-1}$,
corresponding to a transverse velocity of $\sim91 \kms$ relative to the LSR
(adopting the peculiar solar motions from \citealt{Schonrich2010}) and directed at an angle $\theta_0 \sim 35^\circ$ from west towards north. This direction is consistent with that reported by \citet{Toala2017}. To assess the motion of the star through the local ISM, we must derive its peculiar transverse velocity relative to the bulk motion at its Galactic position. We therefore correct the measured proper motion for Galactic rotation, adopting a flat rotation curve with a solar rotational velocity of $V_\odot = 236 \kms$ \citep{Reid2019} and a Galactocentric distance of $R_\odot = 8.178$~kpc \citep{GRAVITYCollaboration2019}. The resulting value is
$\varv_{\rm tr,pec} = 2.4 \pm 0.3 \kms$. 
Hydrodynamical simulations indicate
$6-8~\kms$ non-axisymmetric streaming motions near the solar circle \citep{Hunter2024a}. We therefore adopt $\pm8$~km\,s$^{-1}$ as the systematic uncertainty of the rotational model and, consequently, of our $\varv_{\rm tr,pec}$ measurements. Thus, according to the \textit{Gaia} DR3 measurements, WR~18 has only a small peculiar velocity relative to the Galactic bulk motion and cannot be considered as a runaway. Moreover, it could reach the minimum $\varv_{\rm tr,pec} \sim 10\kms$ required by the considered bow-shock model only in the unlikely event that the upper limit of the systematic uncertainty corresponds to the actual velocity. This low peculiar velocity is consistent with the finding of \citet{Toala2017} that the proper motion of WR~18 is similar to that of the surrounding stars. 

Therefore, neither the arc in the velocity field surrounding WR~18 nor the crescent-shaped NGC~3199 nebula can be attributed to a bow shock caused by the motion of WR~18, which is moving too slowly through the ISM. Instead, these structures may result from the interaction of the stellar wind with an inhomogeneous ISM containing a pre-existing density gradient and dense substructures. \citet{Toala2017} argued, based on the warm dust distribution in \textit{Herschel} data (see their Fig.~6), that the ISM in NGC~3199 may already have been highly structured before the onset of the WR wind. This interpretation is consistent with our mapping of electron density and extinction, which reveals variations both inside and outside the nebula (see Fig.~\ref{fig:ngc3199_phys} and Sec.~\ref{sec:disc:inhomogeneities}). Indeed, the approaching side of a shell expanding into a stratified medium could indeed develop a paraboloidal shape resembling the bow-shock surfaces typically expected in such systems \citep[e.g.][]{Comeron1997, Dyson1997}. 

Our ionized-gas kinematics provide an additional constraint: the swept-up dense wall must be inclined to the line of sight to produce the blue-shifted arc in the velocity field. Alternatively, an anisotropic wind from WR~18, and likely from its precursor RSG stage, preferentially directed toward us could explain both the blue-shifted velocities in the arc and the high-velocity blue-shifted components in the line profiles shown in Fig.~\ref{fig:kinematics}. 
Additionally, photoevaporation from the dense western rim into the low-density environment outside NGC~3199 \citep[e.g.][]{Henney2005} could contribute to these features and to the coherent blue-shifted velocities measured just outside the western bright limb, coincident with the filaments seen in \OIII\ (Fig.~\ref{fig:color}, \ref{fig:o3maps_bins}, and Sec.~\ref{sec:ionization}). Ionized gas leaving the surface of the denser swept-up shell to the west can be accelerated, with the flow directed towards the observer if the shell is inclined.

The situation for WR\,6 is different. Its proper motions, ($\mu_\alpha$, $\mu_\delta$) = ($-4.322 \pm 0.024$, $3.098 \pm 0.033$)~mas~yr$^{-1}$, correspond to $(\varv_\alpha,\ \varv_\delta) \simeq (-26.2,\ 22.1)\ \kms$ and a transverse velocity of $\varv_{tr} \simeq 34 \kms$ relative to the LSR. In this case, the correction for the solar peculiar motion is small, amounting to 4.7 and 0~$\kms$ in the RA and Dec directions, respectively. 
After correcting for Galactic rotation, we obtain
$\varv_{\rm tr,pec} = 18.8 \pm 1.5 \kms$ -- a significant peculiar
motion that exceeds the $\pm8~\kms$ systematic floor by a factor of
$\sim2.5$. Its direction, $\theta_0 \simeq -5\degr$ measured from west towards
north, points almost directly toward the brightest rim of S\,308. This direction agrees well with the result obtained by \citet{Gvaramadze2020} from \textit{Gaia} DR2 data, but differs significantly from the direction inferred from earlier \textit{Hipparcos} measurements. However, our measured transverse peculiar velocity is $\sim 1.8$ times lower than \revone{estimate by \citet{Gvaramadze2020}}, most likely because of differences in the adopted distance. In the absence of a measured radial velocity for WR~6, we assume that it equals the systemic velocity of the S~308 nebula, $\sim 17 \kms$ (see Fig.~\ref{fig:kinematics}). This yields an estimated stellar space velocity of $\varv_* \sim 25 \kms$. Although this is slightly below the typically adopted $30 \kms$ threshold for runaways, WR~6 can reasonably be classified as a `walkaway' star. 

Unlike NGC\,3199, S\,308 shows no obvious signature of a bow shock in either its observed velocity field or its brightness distribution. Nevertheless, we can test whether a bow shock produced by WR~6 is broadly consistent with the observations. Assuming\footnote{The measured electron density in the shell before DIG subtraction is typically close to this
low-density limit. After DIG subtraction, the formally high density values derived in most bins have comparable errors, and the most reliable measurements obtained for a small number of bins also correspond to a low limit.} $n_{\rm e,shell} \sim 30$~cm$^{-3}$ and
$V_{\rm exp} \sim 55-65$~km\,s$^{-1}$ \revone{(Sec.~\ref{sec:kinematics})}, we estimate the ambient
density to be $n_{\rm e,amb} \lesssim 1.0-1.4$~cm$^{-3}$. This agrees with the volume-averaged density derived in Sec.~\ref{sec:disc:coupling} and appears reasonable, given that WR\,6 is located $\sim260$~pc above the Galactic plane. For
$\varv_* = 25$~km\,s$^{-1}$, Eq.~(4) gives $R_0 \simeq 6.4$~pc.

Fig.~\ref{fig:bowshock} (right) compares the corresponding bow-shock
model with the observed velocity field of S~308. The modelled shape coincides reasonably well with the location of the bubble shell. Thus, in S\,308, the putative bow shock and the wind-blown shell occupy the same surface, making it difficult to identify a separate kinematic feature. In addition, the low ambient density would make such a shock intrinsically faint. Nevertheless, the observed and projected bow-shock model velocities are in qualitative agreement. This suggests that the excess
of red-shifted velocities observed in the [\ion{O}{iii}] line (Fig.~\ref{fig:kinematics})
could be partially explained by a bow shock, particularly because the high-excitation
[\ion{O}{iii}] line is a better tracer of shocks than Balmer or nitrogen lines.

In conclusion, our analysis indicates that neither WR\,18 nor WR\,6 is a runaway
star. After differential Galactic rotation is removed, WR\,18 is
consistent with pure corotation, confirming the result of \citet{Toala2017} with substantially improved astrometry. WR\,6 has a significant but modest peculiar
transverse velocity, placing it in the `walkaway' rather than runaway
category. The blue-shifted arc of NGC\,3199 nevertheless remains a clear signature of the interaction between the star, its wind, and an
inhomogeneous ambient medium. This structure can be explained by an inclined,
swept-up dense shell wall expanding into a strong ambient density
gradient.

\subsection{Coupling efficiency of mechanical stellar feedback}
\label{sec:disc:coupling}

Stellar feedback, in the form of winds, radiative and thermal pressure, and subsequent supernova explosions, shapes the ISM of galaxies on scales much larger than those considered here  \citep[see, e.g., reviews by][]{Schinnerer2024, Hunter2024}. The coupling efficiency of mechanical stellar feedback -- i.e. how much energy injected by stellar sources remains in the ISM in a form of kinetic energy to power bubble expansion or developing turbulence -- is among the key parameters required to reproduce realistic ISM structures. Different models predict efficiencies of 1\% up to 40\% for small bubbles and large-scale superbubbles, while observations of extragalactic superbubbles suggest typical values of  $\sim 10-20$\% \citep{Egorov2023}. However, this estimate may be an order of magnitude lower depending on the assumed density and filling factor, which are difficult to constrain in barely resolved extragalactic studies. It is thus interesting to compare these estimates with those for well-resolved bubbles around individual massive stars, such as in our study.

The coupling efficiency can be estimated as $\eta = E_{gas}/E_{stars}$, where $E_{gas}$ and $E_{stars}$ correspond to the kinetic energy of the bubble and total energy injected by the powering star. 
The stellar wind parameters, including the mass-loss rate  $\dot{M}$ and terminal velocity $\upsilon_\infty$, are well characterized by \cite{Hamann2019}, and recently revised by \cite{Lefever2026} (see Table~\ref{tab:props}). 
They result in the mechanical luminosity of the wind $L_w = \frac{1}{2} \dot{M}\upsilon_\infty^2 \simeq 7.7\times 10^{36}$ and $1.6\times 10^{37} \ergs$ for WR~6 (S~308) and WR~18 (NGC~3199), respectively. 
Using the measured expansion velocities (Sec.~\ref{sec:kinematics}) and equivalent circular radii of  $R_{circ}\sim 8.5$~pc and 9.4~pc we estimate the kinematic ages from the \citet{Weaver1977} solution for an expanding bubble in the adiabatic stage: $R(t) \sim t^{0.6}$, and thus $V_{exp}(t) \simeq 0.6 R(t)/t$. This yields $t_{kin} = 0.6 R/V_{exp}$, which gives us $t_{kin} \sim 0.85\times10^5$~yr for S~308, and  $t_{kin} \sim 1.95\times10^5$~yr or  $t_{kin} \sim 0.9\times10^5$~yr for NGC~3199 (depending on whether we adopt a lower or higher expansion velocity, see Sec.~\ref{sec:kinematics}). These values are consistent with previous estimates for \revone{S~308} and are only slightly lower for \revone{NGC~3199} \citep{Treffers1982, Chu1982a}. Assuming that the derived $L_w$ values represent the mean luminosities throughout the WR phase, the total injected energies are $E_{star} \simeq 2.1\times10^{49}$ for WR~6 and $9.8\times10^{49}$ for WR~18, or $4.5\times10^{49}$ when adopting the higher expansion velocity.

 To measure the kinetic energy of the bubbles, we need to know their gas mass, which can be computed as $M_{ion} = \mu m_H \langle n_e \rangle V$, where V is the volume of the nebula, $\langle n_e \rangle$ -- its volume-averaged electron density, $m_H$ is the mass of a hydrogen atom, and $\mu = 1.27$ accounts for a singly ionized helium contribution. Following \cite{Egorov2023}, this can be translated to the form dependent on the \Ha\ luminosity $L({\rm H\alpha})$, or equally on the total reddening-corrected \Ha\ flux $F({\rm H\alpha})$ and distance $D$ as: 
 \begin{equation}
     M_{\rm ion} \simeq 2.93\times10^{-5} \frac{F({\rm H\alpha})}{\rm 10^{-16} erg\ s^{-1}\ cm^{-2}}\left(\frac{D}{\rm kpc}\right)^2\left(\frac{\langle n_e \rangle}{\rm cm^{-3}}\right)^{-1}M_\odot.
     \label{eq:mass_ion}
 \end{equation}
The volume-averaged electron density is typically much lower than what we measure from \SII\ lines (see Sec.~\ref{sec:abund}) because the latter is sensitive to relatively dense clumps. Their ratio constrains the filling factor, including the clumping factor, the inner cavity fraction, and the optical depth (in the matter-bounded case). Assuming a spherical shape of the bubbles, we can estimate the volume-averaged electron density as 
\begin{equation}
    \langle n_e \rangle = \sqrt{\frac{3Q(H^0)}{4\pi R_{circ}^3\alpha_B}}\simeq1.36\times10^{-16}\left(\frac{L({\rm H\alpha})}{\rm erg s^{-1}}\right)^{0.5}\left(\frac{R_{circ}}{\rm pc}\right)^{-1.5} {\rm cm^{-3}},
\end{equation}
 where $Q(H^0)$ is the rate of hydrogen-ionizing photons in the region, and $\alpha_B$ is the case B recombination coefficient. Using the measured \Ha\ flux and bubble size, we derive $\langle n_e \rangle$ and $M_{\rm ion}$, then calculate the bubble kinetic energy as $E_{gas} = 0.5M_{\rm ion} V_{exp}^2$ and compare it with $E_{star}$ to determine the coupling efficiency. 

With the reddening-corrected $L({\rm H\alpha})$ measured for integrated DIG-subtracted spectra, we estimate volume-average $\langle n_e \rangle \sim 1.6$~cm$^{-3}$ and 16~cm$^{-3}$ for S~308 and NGC~3199, which is significantly less than what we measure from \SII\ lines, as expected, and higher than our estimate of ambient density in Sec.~\ref{sec:disc:runaway}. The corresponding gas kinetic energy is $E_{kin} \sim 4.6\times10^{48}$~erg for S308, and  $E_{kin} \sim 1.5(4.2)\times10^{49}$~erg for NGC~3199 assuming a low (high) estimate of the expansion velocity. 

The values we obtain for $E_{gas}$ and $E_{star}$ give us the coupling efficiency of mechanical feedback $\eta \sim 22$\% for S~308, and $\eta \sim 15$\% or 93\% for NGC~3199. The latter value implies high $V_{exp}\sim 50\kms$, which we argued is less consistent with the observed 2D kinematics (Sec.~\ref{sec:kinematics}), and thus the former estimate is more likely. These values agree surprisingly well with the estimates obtained by \citet{Egorov2023} for much larger (hundreds pc) extragalactic superbubbles driven by SN and pre-SN feedback from multiple star clusters and significantly exceed the values typically predicted by simulations for stellar wind of individual massive stars (for instance, $<1$\% after 0.1 Myr from the onset of stellar wind according to \citealt{Haid2018}). 
For S~308, such a relatively high value could be due to the relative isolation of the bubble, i.e. there is not enough surrounding ISM to consume the energy injected by the star, so a large fraction of it could be converted to the kinetic energy of the bubble. Also, there are examples of Galactic bubbles around individual stars where the efficiency of the energy conversion is even close to 100\% \citep{Pabst2019, Luisi2021}. However, note that the mechanical luminosity of both WR~6 and WR~18 could also be underestimated. Here we used the revised estimates of mass-loss rate from \cite{Lefever2026}, who employed for the first time dynamically-consistent modeling to infer a mass-loss rate about 0.5--0.9 dex lower than previously obtained by \cite{Hamann2019}, albeit with a very high clumping factor. 
Adopting older measurements from \citet{Hamann2019} as an alternative ($\dot{M} = 6.3\times10^{-5}$ and $7.9\times10^{-5}\ M_\odot~{\rm yr}^{-1}$, for WR~6 and WR~18, respectively), $L_\text{w}$ and $E_\text{star}$ would be 5--7 times higher, with the resulting $\eta \sim 3-4$\%.

Thus, we conclude that the mechanical feedback coupling efficiency for both bubbles can be as low as $\sim3$\% and as high as $\sim20$\%. Both values are within the range predicted by simulations and observed in larger-scale superbubbles. Better characterization of the stellar-wind properties and bubble kinematics, together with larger statistical samples of such highly resolved studies, is required to better constrain this essential parameter observationally. We note that our calculations account for energy injection during the WR stage, whereas a substantial amount of energy can also be released during the RSG stage. Therefore, the resulting $\eta$ may represent an upper limit on the coupling efficiency. Nevertheless, it is evident that both bubbles convert the energy supplied by the central WR stars into the kinetic energy of their expansion quite inefficiently, probably because of substantial losses due to radiative cooling and turbulence.

\subsection{Galactic WR nebulae in extragalactic context}
\label{sec:disc:context}
The two WR bubbles investigated here in detail serve as a good local testbed for understanding more distant and typically unresolved extragalactic nebulae powered by WR stars. The differences in metallicities, evolutionary stage, and local environment allow us to consider S~308 and NGC~3199 as local probes under different conditions. Certainly, two objects are not sufficient statistics for definitive conclusions and, therefore, the discussion in this subsection remains rather speculative. 

The integrated spectra of both our WR bubbles deviate from the normal \HII\ regions in the diagnostics BPT diagrams -- this could be a useful way to disentangle WR nebulae from \HII\ regions even if classical WR signatures are diluted or not covered in extragalactic studies. We explore the PHANGS-MUSE nebular catalog \citep{Groves2023}, which catalogs over 30,000 objects but can robustly classify only 75\% as \HII\ regions. We identify only a very small number of about 100 objects with high \OIIIHb\ and low \NIIHa, with \Ha\ luminosities consistent with S~308 and NGC~3199 ($<10^{37} \ergs$). Among them, 23 nebula have sufficient blue spectral coverage to search for features consistent with the presence of WR stars, and only 2 nebula exhibit the blue bump (at $S/N \lesssim 5$), while it might be diluted in the other objects. In fact, nearly half of the sample overlaps with objects characterized as planetary nebulae \citep{Scheuermann2022}, highlighting the challenges of isolating WR nebulae similar to those studied here at larger distances ($>10$~Mpc). 

As we see in the nebulae studied here, inhomogeneous mixing can create asymmetric abundance distributions, while stellar motion can additionally spatially displace the enriched material relative to the stars. Same effect may plausibly contribute to the spatial offsets often observed between N/O-enhanced regions and the positions of WR stars in resolved extragalactic studies. For example, \citet{Pruijt2025} recently found that the peak of N/O is offset by $\sim30$~pc from the super star clusters hosting multiple WR stars in NGC~5253 (see their Fig.~13). Both WR nebulae in our work also exhibit their highest N/O values in the shells rather than close to the positions of the WR stars. 
The combined winds of several co-evolving WR stars in a cluster could produce substantially larger bubbles and could therefore lead to larger spatial separations between the WR stars and the N/O peaks, analogous to the situation observed here for an individual star. However, additional mechanisms are likely required to explain the offsets of several hundred parsecs observed in some systems \citep[e.g.][]{James2013}.

Efficient mixing of the injected metals with the ISM may explain why local signatures of WR pollution are difficult to detect in extragalactic studies (see the Introduction). Our study supports this picture. S~308 is relatively young and isolated and exhibits clear signatures of chemical pollution. However, even in this nebula, the enrichment is primarily traced by the anomalous N/O ratio, whereas the enhancement in the absolute nitrogen abundance is relatively small and could be readily diluted in a denser environment. In the older and less isolated NGC~3199, signatures of chemical pollution are already marginal, suggesting that the ejected metals have largely mixed with the surrounding ISM. The remaining abundance contrast is seen mostly in the regions where the interaction between the stellar wind and the ISM is affected by the motion of the WR star and the resulting asymmetry in the surrounding gas. These case studies are consistent with substantial mixing on timescales of $\sim 0.1$~Myr or less, although a larger sample of WR nebulae with spatially resolved abundance measurements is required to quantify the mixing timescale more robustly.

It is also interesting to compare the abundance patterns revealed in Galactic WR nebulae with those measured in recently discovered nitrogen-rich high-redshift galaxies \citep{Cameron2023,Senchyna2024}. The N/O and O/H ratios measured in our WR nebulae are broadly consistent with those reported for these high-redshift systems. In particular, as shown in Fig.~\ref{fig:no_oh}, the lower-metallicity S~308 nebula lies very close in the N/O--O/H diagram to GN-z11, one of the most distant galaxies known to exhibit an enhanced nitrogen abundance \citep{Bunker2023}. Our observations of S~308 demonstrate that stellar populations containing massive evolved stars can produce abundance patterns in the N/O--O/H plane similar to those observed in some high-redshift galaxies. Although this agreement does not imply that WR-star pollution is necessarily responsible for the elevated N/O ratios observed in high-redshift galaxies, it is consistent with the scenario considered by \citet{Senchyna2024}, in which very massive stars may contribute substantially to the rapid production of metals in the early Universe.

\section{Summary}
\label{sec:summary}

As part of the SDSS-V/LVM survey and its early science operations, we obtained the first optical integral-field observations covering the full extent of two Galactic WR nebulae, S~308 and NGC~3199, surrounding WR~6 and WR~18, respectively. These observations enabled us to map their ionization conditions, physical properties, chemical abundances, and gas kinematics. Our main results are summarized below.

\begin{itemize}

\item Classical signatures of WR stars, including broad \HeII\ emission
and broad underlying components in the Balmer lines, originate exclusively from the central WR stars and are partially diluted in integrated spectra. In S~308
a faint narrow nebular \HeII\ $\lambda4686$ line is measured in the
integrated spectra of the nebula and of its bright limb, but it is too weak to
be traced spatially.

\item Both WR bubbles exhibit spatially varying ionization conditions, and their integrated spectra deviate from those of normal \HII\ regions ionized by OB stars in BPT diagrams. These differences provide a potential means of identifying WR nebulae in extragalactic observations even when classical WR signatures are not detected.

\item The electron temperature is strongly inhomogeneous in S~308 and, to a lesser extent, in NGC~3199. Regions of enhanced temperature spatially coincide with regions that are particularly bright in soft X-rays. The electron temperatures measured from the [\ion{N}{ii}] and
[\ion{S}{iii}] auroral lines are systematically lower than those predicted from
the $T_{\rm e}$([\ion{O}{iii}]) by empirical relations,
requiring object-specific offsets.

\item The oxygen abundance of S\,308 is $\sim0.4$~dex below the value expected
from the Galactic radial gradient at its Galactocentric distance, whereas
NGC\,3199 matches that expectation. For S~308, the N/O and O/H ratios are comparable to those
reported for nitrogen-rich high-redshift galaxies.

\item Strong localized enrichment in nitrogen is detected in the south-western
rim of S\,308. In contrast, the metals in NGC\,3199 are more homogeneously
distributed, showing only mild N/O enhancement and weak N/O and O/H gradients,
consistent with spatial variations in the mixing of stellar ejecta with the ISM.
The apparent S/O variations in both nebulae are traced to differences in the
ionization structure rather than to genuine abundance variations.

\item In the bright limb of S\,308 the mass of excess nitrogen relative to the
local ISM exceeds the nitrogen mass released by WR~6 over the lifetime of the bubble by roughly an order of
magnitude. The observed enrichment requires a contribution from material ejected during an earlier evolutionary phase, such as the RSG stage.

\item The WR ejecta appear to be substantially mixed with the ISM in NGC~3199,
whereas a larger ejecta contribution is inferred for S~308. This difference may
be related to the different evolutionary stages and environments of the two
nebulae.

\item The kinematic age estimates also indicate that S~308 is younger and likely at a less advanced evolutionary stage than NGC~3199. Both nebulae are younger than 0.2~Myr. 

\item Neither WR\,18 nor WR\,6 can be classified as a runaway star once the
measured proper motions are corrected for differential Galactic rotation.
WR\,18 is consistent with pure corotation, confirming the earlier conclusion of
\citet{Toala2017}, while WR\,6 has a modest peculiar transverse velocity directed towards the bright rim of S\,308, which
places it in the ``walkaway'' rather than the runaway category. 

\item The velocity
field of NGC\,3199 nevertheless shows a coherent blue-shifted arc that follows
the bright western rim and resemble a bow-shock. We attribute the arc to the interaction of the
stellar wind with a pre-existing stratification in the ISM, in which the
swept-up dense wall is inclined to the line of sight and might additionally experience photoevaporation from its surface.

\item Comparing the energetics of the WR bubbles with the mechanical energy
injected by their central stars, we derive coupling efficiencies in the range
$\sim3-20\%$, the spread being dominated by the factor of $5-7$ difference
between recent and earlier determinations of the WR mass-loss rates. These values account only for the WR stage and therefore should be regarded as upper limits. This relatively inefficient
conversion of stellar-wind mechanical energy into the kinetic energy of bubble
expansion is broadly consistent with observations of extragalactic superbubbles and with
some predictions from numerical simulations.

\end{itemize}

Our observations demonstrate how spatially resolved studies of nearby WR nebulae can reveal the chemical, thermal, and dynamical processes that are unresolved in distant galaxies. In particular, they provide a local benchmark for interpreting integrated abundance patterns and emission-line diagnostics in extragalactic and high-redshift systems, where localized enrichment may be diluted, spatially displaced, or entirely unresolved.

\begin{acknowledgements}
      OE acknowledges funding from the Deutsche Forschungsgemeinschaft (DFG, German Research Foundation) -- project-ID 541068876. KK, EE, FHL, SK acknowledge funding from the DFG – Project number 558818801 (KR4598/3-1) and the European Research Council's starting grant ERC StG-101077573 (``ISM-METALS'').
      AACS is supported by the DFG in the form of an Emmy Noether Research Group -- Project-ID 445674056 (SA4064/1-1, PI Sander). 
      E.J.J was supported by FONDECYT Regular grant number 1262304 and the ANID CATA-BASAL project FB210003.
    This work is co-funded by the European Union (Project 101183150 - OCEANS). SFS acknowledges the support by CBF-2025-I-236 project granted by the Secretaría de Ciencia, Humanidades, Tecnolog\'ia e Innovaci\'on (SECIHTI) of the Mexican Federal Government, and the PID2022-136598NB-C31 (ESTALLIDOS) grant by the Spanish Ministery of Science and Innovation (MCINN).

      Funding for the Sloan Digital Sky Survey V has been provided by the Alfred P. Sloan Foundation, the Heising-Simons Foundation, the National Science Foundation, and the Participating Institutions. SDSS acknowledges support and resources from the Center for High-Performance Computing at the University of Utah. SDSS telescopes are located at Apache Point Observatory, funded by the Astrophysical Research Consortium and operated by New Mexico State University, and at Las Campanas Observatory, operated by the Carnegie Institution for Science. The SDSS web site is \url{www.sdss.org}.

SDSS is managed by the Astrophysical Research Consortium for the Participating Institutions of the SDSS Collaboration, including the Carnegie Institution for Science, Chilean National Time Allocation Committee (CNTAC) ratified researchers, Caltech, the Gotham Participation Group, Harvard University, Heidelberg University, The Flatiron Institute, The Johns Hopkins University, L'Ecole polytechnique f\'{e}d\'{e}rale de Lausanne (EPFL), Leibniz-Institut f\"{u}r Astrophysik Potsdam (AIP), Max-Planck-Institut f\"{u}r Astronomie (MPIA Heidelberg), Max-Planck-Institut f\"{u}r Extraterrestrische Physik (MPE), Nanjing University, National Astronomical Observatories of China (NAOC), New Mexico State University, The Ohio State University, Pennsylvania State University, Smithsonian Astrophysical Observatory, Space Telescope Science Institute (STScI), the Stellar Astrophysics Participation Group, Universidad Nacional Aut\'{o}noma de M\'{e}xico, University of Arizona, University of Colorado Boulder, University of Illinois at Urbana-Champaign, University of Toronto, University of Utah, University of Virginia, Yale University, and Yunnan University. 
CM acknowledges the support of grants UNAM/DGAPA/PAPIIT  IN113226.
\end{acknowledgements}

\bibliographystyle{aa}
\bibliography{WRBubbles}

\appendix

\section{Supplementary information on the observations with LVM}
\label{app:obslog}

The observations of S~308 and NGC~3199 were performed as part of the commissioning and early science operation of LVM, and thus the tiling strategy and total exposure \revtwo{were} different from \revtwo{those} applied in the course of the main survey. For this project, we aimed to obtain deep data to measure auroral \OIII\ $\lambda$4363~\AA\ line across the entire extent of the nebulae. 
We estimated the required number of standard 900s individual exposures using the exposure time calculator mode of the \textsc{lvmdatasimulator}\footnote{\url{https://github.com/sdss/lvmdatasimulator}} package, which was developed to generate mock pseudo-3D models of the nebulae and propagate their emissivities through the realistic model of the LVM instrument under certain assumed observational conditions. In reality, the total number of exposures was even higher because additional observations from tests or necessary corrections of positions, rotation angle, or strategy of the observations provided additional data of good quality for the analysis. 

\begin{figure}
    \centering
    \includegraphics[width=0.9\linewidth]{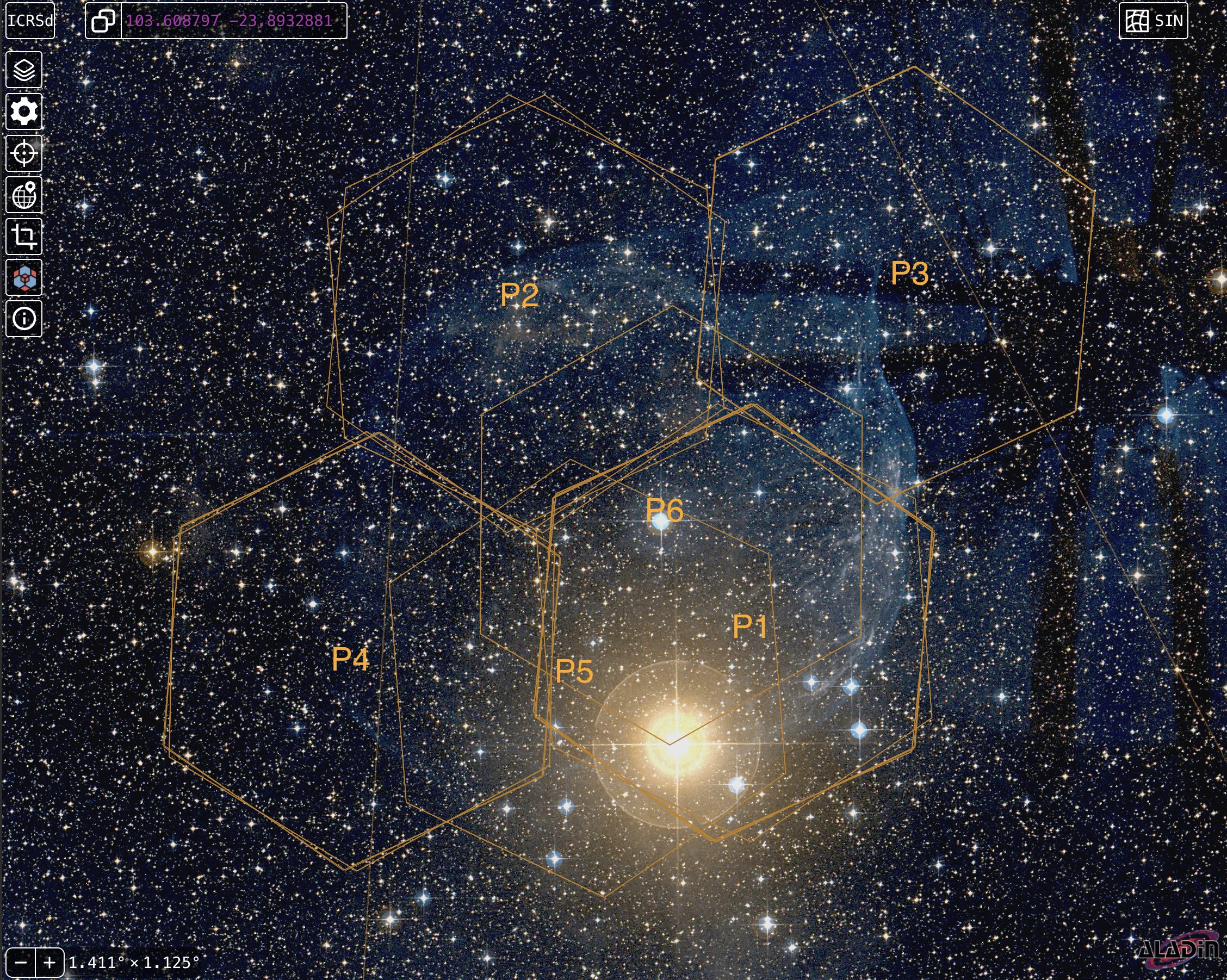}
    \includegraphics[width=0.9\linewidth]{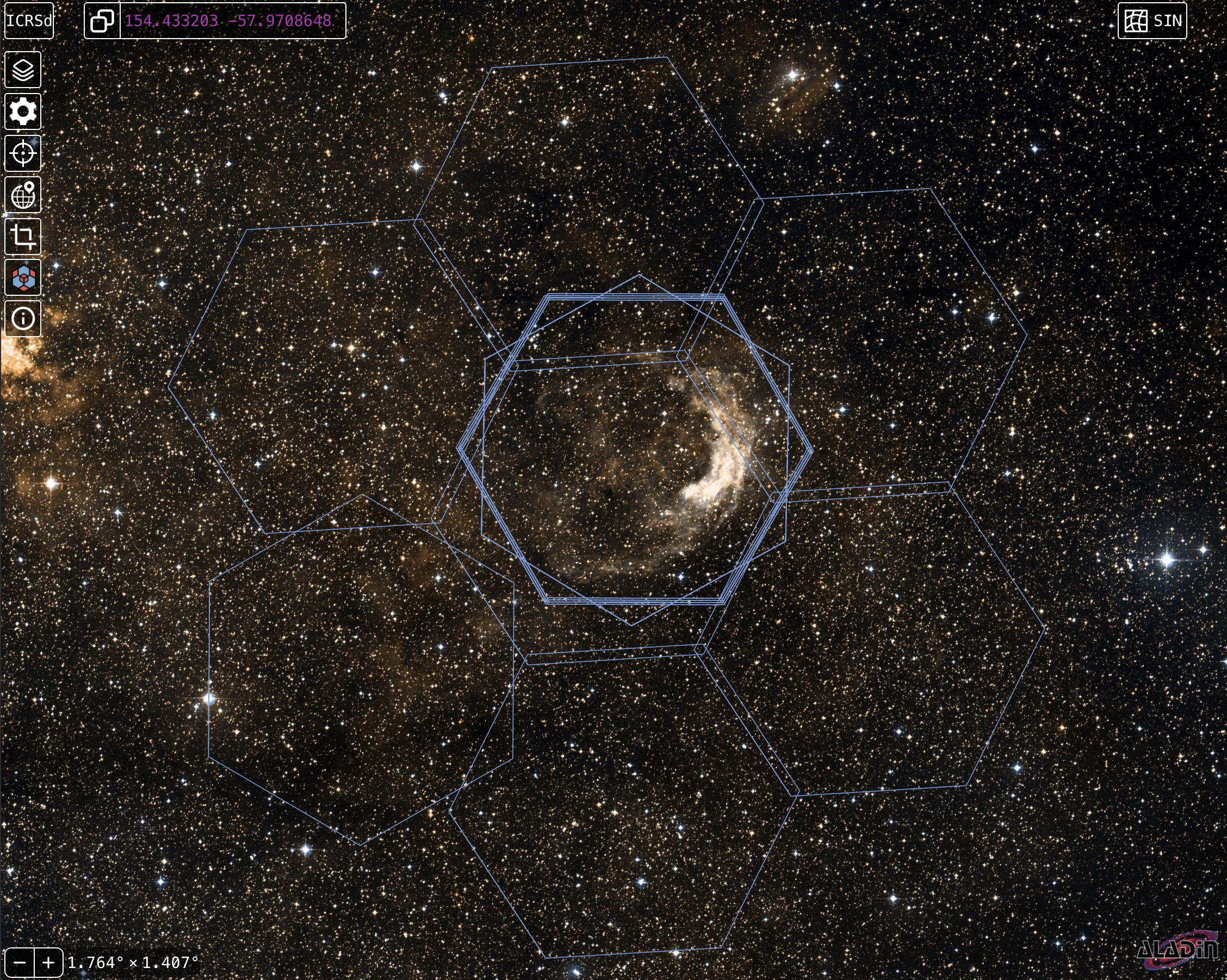}
    \caption{Footprints of the LVM pointing for S~308 (left) and \revone{NGC~3199} (right) overlaid on the DSS2 \revone{ images. Taken from the \textsc{lvmvis} tool.}}
    \label{fig:footprints}
\end{figure}

In total, $29\times900$s exposures were taken for S~308, unevenly distributed across 6 fields (see Fig.~\ref{fig:footprints}). Four of these fields form the initial footprint of the S~308 coverage (its NE, SW, NW, and SE sectors), and two other fields were observed with the smaller number of exposures to cover holes in the footprint due to errors in the position angle or acquisition. We did not perform dithering for S~308 observations, although some non-regular offsets or rotation between individual exposures were possible -- these are correctly taken into account during data reduction and analysis. After inspection of the reduced data, we removed eight exposures of insufficient quality from the analysis (due to various reasons, such as bad weather conditions, or failures of calibration or sky subtraction), and thus the final dataset for S~308 consist of $21\times900$s unevenly distributed exposures. These data were taken during ten not necessarily consecutive nights.  

The angular size of NGC~3199 is smaller than that of S~308, so a single LVM pointing for this target was sufficient. Initially, we obtained $26\times900$s exposures with the same orientation (but with two different position angles), nine of which were taken with the same dithering strategy as for extragalactic LVM targets, see \citealt{Drory2024} and \revone{\citealt{Blanc2026}}). 
NGC~3199 is located close to the Galactic plane and thus included in the footprint of the main LVM survey of the \revone{Milky Way}. The data for this nebula and its vicinity have already been obtained in the course of the survey (one 900s exposure per tile), and we included them in the analysis (seven tiles, including one covering NGC~3199). After excluding exposures with insufficient data quality, we consider for the analysis $22\times900$s LVM exposures for \revtwo{NGC~3199} itself, and $6\times900$s additional LVM exposures for the surrounding ISM. These data were taken over 11 \revtwo{non-consecutive} nights. \revone{Unlike for S~308, we used the fallback `SCI' flux calibration for NGC~3199. This calibration is based on an average sensitivity curve anchored to bright, isolated field stars. We used it because the calibration telescope failed to guide during several early-science exposures, which resulted in \revtwo{ better} flux agreement across the exposures for \revtwo{the `SCI'} method.}

The excluded exposure numbers due to insufficient quality are 5006, 5007, 5008, 5253, 5299, 5362, 6245, 6372 for S~308, and 7563, 7922, 9239, 9241, 9296 for NGC~3199. We warn the reader about this because some of these exposures might become public through the future SDSS-V data release DR21, together with all other exposures used in the analysis.

\section{Testing the extent of the broad He~II emission around WR~6}
\label{app:psf}

\begin{figure*}
    \centering
    \includegraphics[width=\linewidth]    {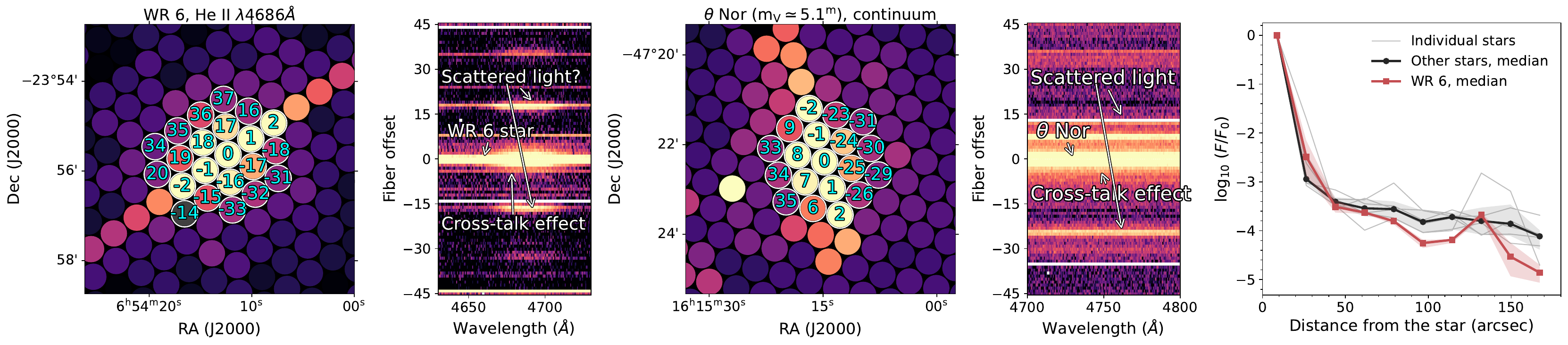}
    \caption{\revone{Cross-talk and scattered light effects on the observed \HeII\ radial profile around WR~6. From left to right: the continuum-subtracted \HeII\ $\lambda4686$~\AA\ image in 6-arcmin area around WR~6 from exposure 8115; the corresponding reduced RSS cutout around the \HeII\ line; continuum image and RSS cutout for one of the control stars ($\theta$ Nor); and radial profiles of \HeII\ around WR~6 (red) and blue continuum around the control stars (individual stars in gray; median in black). Profiles are normalized to $F_0$, the median flux in the fibers containing the star within $15$~arcsec of its center. Cyan numbers indicate RSS fiber positions relative to the fiber containing the star.}}
    \label{fig:wr6_psf}
\end{figure*}

\revone{The reconstructed images of the S~308 nebula show \HeII\ $\lambda4686$~\AA\ line emission extending up to $\sim 50$~arcsec from WR~6 (Fig.~\ref{fig:color} and left panel of Fig.~\ref{fig:wr6_psf}), and even farther in certain directions. A similar feature appears in the original spectra, so it is not an artifact of convolution during image reconstruction. Nevertheless, as mentioned in Sec.~\ref{sec:heii}, this feature appears to result from two observational artifacts. WR~6 is particularly bright in \HeII\ $\lambda4686$~\AA\ line (Fig.~\ref{fig:wrspec}) and produces a cross-talk effect: wings from the light distribution in the fiber containing the star affect adjacent fibers on the detector. This effect appears to be non-negligible for such a bright emission line. It is not fully accounted for in the current version of the DRP and produces the elongated \HeII\ spikes visible in Fig.~\ref{fig:color} (see also Fig.~\ref{fig:wr6_psf}). Even after excluding fibers affected by cross-talk, the radial extent of the \HeII\ emission exceeds the size of a single fiber. This could, in principle, be a real physical effect, such as stellar light scattered by the dust envelope surrounding the WR star. Alternatively, it could result from light scattered by diffraction in the instrument optics before lenslet array.}

\revone{To test whether the \HeII\ radial profile around WR~6 shows any excess over the instrument point spread function wings, we hand-picked a control sample of non-WR stars by visually inspecting the LVM coverage in the \textsc{lvmvis}\footnote{\url{https://data.sdss5.org/lvmvis}} tool. They represent a subset of particularly bright stars in the DSS2-r survey covered by LVM observations. The selected exposure numbers for the control sample tiles are 22491, 23356, 24977, 37080, 38510, 39324, and 43739. The selected stars indicate the presence of both cross-talk effect and scattered light in their spectra (see middle panels in Fig.~\ref{fig:wr6_psf} for one example). If the extended emission were real, we would expect the WR~6 \HeII\ radial profile, normalized to its average flux in the fibers containing the star, to show a significant excess over the continuum profiles of the control sample stars. To construct the radial profiles, we divided all suitable fibers into bins 17.6 arcsec wide (half the fiber size) and excluded fibers adjacent on the detector to the one containing the star, since they are affected by cross-talk. The \HeII\ profile of WR~6 shows only a marginal excess within the diameter of one fiber (Fig.~\ref{fig:wr6_psf}, right panel). This excess is within the 1$\sigma$ standard deviation of the measurements from different exposures. Thus, the observed extended appearance of the broad \HeII\ emitting region in S~308 is most likely not real but caused by scattered light in the instrument.
We caution users of LVM data that such features described here might occur in regions with exceptionally bright emission lines, particularly around other Galactic WR stars.}

\section{Comparison with the WR stellar atmosphere models}
\label{app:wr}

\begin{figure}
    \centering
    \includegraphics[width=\linewidth]    {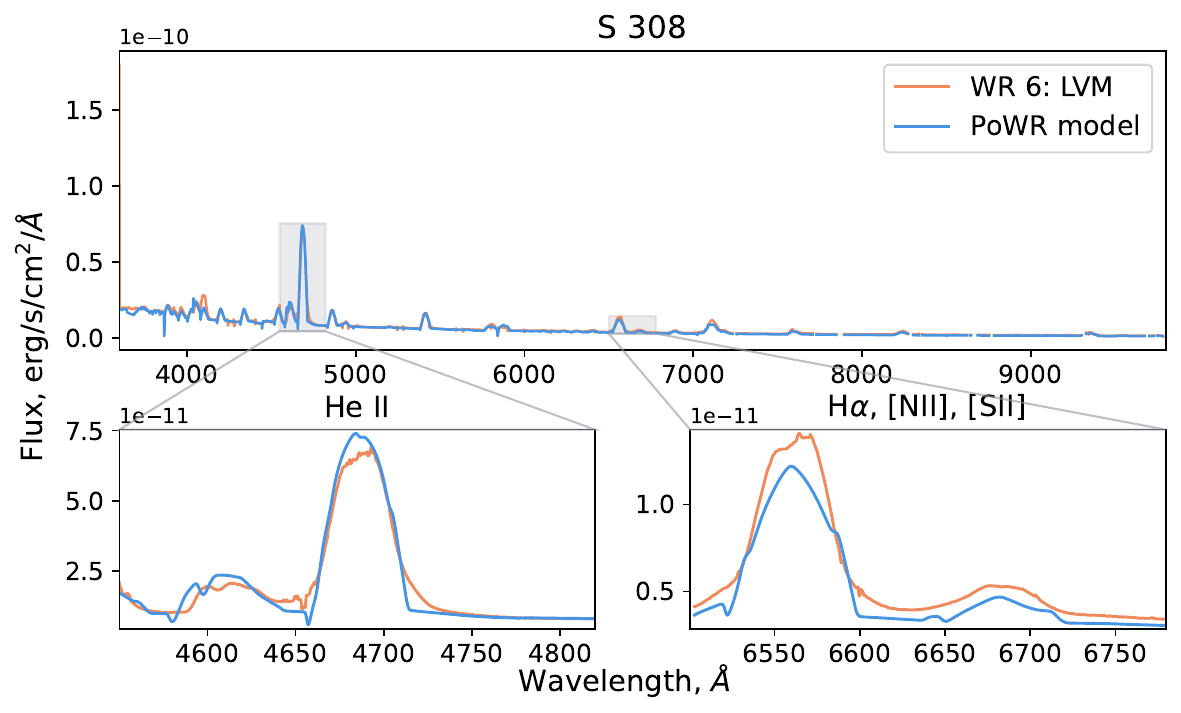}
    \includegraphics[width=\linewidth]    {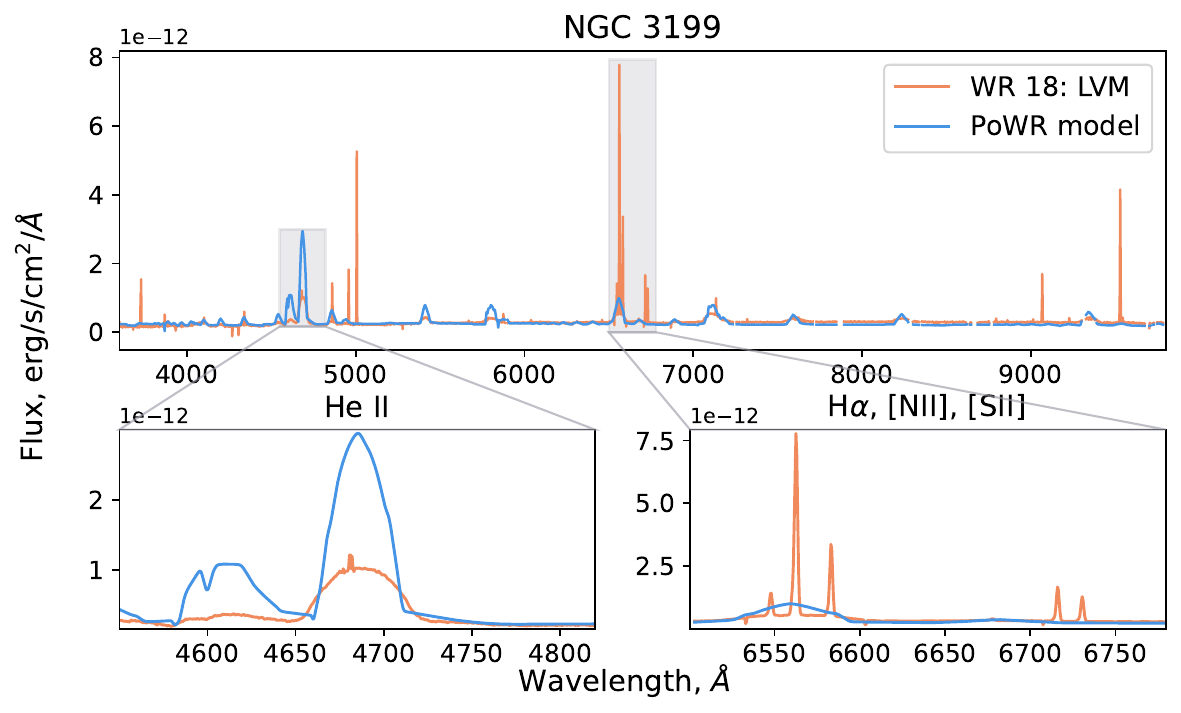}
    \caption{Comparison between the observed spectrum of the WR~6 (top panels) and WR~18 (bottom panels) extracted from the LVM fibers containing the star, and its model \revone{\citep[from][]{Lefever2026}} made with the PoWR code.  The observed excess of the narrow emission lines in WR~18 is due to contribution of the nebular emission. \revone{Gaps in the spectra are the masked areas at the location of the bright night-sky lines.}}
    \label{fig:wrspec}
\end{figure}

In Fig.~\ref{fig:wrspec}, we show the spectra of the central WR stars extracted across a 1-arcmin aperture, and compare them with the most recent models of their atmospheres constructed with the PoWR code \citep{Sander2017} and underlying the \citet{Lefever2026} study. Both spectra exhibit many similar broad emission features typical for WN stars \citep[e.g.][]{Crowther2007}, with broad \HeII\ $\lambda$4686\AA\ dominating in the optical spectra. The LVM spectrum of WR~18 is also contaminated by multiple narrow nebular emission lines due to the relatively low contrast with the surrounding bright nebula. The extracted spectra of the WR stars, particularly for WR~6, show good agreement with the models constructed for these stars based on independent observational datasets. The mismatch of the blue broad-band features in WR~18 might be in part due to dilution of the star's spectrum in the LVM fibers \citep[similarly to][]{Gonzalez-Tora2025}.

\section{Comparison with the literature}
\label{app:comp_lit}

\begin{figure}
    \centering
    \includegraphics[width=\linewidth]{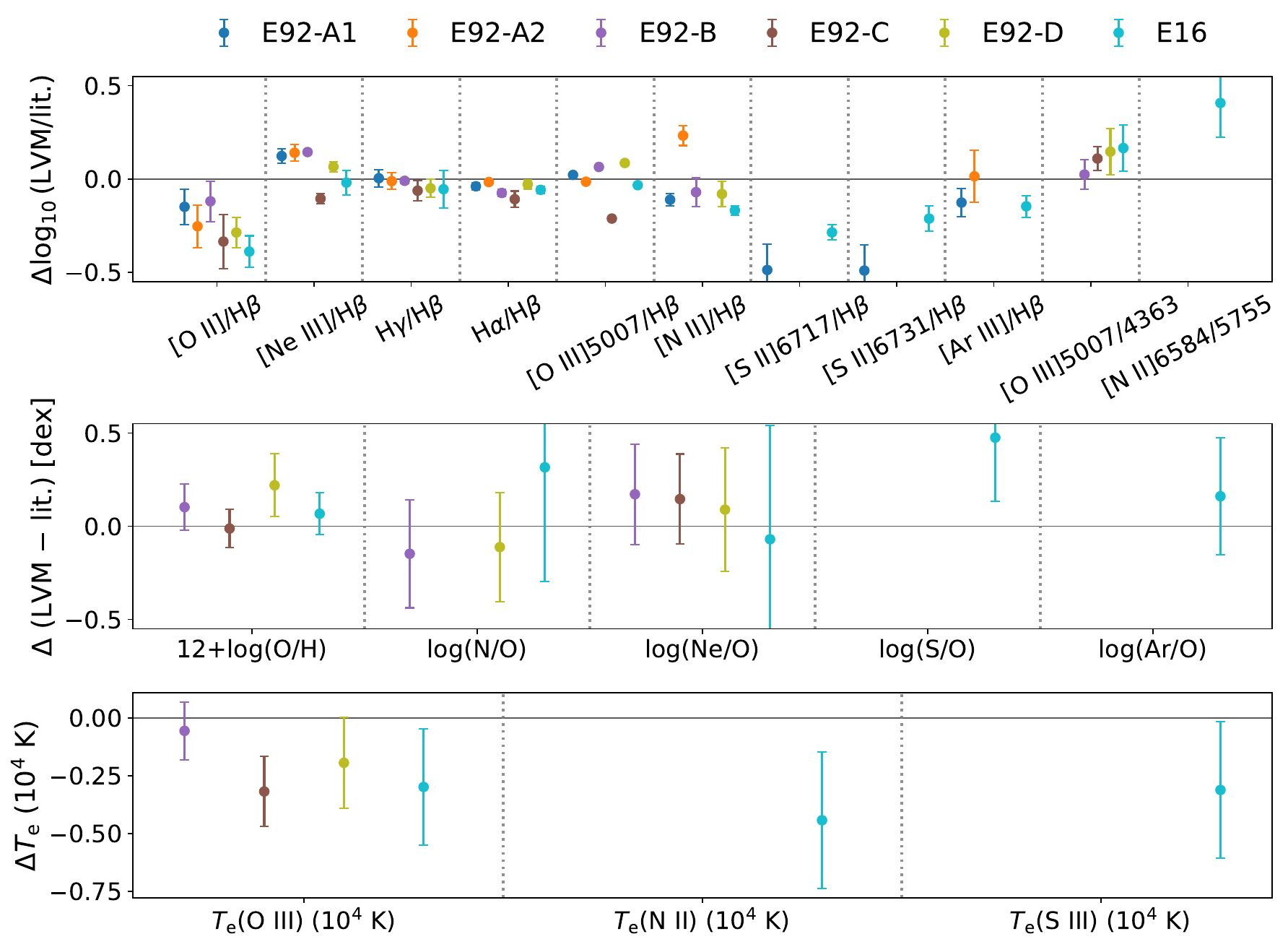}
    
    \caption{Comparison of the measured line fluxes, and derived temperatures and abundances, between our LVM results for S~308 and the previously reported observations in the literature. Measurements with `E92' came from \citet{Esteban1992}, and those with `E16' -- from \citet{Esteban2016}. LVM data in this comparison correspond to a DIG-subtracted spectra from individual bins containing the observed area from the literature.}
    \label{fig:app:lit_compare_s308}
\end{figure}

\begin{figure}
    \centering
    \includegraphics[width=\linewidth]{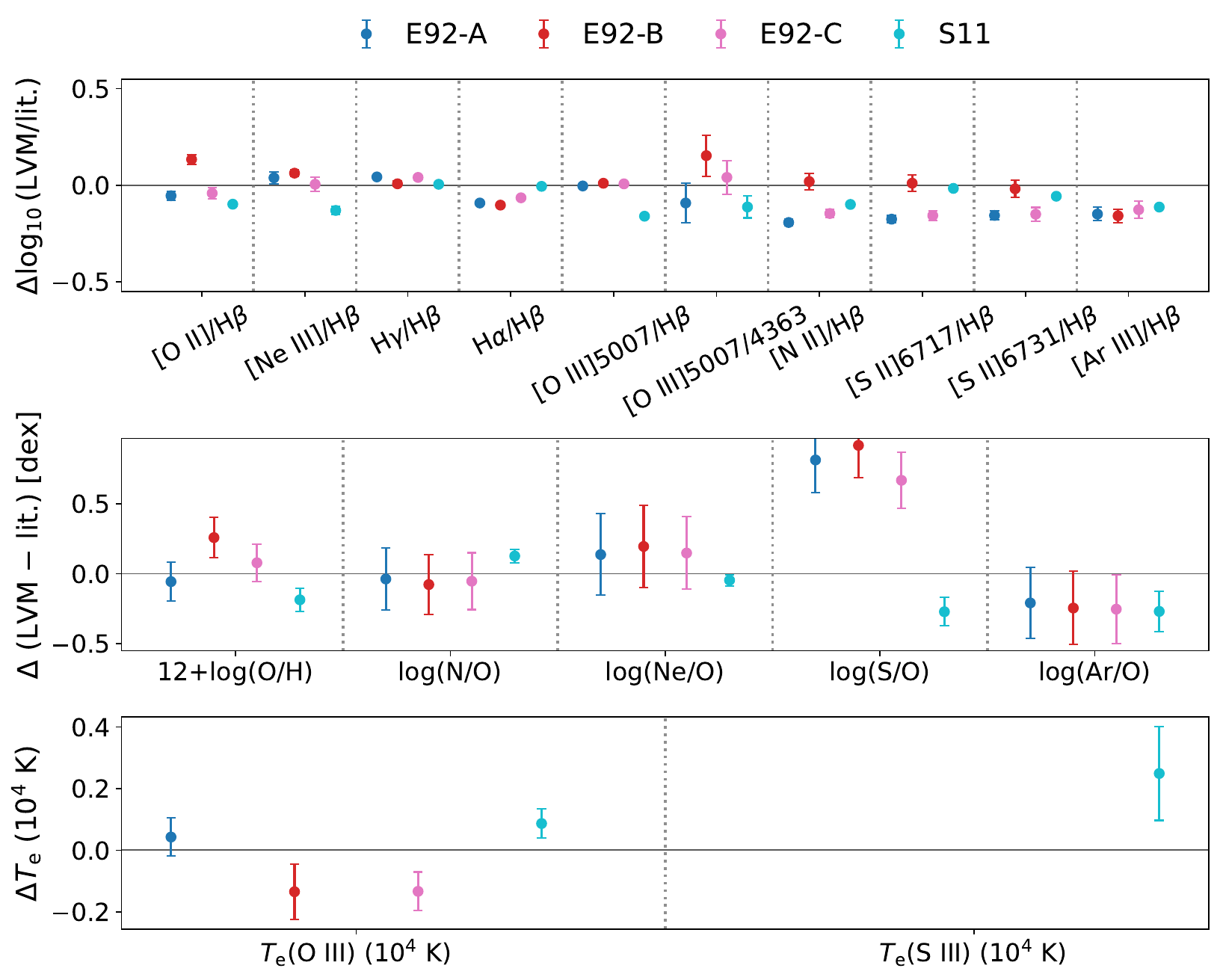}
    
    \caption{Same as in Fig,~\ref{fig:app:lit_compare_s308}, but for NGC~3199. Measurements with `E92' came from \citet{Esteban1992}, and those with `S11' -- from \citet{Stock2011}.}
    \label{fig:app:lit_compare_ngc3199}
\end{figure}

S~308 and NGC~3199 were observed previously with long-slit or echelle spectrographs, which provided spectra for very tiny (usually brightest) regions in these objects. The location of the slits from the existing observations reported in the literature is shown in Fig.~\ref{fig:o3maps_bins}. For S~308, these datasets include five spectra from \citet{Esteban1992}: E92-A1, E92-A2, E92-B, E92-C, and E92-D, with the letters corresponding to the denotation of the regions from the paper, and more recent deep echelle observations at Magellan by \citet{Esteban2016} (E16). Similarly, \citet{Esteban1992} reported observations of three regions in NGC~3199 (E92-A, E92-B, E92-C), with the more recent echelle observations with UVES at VLT reported by \citet{Stock2011} (S11). We compare our measurements in a single bin fully containing the areas observed in these works with their measurements \revone{in} Figs.~\ref{fig:app:lit_compare_s308}, \ref{fig:app:lit_compare_ngc3199}. For this comparison, we rely on the same data underlying our analysis in the paper. In particular, we use DIG-subtracted spectra, and $\tenii$ and $\tesiii$ derived from the measured $\teoiii$ using empirical Eq.~\ref{eq:t}, and ICFs from \citep{Izotov2006} to account for for non-observable in the optics ionization states in our chemical abundance measurements.

Overall, there is generally good agreement  between our measurements of line fluxes and abundances and those reported in the literature within the errors and the scatter between different observations. The largest discrepancies with published abundances are seen in S/O and, for some sightlines, in N/O and Ar/O, whereas O/H and Ne/O generally agree. These species have a large fraction of their atoms in unseen ionization stages, so their total abundances are dominated by the ionization correction rather than by the observed line fluxes, and thus differences of up to a few tenths of a dex are expected due to variations in the ICFs applied. Additionally, none of the previous studies applied DIG correction, which may explain some discrepancies in the line flux ratios. Finally, even our single bins cover a much larger area than the slits used in the studies with which we compare, which may also contribute to offsets between our measurements and those in the literature.

\section{Evaluating effects of DIG subtraction on our measurements}
\label{app:dig}

\begin{figure}
    \centering
    \includegraphics[width=0.92\linewidth]{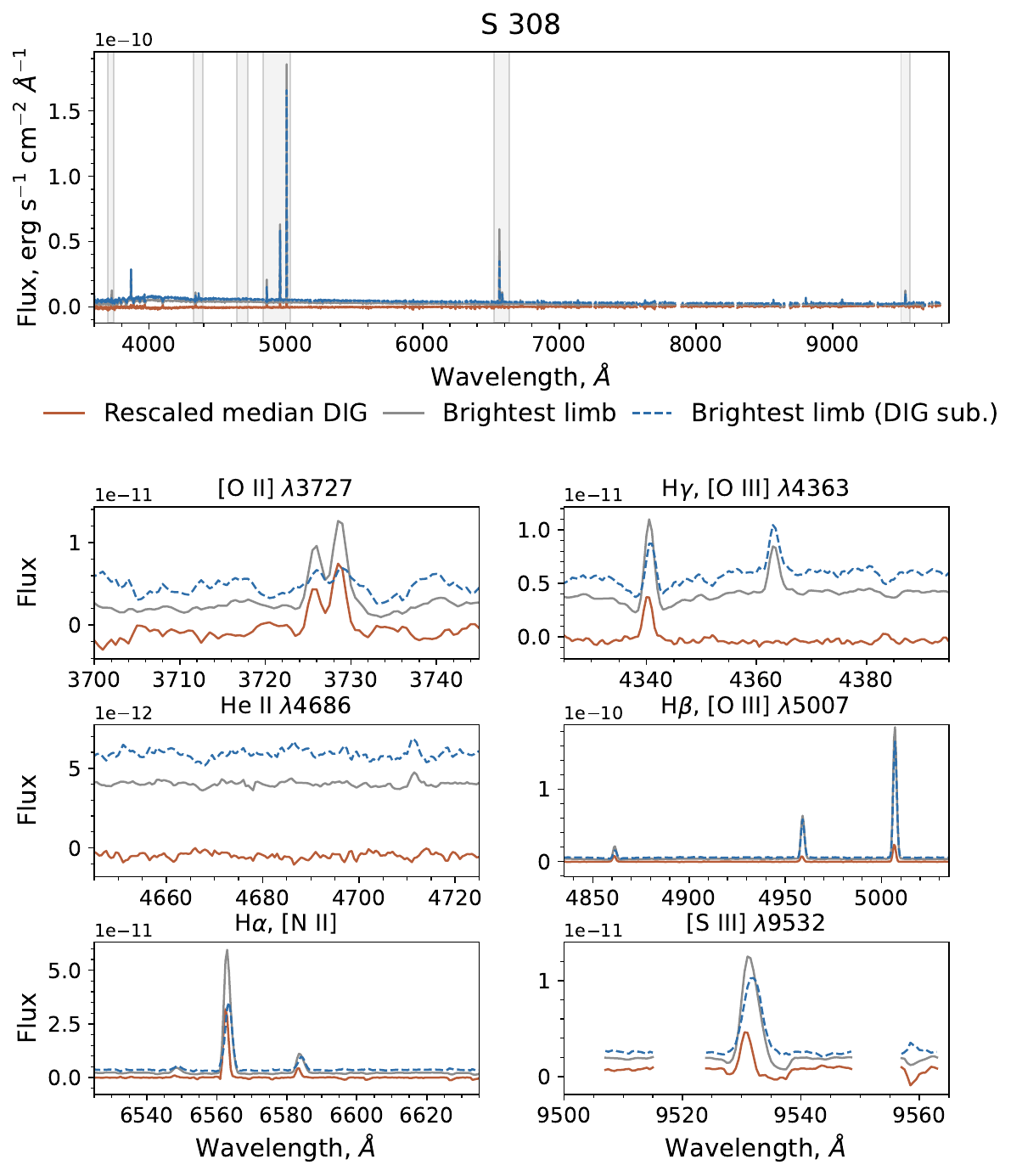}
    \caption{Integrated spectrum of the brightest limb in S~308 (gray line), DIG spectrum subtracted from the observations (red line), and the resulting DIG-subtracted spectrum used for the analysis (blue line). \revone{Gaps in the spectra are the masked areas at the location of the bright night-sky lines.}}
    \label{fig:app:digspec1}
\end{figure}

\begin{figure}
    \centering
    \includegraphics[width=0.92\linewidth]{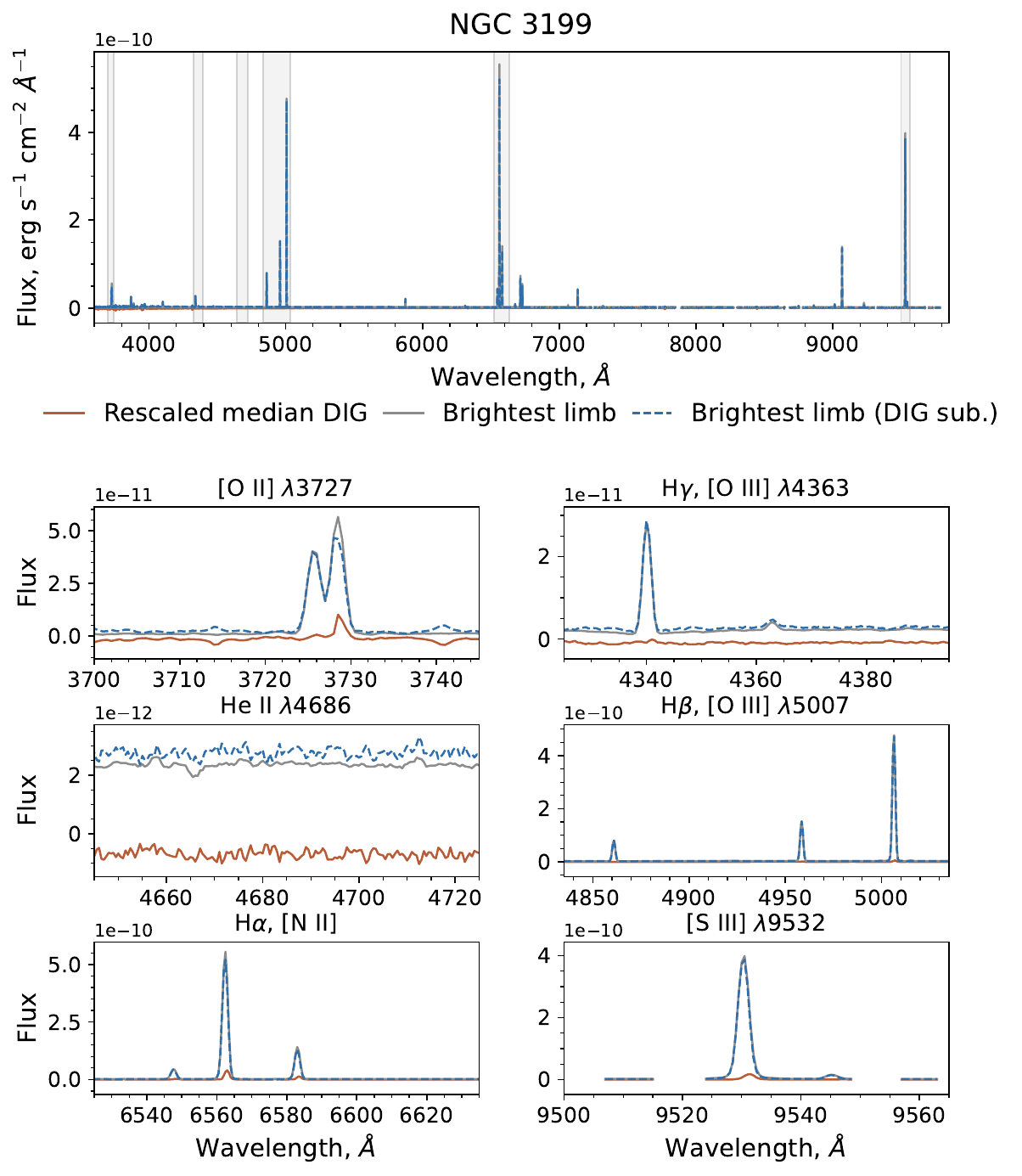}
    \caption{Same as in Fig.~\ref{fig:app:digspec1}, but for NGC~3199}
    \label{fig:app:digspec2}
\end{figure}

\begin{figure}[t]
    \centering
    \includegraphics[width=\linewidth]{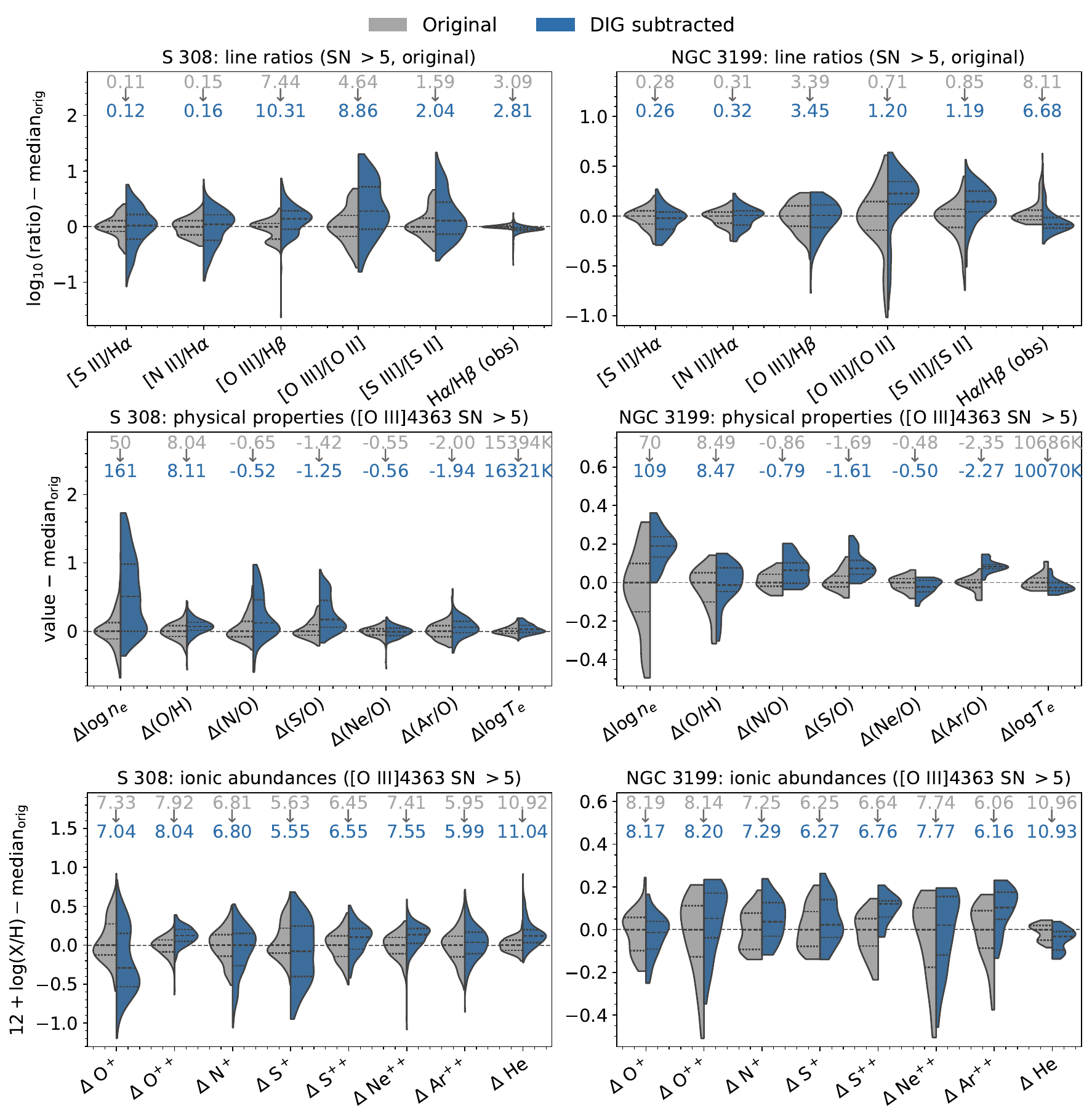}
    \caption{Distribution of key line ratios (corrected for reddening, with exception of H$\alpha$/H$\beta$; top panels), electron temperature, densities, and chemical abundances (middle panel), and ionic abundances (bottom panel) derived from the original (gray histograms) and DIG-subtracted data (blue histogram). Zero-points are centered on the median values for the histograms derived from the original data. Left panels show results for S~308, and right panels -- for NGC~3199.}
    \label{fig:dig}
\end{figure}

Both nebulae are projected against extended DIG. As
described in Sec.~\ref{sec:red:specific}, we constructed a local DIG spectrum for
each object as the median over the fibers lying outside the nebula boundary,
excluding the $\sim60\%$ brightest of them, and subtracted it from each fiber
spectrum before integration into apertures or bins. Here we illustrate this
procedure and quantify its effect on the derived quantities.

Figures~\ref{fig:app:digspec1} and \ref{fig:app:digspec2} show the integrated spectrum
of the brightest limb of each nebula together with the subtracted DIG spectrum
and the resulting DIG-corrected spectrum. The relative contribution of the DIG
differs strongly between the two objects. In S\,308 the DIG accounts for a
substantial fraction of the observed flux in the low-ionization lines
([\ion{O}{ii}]~$\lambda\lambda3726,3729$,
[\ion{N}{ii}]~$\lambda\lambda6548,6584$,
[\ion{S}{ii}]~$\lambda\lambda6717,6731$) and contributes a smooth pedestal under
H$\beta$ and [\ion{S}{iii}]~$\lambda9532$, whereas it is negligible in
[\ion{O}{iii}]~$\lambda\lambda4959,5007$. In NGC\,3199, which is intrinsically
brighter, the DIG contributes only a small fraction of the flux in all the lines
used in our analysis.

Figure~\ref{fig:dig} compares the distributions of the key line
ratios, physical conditions and ionic abundances derived from the original and
from the DIG-subtracted spectra, for all bins with $S/N>5$ in the relevant
lines. The nebulae behave differently, as expected from their different
contrast against the background.

For S\,308, the DIG subtraction mainly affects the excitation-sensitive ratios:
the median [\ion{O}{iii}]/H$\beta$ increases from $7.4$ to $10.3$,
[\ion{O}{iii}]/[\ion{O}{ii}] from $4.6$ to $8.9$, and
[\ion{S}{iii}]/[\ion{S}{ii}] from $1.6$ to $2.0$, while [\ion{S}{ii}]/H$\alpha$
and [\ion{N}{ii}]/H$\alpha$ remain essentially unchanged. The corresponding
changes in the derived quantities are an increase of $T_{\rm e}$ from $15400$~K
to $16300$~K, of $n_{\rm e}$ from $50$~cm$^{-3}$ to $161$~cm$^{-3}$, and of
$12+\log({\rm O/H})$ from $8.04$ to $8.11$; $\log({\rm N/O})$ and
$\log({\rm S/O})$ increase by $0.13$ and $0.17$~dex, respectively, whereas Ne/O
and Ar/O change by less than $0.06$~dex. The shifts in the individual ionic
abundances follow the same pattern, with O$^+$ decreasing by $0.29$~dex and
O$^{++}$, Ne$^{++}$ and He$^+$ increasing by $0.1$~dex or less. The scatter of
the changes between individual bins is comparable to the median shifts,
reflecting the varying contrast of the nebula against the background. We note
that the shifts in O/H and N/O move the measurements roughly along the
N/O--O/H relation shown in Fig.~\ref{fig:no_oh}, so that the position of S\,308
relative to that relation is not significantly altered.

For NGC\,3199 the effect is considerably smaller. All median line ratios change
by less than $0.05$~dex except [\ion{O}{iii}]/[\ion{O}{ii}] and
[\ion{S}{iii}]/[\ion{S}{ii}], which increase from $0.71$ to $1.20$ and from
$0.85$ to $1.19$, respectively, reflecting the low-ionization nature of the DIG.
The derived $T_{\rm e}$ decreases by $\sim600$~K, $n_{\rm e}$ increases from
$70$ to $109$~cm$^{-3}$, and all abundance ratios change by less than $0.1$~dex,
which is within their measurement uncertainties.

In both objects the observed H$\alpha$/H$\beta$ ratio decreases after the DIG
subtraction (from $\sim3.1$ to $\sim2.8$ for S\,308 and from $\sim8.1$ to $\sim6.7$ for NGC\,3199),
indicating that the DIG along these lines of sight is more strongly reddened
than the nebulae themselves. For S\,308, this effect is negligible due to the low extinction
towards it.  

We conclude that the DIG subtraction is essential for S\,308. For this nebula, it changes
the derived electron temperature, density and N/O and S/O ratios by amounts
exceeding their uncertainties. Nevertheless, these changes do not affect the relative, spatially resolved variations that
form the basis of our analysis. DIG subtraction has only a minor effect
on the quantities derived for NGC~3199.

\section{Emission line flux measurements and maps}
\label{app:maps}

\begin{figure}
    \centering
    \includegraphics[width=0.9\linewidth]{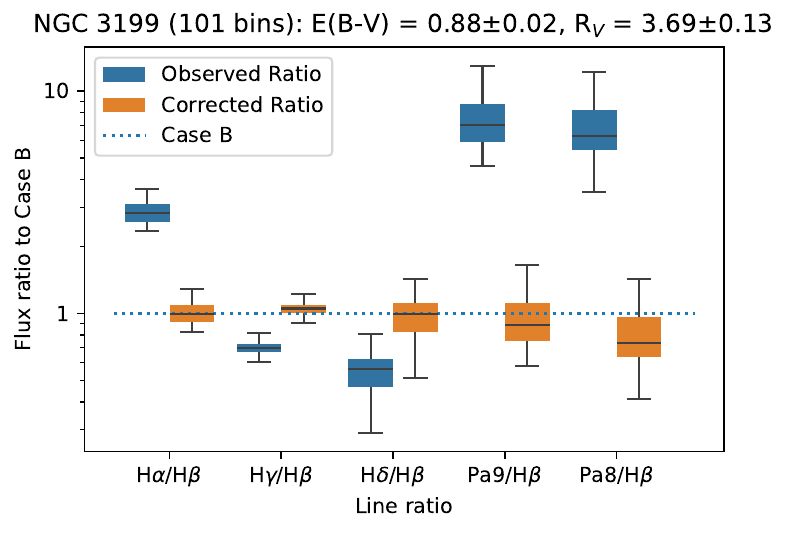}
    \caption{Distribution of ratio of \Ha/\Hb, H$\gamma$/\Hb, H$\delta$/\Hb\, Pa9/\Hb\, Pa8/\Hb\, to theoretical line ratios (assuming Case B) for 101 bins \revone{in NGC~3199}. Observed ratios are shown in blue color, and corrected for extinction with derived best-fit E(B-V) and $R_V$ are denoted in orange.}
    \label{fig:ebv}
\end{figure}

This appendix collects the ancillary measurements referred to throughout the
paper.

Figure~\ref{fig:ebv} demonstrates the effect of extinction correction the best-fit $E(B-V) = 0.88$ and $R_V = 3.69$ derived for the 101 bins in NGC\,3199 with $S/N>5$
in six hydrogen lines, as presented in Sec.~\ref{sec:extinction}. It shows the distribution of the ratios of the
observed H$\alpha$/H$\beta$, H$\gamma$/H$\beta$, H$\delta$/H$\beta$,
Pa9/H$\beta$ and Pa8/H$\beta$ to their Case~B values, before and after the
reddening correction. The
observed Paschen-to-H$\beta$ ratios exceed the Case~B values by a factor of
$\sim7$, while the Balmer ratios other than H$\alpha$/H$\beta$ deviate by less
than $\sim30\%$. The wide wavelength coverage allows $E(B-V)$ and
$R_V$ to be constrained simultaneously. After the correction all five ratios are
consistent with Case~B within the scatter between bins. These measurements are
based on the spectra before the DIG subtraction.

Tables~\ref{tab:fluxes} and \ref{tab:ionic} list, respectively, the observed and
reddening-corrected fluxes of all emission lines measured in the integrated
DIG-subtracted spectra of the two nebulae and of their bright limbs (apertures
shown in Fig.~\ref{fig:o3maps_bins}), and the ionic abundances and ionization
correction factors derived from them. Flux measurements in [\ion{O}{i}]~$\lambda\lambda6300,6364$ and
[\ion{S}{iii}]~$\lambda9069$ are purposely excluded due to residual airglow and
telluric contamination. The physical properties and element abundances derived from the flux measurements, ionic abundances, and ICFs provided here are given in Table~\ref{tab:phys_and_abund}.

\begin{figure}
    \centering
    \includegraphics[width=\linewidth]{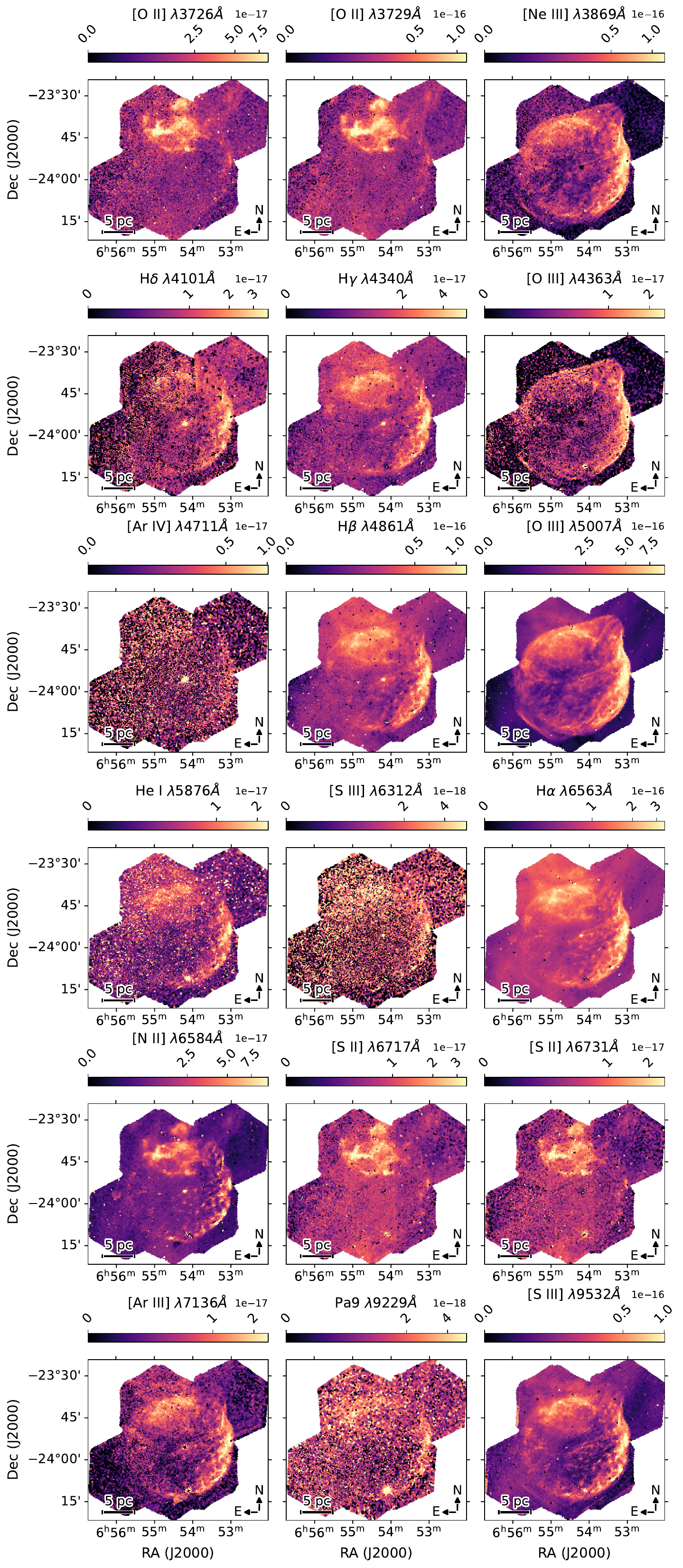}
    \caption{Brightness maps (not corrected for reddening; in erg~s$^{-1}$~cm$^{-2}$~arcsec$^{-2}$) in \revone{most relevant emission lines measured} for S~308.}
    \label{fig:app:maps_s308}
\end{figure}

\begin{figure*}
    \centering
    \includegraphics[width=\linewidth]{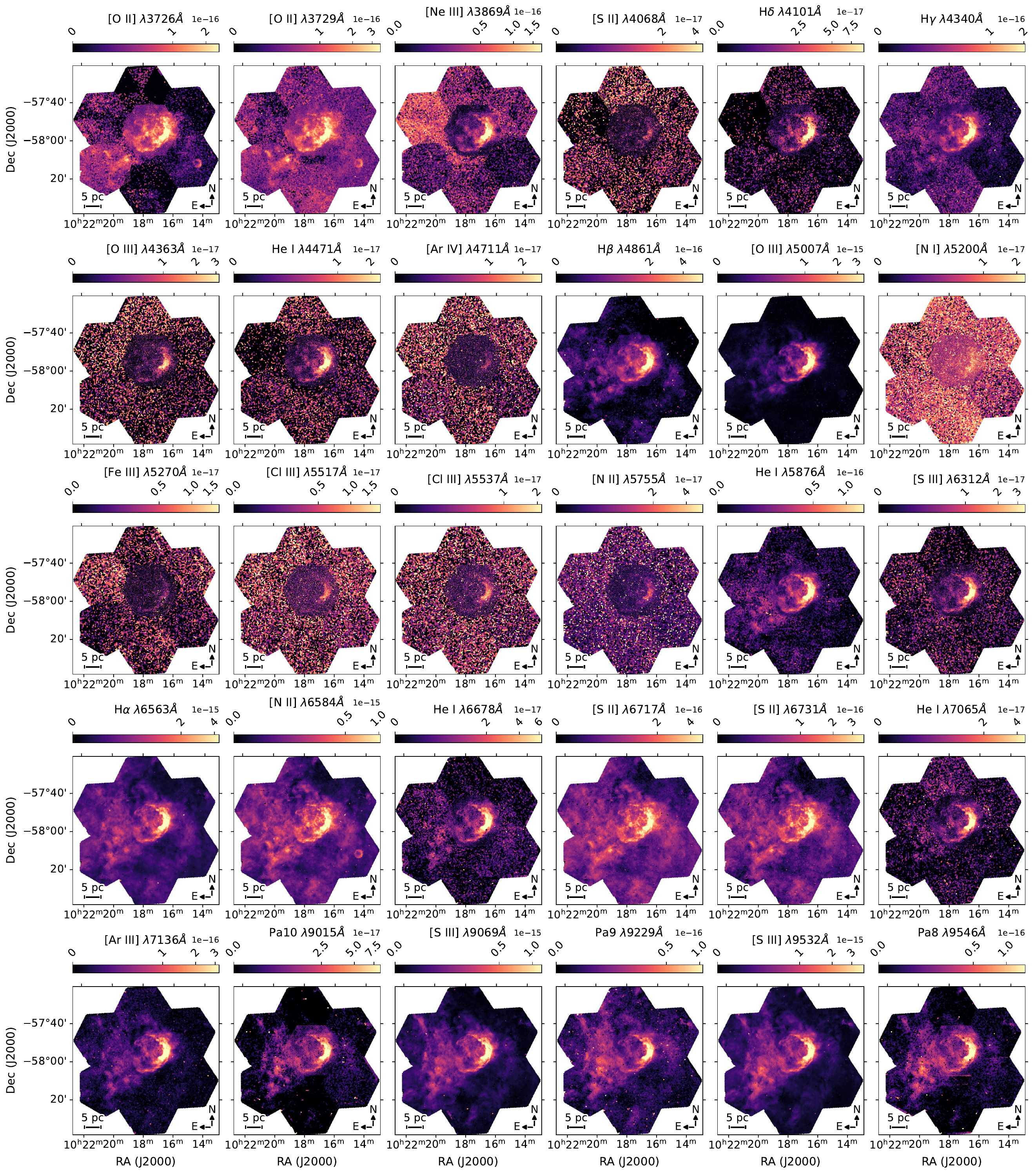}
    \caption{Brightness maps (not corrected for reddening; in erg~s$^{-1}$~cm$^{-2}$~arcsec$^{-2}$) in \revone{most relevant emission lines measured} for NGC~3199.}
    \label{fig:app:maps_ngc3199}
\end{figure*}

In the main text we present images of S\,308 and NGC\,3199 in several strong
lines and in the auroral [\ion{O}{iii}]~$\lambda4363$ line. Here we show maps in
most of the emission lines detected in the two nebulae
(Figs.~\ref{fig:app:maps_s308} and \ref{fig:app:maps_ngc3199}, respectively),
reconstructed from the per-fiber measurements as described in
Sec.~\ref{sec:red:specific}. These maps are corrected neither for reddening nor
for the DIG contribution. As above, [\ion{O}{i}]~$\lambda\lambda6300,6364$ is
neither shown nor analysed, because the significant contamination by bright sky
lines would require additional data processing that is beyond the scope of this
paper.

\begin{figure*}
    \centering
    \includegraphics[width=\linewidth]{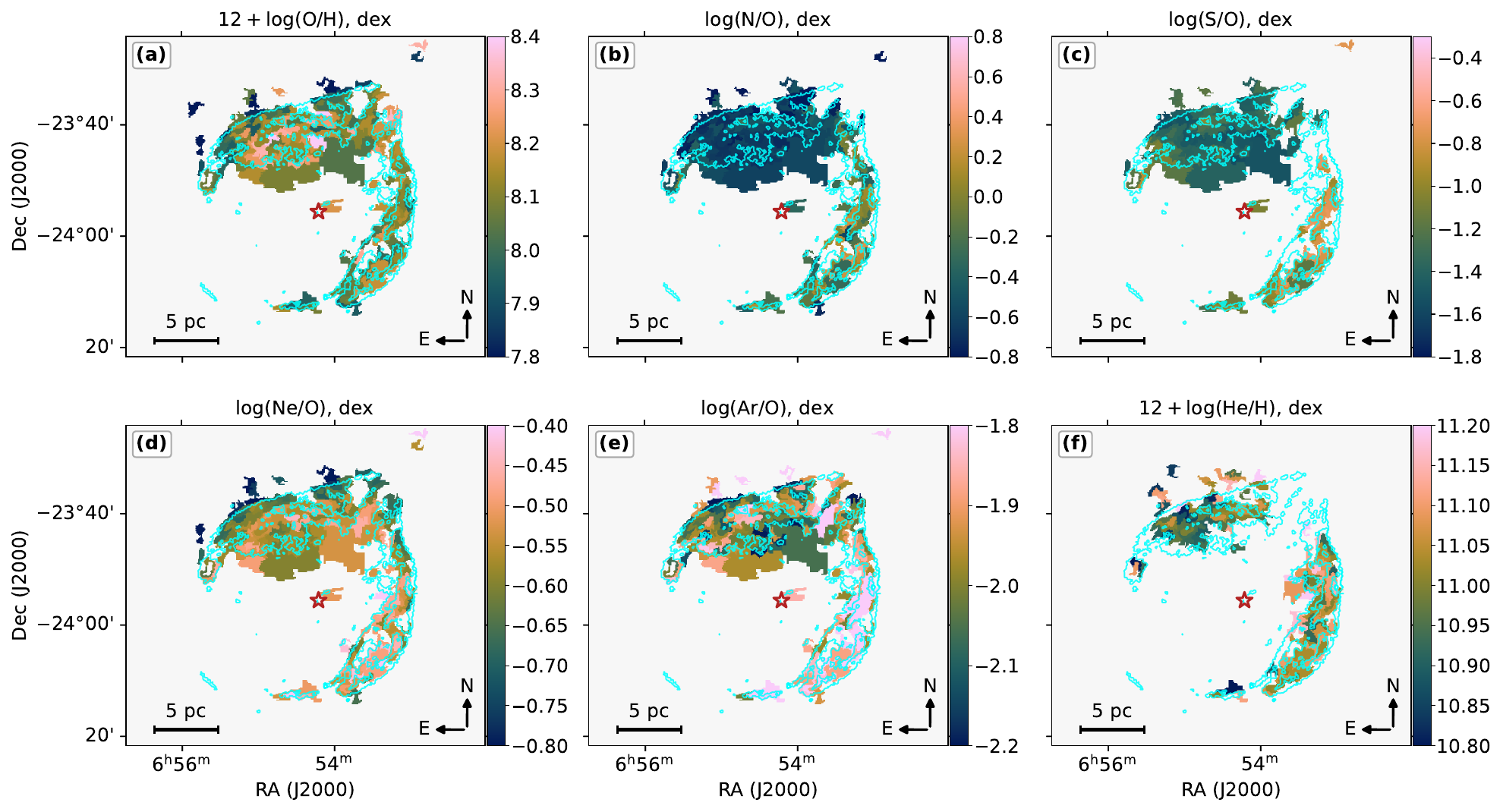}
    \caption{Chemical abundances of S~308 measured in bins. Panels a--f show oxygen, nitrogen, sulfur, neon, argon, and helium abundances, respectively. Only bins with $S/N>3$ in involved emission lines are shown. Contours show the \OIII\ \revone{brightness distribution corresponding to levels $\rm [3, 6, 12, 24] \times 10^{-16}\ erg\ s^{-1}\ cm^{-2}\ arcsec^{-2}$}. Star sign denotes the location of the WR star.}
    \label{fig:s308_chem}
\end{figure*}

\begin{figure*}
    \centering
    \includegraphics[width=\linewidth]{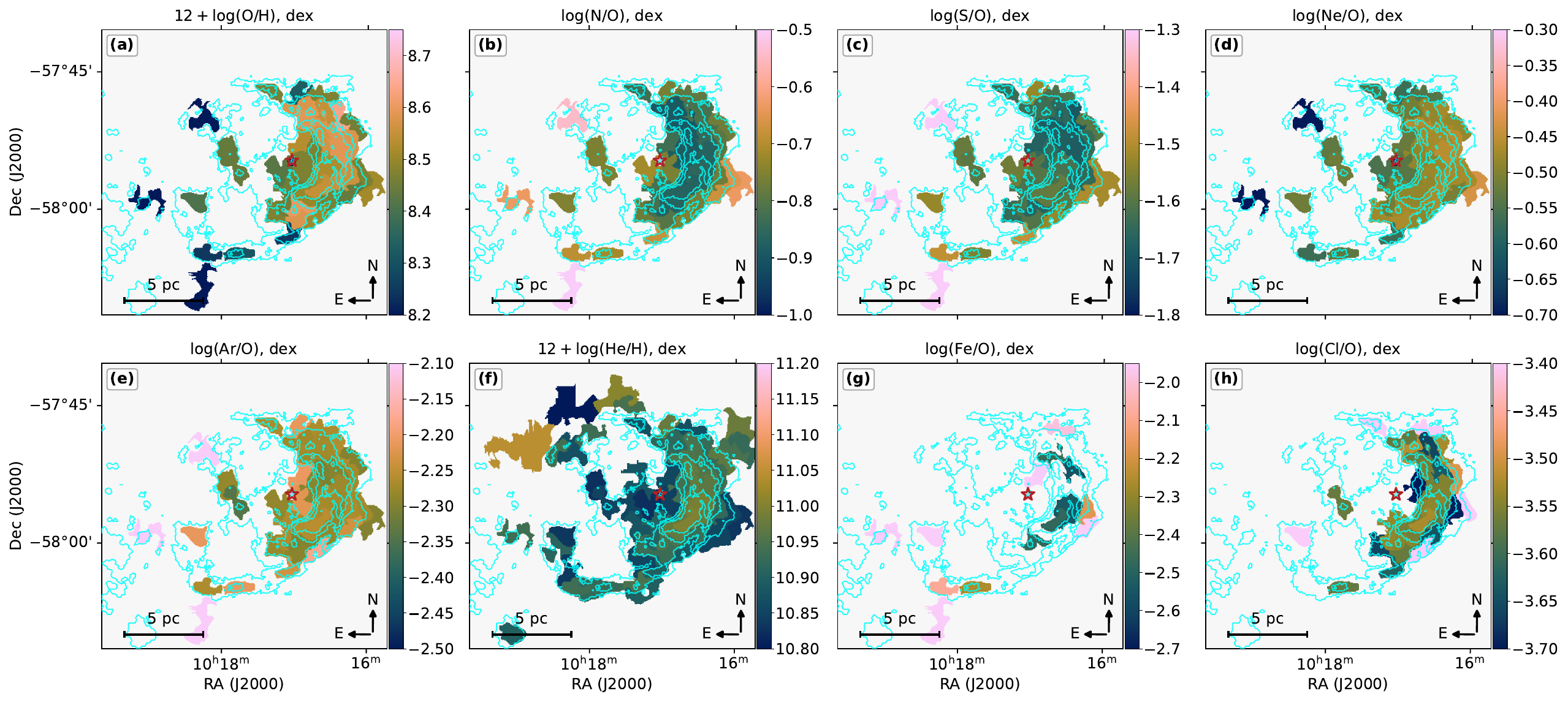}
    \caption{Same as in Fig.~\ref{fig:s308_chem}, but for NGC~3199. Two additional panels (g) and (h) show iron and chlorine abundances. Contours show \Ha\ \revone{brightness distribution corresponding to levels $\rm  [8, 16, 32, 64] \times 10^{-16}\ erg\ s^{-1}\ cm^{-2}\ arcsec^{-2}$}.}
    \label{fig:ngc3199_chem}
\end{figure*}

Figures~\ref{fig:s308_chem} and \ref{fig:ngc3199_chem} show the spatial
distribution of the chemical abundances measured in individual bins, which
complement the radial and azimuthal distributions in
Figs.~\ref{fig:S308_radial_abund} and \ref{fig:NGC3199_radial_abund} and are discussed in
Sec.~\ref{sec:disc:inhomogeneities}. Only bins with $S/N>3$ in all the lines involved in a
given diagnostic are shown, which is why the coverage differs between panels.
For NGC\,3199 two additional panels show the iron and chlorine abundances, which
are measured only in this object owing to its higher surface brightness and
metallicity.

\begin{table*}[]
    \centering
    \caption{Measured and reddening-corrected emission line fluxes for integrated DIG-subtracted spectra for entire \revone{S~308} and NGC~3199 and their bright limbs. The apertures are shown in Fig.~\ref{fig:o3maps_bins}}
    \label{tab:fluxes}
\begin{scriptsize}
\begin{tabular}{lcccccccc}
\hline
Quantity & \multicolumn{2}{c}{S 308: integral} & \multicolumn{2}{c}{S 308: bright limb} & \multicolumn{2}{c}{NGC 3199: integral} & \multicolumn{2}{c}{NGC 3199: bright limb} \\
 & Observed & Corrected & Observed & Corrected & Observed & Corrected & Observed & Corrected \\
\hline
$F({\rm H}\beta)$,  & $1.53\pm0.04$ & $1.84\pm0.15$ & $3.23\pm0.05$ & $3.79\pm0.17$ & $15.29\pm0.08$ & $291.86\pm7.13$ & $38.66\pm0.14$ & $908.47\pm14.54$ \\
$10^{-17}$ erg/s/cm$^{2}$/arcsec$^2$  &   &   &   &   &   &   &   &   \\
\multicolumn{9}{c}{Other line fluxes normalized to $F({\rm H}\beta)=100$} \\
${\rm [O\,II]\ 3726\,\AA}$ & $45.49\pm4.39$ & $48.90\pm8.97$ & $9.10\pm3.12$ & $9.33\pm3.52$ & $59.27\pm2.71$ & $131.13\pm7.99$ & $47.69\pm1.20$ & $111.45\pm4.25$ \\
${\rm [O\,II]\ 3729\,\AA}$ & $58.67\pm5.26$ & $61.83\pm10.85$ & $11.65\pm3.60$ & $11.89\pm3.82$ & $68.56\pm2.19$ & $151.76\pm7.79$ & $60.30\pm1.03$ & $140.64\pm4.65$ \\
${\rm [Ne\,III]\ 3869\,\AA}$ & $150.54\pm5.59$ & $158.51\pm24.43$ & $158.72\pm3.67$ & $166.02\pm14.70$ & $24.95\pm1.60$ & $51.28\pm4.04$ & $29.07\pm0.70$ & $62.59\pm2.29$ \\
${\rm H\zeta\ 3889\,\AA}$ & $17.91\pm3.27$ & $18.63\pm4.21$ & $19.59\pm1.83$ & $20.56\pm2.61$ & $8.92\pm1.13$ & $18.24\pm2.41$ & $10.79\pm0.48$ & $23.03\pm1.23$ \\
${\rm [Ne\,III]\ 3968\,\AA}$ & $8.29\pm1.65$ & $8.73\pm2.29$ & $7.58\pm1.19$ & $7.90\pm1.43$ & $4.15\pm1.00$ & $8.00\pm2.02$ & $6.01\pm0.52$ & $12.21\pm1.08$ \\
${\rm H\epsilon\ 3970\,\AA}$ & $32.77\pm2.21$ & $34.47\pm5.46$ & $35.91\pm1.60$ & $37.37\pm3.79$ & $1.75\pm0.77$ & $3.23\pm1.51$ & $5.76\pm0.52$ & $11.54\pm1.08$ \\
${\rm He\,I\ 4026\,\AA}$ & $6.07\pm2.31$ & $6.43\pm2.53$ & $3.88\pm1.47$ & $3.85\pm1.49$ & -- & -- & $1.30\pm0.29$ & $2.57\pm0.61$ \\
${\rm [S\,II]\ 4068\,\AA}$ & -- & -- & $3.97\pm1.72$ & $4.12\pm1.85$ & $2.55\pm0.73$ & $4.66\pm1.37$ & $1.76\pm0.28$ & $3.31\pm0.50$ \\
${\rm H\delta\ 4101\,\AA}$ & $16.18\pm2.24$ & $16.71\pm3.55$ & $18.00\pm1.53$ & $18.69\pm2.29$ & $13.44\pm0.54$ & $23.69\pm1.37$ & $15.40\pm0.23$ & $28.20\pm0.85$ \\
${\rm H\gamma\ 4340\,\AA}$ & $38.26\pm2.16$ & $39.49\pm5.73$ & $42.86\pm1.67$ & $43.83\pm3.85$ & $31.31\pm0.55$ & $46.04\pm2.01$ & $32.78\pm0.28$ & $49.57\pm1.34$ \\
${\rm [O\,III]\ 4363\,\AA}$ & $33.05\pm2.48$ & $33.82\pm5.35$ & $29.48\pm1.52$ & $30.15\pm2.80$ & $1.74\pm0.36$ & $2.48\pm0.50$ & $2.11\pm0.13$ & $3.12\pm0.20$ \\
${\rm He\,I\ 4471\,\AA}$ & -- & -- & $3.90\pm1.46$ & $3.91\pm1.56$ & $1.51\pm0.41$ & $1.97\pm0.54$ & $2.82\pm0.19$ & $3.82\pm0.27$ \\
${\rm [Fe\,III]\ 4659\,\AA}$ & -- & -- & -- & -- & -- & -- & $0.31\pm0.13$ & $0.37\pm0.16$ \\
${\rm He\,II\ 4686\,\AA}$ & $5.21\pm1.61$ & $5.19\pm1.77$ & $2.25\pm0.92$ & $2.20\pm0.90$ & -- & -- & -- & -- \\
${\rm [Ar\,IV]\ 4711\,\AA}$ & $9.73\pm2.53$ & $9.64\pm2.82$ & $7.84\pm1.47$ & $7.97\pm1.57$ & -- & -- & $0.45\pm0.20$ & $0.49\pm0.22$ \\
${\rm [Ar\,IV]\ 4740\,\AA}$ & $6.31\pm2.28$ & $6.31\pm2.49$ & $3.78\pm1.29$ & $3.85\pm1.26$ & -- & -- & -- & -- \\
${\rm [O\,III]\ 4959\,\AA}$ & $406.23\pm10.28$ & $404.82\pm51.34$ & $418.32\pm6.35$ & $416.06\pm29.74$ & $170.30\pm1.00$ & $159.93\pm5.94$ & $199.64\pm0.95$ & $186.26\pm4.48$ \\
${\rm [O\,III]\ 5007\,\AA}$ & $1219.92\pm30.86$ & $1214.33\pm153.33$ & $1256.21\pm19.06$ & $1248.52\pm88.33$ & $511.40\pm2.99$ & $465.48\pm17.06$ & $599.52\pm2.87$ & $541.31\pm13.04$ \\
${\rm He\,I\ 5016\,\AA}$ & $5.52\pm2.72$ & $5.37\pm2.69$ & -- & -- & -- & -- & -- & -- \\
${\rm [N\,I]\ 5200\,\AA}$ & $14.57\pm2.58$ & $14.61\pm3.03$ & $11.58\pm1.52$ & $11.37\pm1.77$ & $3.99\pm0.45$ & $3.25\pm0.39$ & $2.22\pm0.19$ & $1.77\pm0.17$ \\
${\rm [Fe\,III]\ 5270\,\AA}$ & -- & -- & -- & -- & $0.85\pm0.36$ & $0.67\pm0.28$ & -- & -- \\
${\rm [Cl\,III]\ 5517\,\AA}$ & -- & -- & -- & -- & $1.30\pm0.31$ & $0.90\pm0.22$ & $1.17\pm0.12$ & $0.78\pm0.08$ \\
${\rm [Cl\,III]\ 5537\,\AA}$ & -- & -- & -- & -- & -- & -- & $0.54\pm0.10$ & $0.35\pm0.07$ \\
${\rm [N\,II]\ 5755\,\AA}$ & -- & -- & -- & -- & $1.17\pm0.24$ & $0.72\pm0.16$ & $1.39\pm0.09$ & $0.83\pm0.06$ \\
${\rm He\,I\ 5876\,\AA}$ & $9.94\pm4.36$ & $9.78\pm4.33$ & $13.46\pm2.18$ & $13.03\pm2.19$ & $21.02\pm0.35$ & $12.38\pm0.45$ & $23.25\pm0.18$ & $13.18\pm0.31$ \\
${\rm [S\,III]\ 6312\,\AA}$ & -- & -- & $2.78\pm1.22$ & $2.69\pm1.15$ & $3.81\pm0.85$ & $1.95\pm0.43$ & $4.19\pm0.35$ & $1.97\pm0.17$ \\
${\rm [N\,II]\ 6548\,\AA}$ & $20.80\pm1.10$ & $19.66\pm2.26$ & $17.74\pm0.55$ & $16.87\pm1.15$ & $59.08\pm0.60$ & $26.83\pm0.87$ & $52.82\pm0.40$ & $22.66\pm0.50$ \\
${\rm H\alpha\ 6563\,\AA}$ & $292.88\pm8.77$ & $277.99\pm31.28$ & $291.34\pm5.00$ & $277.99\pm17.48$ & $634.34\pm4.65$ & $286.32\pm9.89$ & $670.98\pm3.36$ & $286.32\pm6.48$ \\
${\rm [N\,II]\ 6584\,\AA}$ & $62.46\pm3.30$ & $59.45\pm6.84$ & $53.27\pm1.66$ & $50.54\pm3.40$ & $177.42\pm1.81$ & $79.47\pm2.66$ & $158.63\pm1.21$ & $67.06\pm1.46$ \\
${\rm He\,I\ 6678\,\AA}$ & -- & -- & $3.27\pm0.97$ & $3.19\pm0.93$ & $7.99\pm0.18$ & $3.46\pm0.13$ & $9.13\pm0.09$ & $3.72\pm0.08$ \\
${\rm [S\,II]\ 6717\,\AA}$ & $21.21\pm1.30$ & $19.90\pm2.42$ & $4.27\pm0.74$ & $4.00\pm0.75$ & $89.87\pm0.72$ & $38.37\pm1.22$ & $78.92\pm0.43$ & $31.67\pm0.67$ \\
${\rm [S\,II]\ 6731\,\AA}$ & $17.75\pm1.09$ & $16.85\pm2.04$ & $4.15\pm0.69$ & $3.90\pm0.74$ & $67.66\pm0.51$ & $28.69\pm0.92$ & $59.71\pm0.31$ & $23.82\pm0.50$ \\
${\rm He\,I\ 7065\,\AA}$ & -- & -- & -- & -- & $5.76\pm0.17$ & $2.15\pm0.09$ & $6.19\pm0.08$ & $2.16\pm0.05$ \\
${\rm [Ar\,III]\ 7136\,\AA}$ & $13.24\pm1.66$ & $12.44\pm1.95$ & $21.95\pm1.05$ & $20.60\pm1.55$ & $46.66\pm0.31$ & $17.00\pm0.53$ & $51.47\pm0.24$ & $17.45\pm0.36$ \\
${\rm [O\,II]\ 7320\,\AA}$ & -- & -- & -- & -- & $8.95\pm0.84$ & $3.03\pm0.29$ & $7.70\pm0.46$ & $2.42\pm0.14$ \\
${\rm [O\,II]\ 7330\,\AA}$ & -- & -- & -- & -- & $5.18\pm0.81$ & $1.77\pm0.27$ & $4.68\pm0.46$ & $1.46\pm0.14$ \\
${\rm [Ar\,III]\ 7751\,\AA}$ & $16.43\pm6.56$ & $15.39\pm5.79$ & $4.15\pm1.95$ & $3.88\pm1.93$ & $13.12\pm1.98$ & $3.80\pm0.60$ & $14.35\pm0.98$ & $3.81\pm0.26$ \\
${\rm Pa12\ 8750\,\AA}$ & -- & -- & -- & -- & $4.87\pm0.74$ & $1.01\pm0.15$ & $5.26\pm0.26$ & $0.99\pm0.05$ \\
${\rm Pa11\ 8863\,\AA}$ & $5.45\pm2.07$ & $4.60\pm1.72$ & $3.78\pm1.49$ & $3.40\pm1.35$ & $2.74\pm0.42$ & $0.55\pm0.08$ & $4.91\pm0.21$ & $0.89\pm0.04$ \\
${\rm Pa10\ 9015\,\AA}$ & -- & -- & -- & -- & $10.05\pm0.57$ & $1.98\pm0.12$ & $10.68\pm0.21$ & $1.87\pm0.05$ \\
${\rm Pa9\ 9229\,\AA}$ & -- & -- & -- & -- & $13.57\pm0.64$ & $2.54\pm0.14$ & $14.45\pm0.28$ & $2.40\pm0.06$ \\
${\rm [S\,III]\ 9531\,\AA}$ & $89.39\pm4.30$ & $79.98\pm7.72$ & $92.51\pm2.10$ & $83.65\pm4.47$ & $563.23\pm5.87$ & $98.62\pm2.82$ & $589.67\pm4.64$ & $91.18\pm1.70$ \\
${\rm Pa8\ 9546\,\AA}$ & $4.78\pm1.85$ & $4.28\pm1.82$ & $6.31\pm0.90$ & $5.71\pm0.87$ & $18.16\pm1.65$ & $3.19\pm0.27$ & $18.98\pm1.27$ & $2.94\pm0.20$ \\
\hline
\end{tabular}

\end{scriptsize}
\end{table*}

\begin{table*}
    \centering
    \caption{Ionic abundances and ICFs for integrated DIG-subtracted spectra for entire \revone{S~308} and NGC~3199 and their bright limbs. \revone{`Measured $T_e$' and `Empirical $T_e$' correspond to values obtained with $\tenii$ and $\tesiii$ measured directly or derived from $\teoiii$, respectively. Abundances marked with the DI14 use the ICFs from \cite{Delgado-Inglada2014}; the others use those from \cite{Izotov2006}.}}
    \label{tab:ionic}
\begin{scriptsize}
\begin{tabular}{lcccccccc}
\hline
Quantity & \multicolumn{2}{c}{S 308: integral} & \multicolumn{2}{c}{S 308: bright limb} & \multicolumn{2}{c}{NGC 3199: integral} & \multicolumn{2}{c}{NGC 3199: bright limb} \\
 & \multicolumn{2}{c}{\revone{Empirical}  $T_e$} & \multicolumn{2}{c}{\revone{Empirical} $T_e$} & \revone{Measured} $T_e$ & \revone{Empirical}  $T_e$ & \revone{Measured} $T_e$ & \revone{Empirical}  $T_e$ \\
\hline
$12+\log({\rm O^+/H})$ & \multicolumn{2}{c}{$7.17\pm0.11$} & \multicolumn{2}{c}{$6.60\pm0.17$} & $8.38\pm0.18$ & $8.25\pm0.14$ & $8.11\pm0.05$ & $8.16\pm0.12$ \\
$12+\log({\rm O^{++}/H})$ & \multicolumn{2}{c}{$7.92\pm0.04$} & \multicolumn{2}{c}{$8.01\pm0.03$} & $8.31\pm0.10$ & $8.31\pm0.10$ & $8.34\pm0.03$ & $8.34\pm0.03$ \\
$12+\log({\rm N^+/H})$ & \multicolumn{2}{c}{$6.80\pm0.07$} & \multicolumn{2}{c}{$6.81\pm0.06$} & $7.43\pm0.11$ & $7.36\pm0.09$ & $7.23\pm0.03$ & $7.26\pm0.07$ \\
$12+\log({\rm S^+/H})$ & \multicolumn{2}{c}{$5.72\pm0.07$} & \multicolumn{2}{c}{$5.15\pm0.10$} & $6.44\pm0.11$ & $6.36\pm0.08$ & $6.23\pm0.03$ & $6.26\pm0.07$ \\
$12+\log({\rm S^{++}/H})$ & \multicolumn{2}{c}{$6.44\pm0.13$} & \multicolumn{2}{c}{$6.53\pm0.16$} & $6.90\pm0.10$ & $6.89\pm0.19$ & $6.83\pm0.03$ & $6.83\pm0.17$ \\
$12+\log({\rm Ne^{++}/H})$ & \multicolumn{2}{c}{$7.41\pm0.05$} & \multicolumn{2}{c}{$7.52\pm0.03$} & $7.85\pm0.13$ & $7.85\pm0.13$ & $7.90\pm0.04$ & $7.90\pm0.04$ \\
$12+\log({\rm Ar^{++}/H})$ & \multicolumn{2}{c}{$5.71\pm0.16$} & \multicolumn{2}{c}{$6.03\pm0.17$} & $6.29\pm0.12$ & $6.27\pm0.24$ & $6.26\pm0.04$ & $6.26\pm0.21$ \\
$12+\log({\rm Ar^{3+}/H})$ & \multicolumn{2}{c}{$5.64\pm0.11$} & \multicolumn{2}{c}{$5.59\pm0.08$} & -- & -- & $5.15\pm0.25$ & $5.15\pm0.25$ \\
$12+\log({\rm Cl^{++}/H})$ & \multicolumn{2}{c}{--} & \multicolumn{2}{c}{--} & $5.15\pm0.18$ & $5.14\pm0.29$ & $4.96\pm0.07$ & $4.95\pm0.26$ \\
$12+\log({\rm Fe^{++}/H})$ & \multicolumn{2}{c}{--} & \multicolumn{2}{c}{--} & -- & -- & $5.29\pm0.24$ & $5.29\pm0.24$ \\
$12+\log({\rm He^+/H})$ & \multicolumn{2}{c}{$10.83\pm0.24$} & \multicolumn{2}{c}{$10.90\pm0.09$} & $10.86\pm0.02$ & $10.86\pm0.02$ & $10.95\pm0.01$ & $10.95\pm0.01$ \\
$12+\log({\rm He^{++}/H})$ & \multicolumn{2}{c}{$9.67\pm0.16$} & \multicolumn{2}{c}{$9.29\pm0.20$} & -- & -- & -- & -- \\
$\rm ICF(Ar)$ & \multicolumn{2}{c}{$1.00\pm0.01$} & \multicolumn{2}{c}{$1.04\pm0.03$} & $1.12\pm0.05$ & $1.09\pm0.02$ & $1.03\pm0.01$ & $1.04\pm0.01$ \\
$\rm ICF(Ar)_{\rm DI14}$ & \multicolumn{2}{c}{$0.70\pm0.31$} & \multicolumn{2}{c}{$1.15\pm0.33$} & $1.00\pm0.44$ & $0.98\pm0.47$ & $1.00\pm0.39$ & $0.99\pm0.43$ \\
$\rm ICF(Cl)$ & \multicolumn{2}{c}{--} & \multicolumn{2}{c}{--} & $1.24\pm0.09$ & $1.19\pm0.04$ & $1.15\pm0.01$ & $1.16\pm0.03$ \\
$\rm ICF(Cl)_{\rm DI14}$ & \multicolumn{2}{c}{--} & \multicolumn{2}{c}{--} & $1.27\pm0.15$ & $1.26\pm0.15$ & $1.25\pm0.15$ & $1.26\pm0.14$ \\
$\rm ICF(Fe)$ & \multicolumn{2}{c}{--} & \multicolumn{2}{c}{--} & -- & -- & $3.94\pm0.28$ & $3.67\pm0.55$ \\
$\rm ICF(N)$ & \multicolumn{2}{c}{$6.14\pm0.95$} & \multicolumn{2}{c}{$21.03\pm7.99$} & $2.22\pm0.46$ & $2.55\pm0.37$ & $3.08\pm0.20$ & $2.88\pm0.39$ \\
$\rm ICF(N)_{\rm DI14}$ & \multicolumn{2}{c}{$7.50\pm1.59$} & \multicolumn{2}{c}{$34.76\pm21.59$} & $3.61\pm1.61$ & $4.84\pm1.39$ & $6.94\pm0.94$ & $6.12\pm1.78$ \\
$\rm ICF(Ne)$ & \multicolumn{2}{c}{$1.07\pm0.04$} & \multicolumn{2}{c}{$0.95\pm0.02$} & $1.85\pm0.46$ & $1.63\pm0.17$ & $1.42\pm0.07$ & $1.48\pm0.14$ \\
$\rm ICF(Ne)_{\rm DI14}$ & \multicolumn{2}{c}{$1.04\pm0.12$} & \multicolumn{2}{c}{$1.05\pm0.14$} & $4.74\pm1.49$ & $3.97\pm0.60$ & $3.18\pm0.24$ & $3.41\pm0.53$ \\
$\rm ICF(S)$ & \multicolumn{2}{c}{$1.52\pm0.14$} & \multicolumn{2}{c}{$4.04\pm1.34$} & $0.99\pm0.05$ & $1.02\pm0.05$ & $1.09\pm0.03$ & $1.06\pm0.06$ \\
$\rm ICF(S)_{\rm DI14}$ & \multicolumn{2}{c}{$1.34\pm0.15$} & \multicolumn{2}{c}{$1.96\pm0.21$} & $0.93\pm0.12$ & $0.94\pm0.12$ & $0.96\pm0.11$ & $0.96\pm0.12$ \\
\hline
\end{tabular}

\end{scriptsize}
\end{table*}

\end{document}

%% file: authors.tex
%%%%%%%%%%%%%%%%%%%%%%%%%%%%%%%%%%%%%%%%%%%%%%%%%%%%%%%%%%%%%%%%%%%%%%%%%%%

\newcommand{\OSU}{\label{OSU} Department of Astronomy, The Ohio State University, 140 West 18th Avenue, Columbus, Ohio 43210, USA}

\newcommand{\Alberta}{\label{Alberta} Department of Physics, University of Alberta, Edmonton, AB T6G 2E1, Canada}

\newcommand{\ANU}{\label{ANU} Research School of Astronomy and Astrophysics, Australian National University, Canberra, ACT 2611, Australia}

\newcommand{\IPAC}{\label{IPAC} Caltech-IPAC, 1200 E. California Blvd. Pasadena, CA 91125, USA}

\newcommand{\Carnegie}{\label{Carnegie} The Observatories of the Carnegie Institution for Science, 813 Santa Barbara Street, Pasadena, CA 91101, USA}

\newcommand{\CCAPP}{\label{CCAPP} Center for Cosmology and Astroparticle Physics, 191 West Woodruff Avenue, Columbus, OH 43210, USA}

\newcommand{\CfA}{\label{CfA} Harvard-Smithsonian Center for Astrophysics, 60 Garden Street, Cambridge, MA 02138, USA}

\newcommand{\CITEVA}{\label{CITEVA} Centro de Astronomía (CITEVA), Universidad de Antofagasta, Avenida Angamos 601, Antofagasta, Chile}

\newcommand{\CNRS}{\label{CNRS} CNRS, IRAP, 9 Av. du Colonel Roche, BP 44346, F-31028 Toulouse cedex 4, France}

\newcommand{\ESO}{\label{ESO} European Southern Observatory, Karl-Schwarzschild Stra{\ss}e 2, D-85748 Garching bei M\"{u}nchen, Germany}

\newcommand{\HD}{\label{HD} Astronomisches Rechen-Institut, Zentrum f\"{u}r Astronomie der Universit\"{a}t Heidelberg, M\"{o}nchhofstra\ss e 12-14, D-69120 Heidelberg, Germany}

\newcommand{\ICRAR}{\label{ICRAR} International Centre for Radio Astronomy Research, University of Western Australia, 35 Stirling Highway, Crawley, WA 6009, Australia}

\newcommand{\IRAM}{\label{IRAM} Institut de Radioastronomie Millim\'{e}trique (IRAM), 300 Rue de la Piscine, F-38406 Saint Martin d'H\`{e}res, France}

\newcommand{\ITA}{\label{ITA} Universit\"{a}t Heidelberg, Zentrum f\"{u}r Astronomie, Institut f\"{u}r Theoretische Astrophysik, Albert-Ueberle-Str 2, D-69120 Heidelberg, Germany}

\newcommand{\IWR}{\label{IWR} Universit\"{a}t Heidelberg, Interdisziplin\"{a}res Zentrum f\"{u}r Wissenschaftliches Rechnen, Im Neuenheimer Feld 205, D-69120 Heidelberg, Germany}

\newcommand{\JHU}{\label{JHU} Department of Physics and Astronomy, The Johns Hopkins University, Baltimore, MD 21218, USA}

\newcommand{\Leiden}{\label{Leiden} Leiden Observatory, Leiden University, P.O. Box 9513, 2300 RA Leiden, The Netherlands}

\newcommand{\Maryland}{\label{Maryland} Department of Astronomy, University of Maryland, College Park, MD 20742, USA}

\newcommand{\MPE}{\label{MPE} Max-Planck-Institut f\"{u}r extraterrestrische Physik, Giessenbachstra{\ss}e 1, D-85748 Garching, Germany}

\newcommand{\MPIA}{\label{MPIA} Max-Planck-Institut f\"{u}r Astronomie, K\"{o}nigstuhl 17, D-69117, Heidelberg, Germany}

\newcommand{\Nagoya}{\label{Nagoya} Department of Physics, Nagoya University, Furo-cho, Chikusa-ku, Nagoya, Aichi 464-8602, Japan}

\newcommand{\NRAO}{\label{NRAO} National Radio Astronomy Observatory, 520 Edgemont Road, Charlottesville, VA 22903-2475, USA}

\newcommand{\OAN}{\label{OAN} Observatorio Astron\'{o}mico Nacional (IGN), C/Alfonso XII, 3, E-28014 Madrid, Spain}

\newcommand{\ObsParis}{\label{ObsParis} Sorbonne Universit\'{e}, Observatoire de Paris, Universit\'{e} PSL, CNRS, LERMA, F-75014, Paris, France}

\newcommand{\Princeton}{\label{Princeton} Department of Astrophysical Sciences, Princeton University, Princeton, NJ 08544 USA}

\newcommand{\UToledo}{\label{UToledo} University of Toledo, 2801 W. Bancroft St., Mail Stop 111, Toledo, OH, 43606}

\newcommand{\Toulouse}{\label{Toulouse} Universit\'{e} de Toulouse, UPS-OMP, IRAP, F-31028 Toulouse cedex 4, France}

\newcommand{\UBonn}{\label{UBonn} Argelander-Institut f\"ur Astronomie, Universit\"at Bonn, Auf dem H\"ugel 71, 53121 Bonn, Germany}

\newcommand{\UChile}{\label{UChile} Departamento de Astronom\'{i}a, Universidad de Chile, Camino del Observatorio 1515, Las Condes, Santiago, Chile}

\newcommand{\UConn}{\label{UConn} Department of Physics, University of Connecticut, Storrs, CT, 06269, USA}

\newcommand{\UCSD}{\label{UCSD} Center for Astrophysics and Space Sciences, Department of Physics,  University of California, San Diego, 9500 Gilman Drive, La Jolla, CA 92093, USA}

\newcommand{\UGent}{\label{UGent} Sterrenkundig Observatorium, Universiteit Gent, Krijgslaan 281 S9, B-9000 Gent, Belgium}

\newcommand{\ULyon}{\label{ULyon} Univ Lyon, Univ Lyon 1, ENS de Lyon, CNRS, Centre de Recherche Astrophysique de Lyon UMR5574,\\ F-69230 Saint-Genis-Laval, France}

\newcommand{\UMass}{\label{UMass} University of Massachusetts—Amherst, 710 N. Pleasant Street, Amherst, MA 01003, USA}

\newcommand{\UWyoming}{\label{UWyoming} Department of Physics and Astronomy, University of Wyoming, Laramie, WY 82071, USA}

\newcommand{\LAM}{\label{LAM} Aix Marseille Univ, CNRS, CNES, LAM (Laboratoire d’Astrophysique de Marseille), Marseille, France}

\newcommand{\UHawaii}{\label{UHawaii} Institute for Astronomy, University of Hawaii, 2680 Woodlawn Drive, Honolulu, HI 96822, USA}

\newcommand{\UCM}{\label{UCM} Departamento de F\'{\i}sica de la Tierra y Astrof\'{\i}sica, Universidad Complutense de Madrid, E-28040, Spain}

\newcommand{\IPARC}{\label{IPARC} Instituto de F\'{\i}sica de Part\'{\i}culas y del Cosmos IPARCOS, Facultad de Ciencias F\'{\i}sicas, Universidad Complutense de Madrid, E-28040, Spain}

\newcommand{\STScI}{\label{STScI} Space Telescope Science Institute, 3700 San Martin Drive, Baltimore, MD 21218, USA}

\newcommand{\McMaster}{\label{McMaster} Department of Physics and Astronomy, McMaster University, 1280 Main Street West, Hamilton, ON L8S 4M1, Canada}

\newcommand{\INAF}{\label{INAF} INAF -- Osservatorio Astrofisico di Arcetri, Largo E. Fermi 5, I-50157, Firenze, Italy}

\newcommand{\Sydney}{\label{Sydney} Sydney Institute for Astronomy, School of Physics A28, The University of Sydney, NSW 2006, Australia}

\newcommand{\UA}{\label{UA} Centro de Astronomía (CITEVA), Universidad de Antofagasta, Avenida Angamos 601, Antofagasta, Chile}

\newcommand{\CITA}{\label{CITA} Canadian Institute for Theoretical Astrophysics (CITA), University of Toronto, 60 St George St, Toronto, ON M5S 3H8, Canada}

\newcommand{\ASIAA}{\label{ASIAA} Institute of Astronomy and Astrophysics, Academia Sinica, No. 1, Sec. 4, Roosevelt Road, Taipei 10617, Taiwan}

\newcommand{\TKU}{\label{TKU} Department of Physics, Tamkang University, No.151, Yingzhuan Rd., Tamsui Dist., New Taipei City 251301, Taiwan}

\newcommand{\PSMA}{\label{PSMA} Penn State Mont Alto, 1 Campus Drive, Mont Alto, PA  17237, USA}

\newcommand{\ILL}{\label{ILL} ILL}

\newcommand{\stromlo}{\label{stromlo} Research School of Astronomy and Astrophysics, Australian National University, Mt Stromlo Observatory, Weston Creek, ACT 2611, Australia}

\newcommand{\ohiggins}{\label{ohiggins} Centro de investigaci\'on en Astronom\'ia, Facultad de Ingenier\;ia, Ciencia y Tecnolog\;ia, Universidad Bernardo O’Higgins, Av. Viel 1497, Santiago, 8370993, Chile}

\newcommand{\mcdonald}{\label{McDonald} McDonald Observatory, The University of Texas at Austin, 1 University Station, Austin, TX 78712-0259, USA}

\newcommand{\naoc}{\label{NAOC} Chinese Academy of Sciences South America Center for Astronomy, National Astronomical Observatories, CAS, Beijing 100101, China}

\newcommand{\ucn}{\label{UCN} Instituto de Astronom\'ia, Universidad Cat\'olica del Norte, Av. Angamos 0610, Antofagasta, Chile}

\newcommand{\udp}{\label{UDP} Universidad Diego Portales, Instituto de Estudios Astrof\'isicos, Facultad de Ingenier\'ia y Ciencias, Av. Ej\'ercito Libertador 441, Santiago, Chile}

\newcommand{\unam}{\label{UNAM} Instituto de Astronom\'ia, Universidad Nacional Aut\'onoma de M\'exico, A.P. 70-264, 04510, Mexico, D.F., M\'exico}

\newcommand{\iraunam}{\label{IRAUNAM} Instituto de Radioastronom\'ia y Astrof\'isica, Universidad Nacional Aut\'onoma de M\'exico, Morelia 58089, Mich., M\'exico}

\newcommand{\colorado}{\label{Colorado} Department of Physics, Colorado College, 14 East Cache la Poudre St., Colorado Springs, CO, 80903, USA}

\newcommand{\unamens}{\label{UNAMENS} 
Instituto de Astronom\'ia, Universidad Nacional Aut\'onoma de M\'exico, Ap. 106, 22800 Ensenada, BC, Mexico}

\newcommand{\unammor}{\label{UNAMMOR} Instituto de Ciencias F\'isicas, Universidad Nacional Aut\'onoma de M\'exico, Av. Universidad s/n, 62210 Cuernavaca, Morelos, Mexico}

\newcommand{\abudhabi}{\label{AbuDhabi} New York University Abu Dhabi, PO Box 129188, Abu Dhabi, UAE}

\newcommand{\adtwo}{\label{ADtwo} Center for Astrophysics and Space Science, NYUAD Research Institute, New York University Abu Dhabi, PO Box 129188, Abu Dhabi, UAE}

\newcommand{\sai}{\label{SAI} Sternberg Astronomical Institute, Lomonosov Moscow State University, Universitetskij pr., 13, Moscow, 119234, Russia}

\newcommand{\apo}{\label{APO} Apache Point Observatory and New Mexico State
University, P.O. Box 59, Sunspot, NM, 88349-0059, USA}

\newcommand{\UnknownInst}{\label{UnknownInst} Affiliation TBD}
%%%%%%%%%%%%%%%%%%%%%%%%%%%%%%%%%%%%%%%%%%%%%%%%%%%%%%%%%%%%%%%%%%%%%%%%%%%

\author{
        Oleg~V.~Egorov\orcid{0000-0002-4755-118X}\inst{\ref{HD}}\thanks{\email{oleg.egorov@uni-heidelberg.de}}  
        \and
        Kathryn Kreckel\inst{\ref{HD}}
        \and 
        Guillermo A. Blanc \inst{\ref{Carnegie},\ref{UChile}}
        \and
        Niv Drory\inst{\ref{McDonald}}
        \and
        Evgeniya~S.~Egorova\inst{\ref{HD}}
        \and 
        Jos\'e~G.~Fern\'andez-Trincado\inst{\ref{ohiggins}}
        \and
        Pablo Garc\'ia\orcid{0000-0002-8586-6721}\inst{\ref{NAOC},\ref{UCN}}
        \and
        Evelyn J. Johnston\inst{\ref{UDP}}
        \and
        Slawa Kabanovic\inst{\ref{HD}}
        \and
        Dhanesh Krishnarao\orcid{0000-0002-7955-7359}\inst{\ref{Colorado}}
        \and
        Fu-Heng Liang\orcid{0000-0003-2496-1247}\inst{\ref{HD}} 
        \and
        Knox~S.~Long\inst{\ref{STScI}} \and
        Alfredo Mej\'ia-Narv\'aez\inst{\ref{UChile}}
        \and 
        Jos\'e Eduardo M\'endez Delgado\inst{\ref{UNAM}} \and
        Christophe~Morisset\inst{\ref{UNAMENS}, \ref{UNAMMOR}}
        \and
        Sebastian~F.~Sanchez\inst{\ref{UNAM}}
        \and 
        Andreas~A.~C.~Sander\inst{\ref{HD}}
        \and 
        Amrita~Singh\inst{\ref{UChile}}
        \and
        Jes\'us A. Toal\'a\inst{\ref{IRAUNAM}}
        \and 
        \revone{Dmitry~Bizyaev}\inst{\ref{APO}, \ref{SAI}}
        \and 
        \revone{Ivan~Yu.~Katkov}\orcid{0000-0002-6425-6879}\inst{\ref{AbuDhabi}, \ref{ADtwo}, \ref{SAI}}
        % \and
        % other LVM team members (order TBD)\inst{\ref{UnknownInst}}
}

\institute{\HD  \and \Carnegie \and \UChile 
\and \mcdonald \and \ohiggins \and \naoc \and \ucn \and \udp \and \colorado \and \STScI \and \unam \and \unamens \and \unammor \and \iraunam \and \apo \and \sai \and \abudhabi \and \adtwo 
}

%% file: WRBubbles.bib
@ARTICLE{Scheuermann2022,
       author = {{Scheuermann}, Fabian and {Kreckel}, Kathryn and {Anand}, Gagandeep S. and {Blanc}, Guillermo A. and {Congiu}, Enrico and {Santoro}, Francesco and {Van Dyk}, Schuyler D. and {Barnes}, Ashley T. and {Bigiel}, Frank and {Glover}, Simon C.~O. and {Groves}, Brent and {Klessen}, Ralf S. and {Kruijssen}, J.~M. Diederik and {Rosolowsky}, Erik and {Schinnerer}, Eva and {Schruba}, Andreas and {Watkins}, Elizabeth J. and {Williams}, Thomas G.},
        title = "{Planetary nebula luminosity function distances for 19 galaxies observed by PHANGS-MUSE}",
      journal = {\mnras},
         year = 2022,
        month = apr,
       volume = {511},
       number = {4},
        pages = {6087-6109},
          doi = {10.1093/mnras/stac110},
archivePrefix = {arXiv},
       eprint = {2201.04641},
 primaryClass = {astro-ph.GA},
       adsurl = {https://ui.adsabs.harvard.edu/abs/2022MNRAS.511.6087S}
}

@ARTICLE{Camilloni2024,
       author = {{Camilloni}, Francesco and {Becker}, Werner and {Sasaki}, Manami},
        title = "{S 308 and other X-ray emitting bubbles around Wolf-Rayet stars}",
      journal = {\aap},
         year = 2024,
        month = jan,
       volume = {681},
          eid = {A122},
        pages = {A122},
          doi = {10.1051/0004-6361/202347970},
archivePrefix = {arXiv},
       eprint = {2311.17879},
 primaryClass = {astro-ph.HE},
       adsurl = {https://ui.adsabs.harvard.edu/abs/2024A&A...681A.122C}
}

@ARTICLE{Arnal1996,
       author = {{Arnal}, E. Marcelo and {Cappa}, Cristina E.},
        title = "{The HI distribution in the environment of the WR star HD 50896}",
      journal = {\mnras},
         year = 1996,
        month = apr,
       volume = {279},
       number = {3},
        pages = {788-798},
          doi = {10.1093/mnras/279.3.788},
       adsurl = {https://ui.adsabs.harvard.edu/abs/1996MNRAS.279..788A}
}

@ARTICLE{James2013,
       author = {{James}, B.~L. and {Tsamis}, Y.~G. and {Walsh}, J.~R. and {Barlow}, M.~J. and {Westmoquette}, M.~S.},
        title = "{The Lyman break analogue Haro 11: spatially resolved chemodynamics with VLT FLAMES}",
      journal = {\mnras},
         year = 2013,
        month = apr,
       volume = {430},
       number = {3},
        pages = {2097-2112},
          doi = {10.1093/mnras/stt034},
archivePrefix = {arXiv},
       eprint = {1301.1288},
 primaryClass = {astro-ph.GA},
       adsurl = {https://ui.adsabs.harvard.edu/abs/2013MNRAS.430.2097J}
}

@ARTICLE{Bunker2023,
       author = {{Bunker}, Andrew J. and {Saxena}, Aayush and {Cameron}, Alex J. and {Willott}, Chris J. and {Curtis-Lake}, Emma and {Jakobsen}, Peter and {Carniani}, Stefano and {Smit}, Renske and {Maiolino}, Roberto and {Witstok}, Joris and {Curti}, Mirko and {D'Eugenio}, Francesco and {Jones}, Gareth C. and {Ferruit}, Pierre and {Arribas}, Santiago and {Charlot}, Stephane and {Chevallard}, Jacopo and {Giardino}, Giovanna and {de Graaff}, Anna and {Looser}, Tobias J. and {L{\"u}tzgendorf}, Nora and {Maseda}, Michael V. and {Rawle}, Tim and {Rix}, Hans-Walter and {Del Pino}, Bruno Rodr{\'\i}guez and {Alberts}, Stacey and {Egami}, Eiichi and {Eisenstein}, Daniel J. and {Endsley}, Ryan and {Hainline}, Kevin and {Hausen}, Ryan and {Johnson}, Benjamin D. and {Rieke}, George and {Rieke}, Marcia and {Robertson}, Brant E. and {Shivaei}, Irene and {Stark}, Daniel P. and {Sun}, Fengwu and {Tacchella}, Sandro and {Tang}, Mengtao and {Williams}, Christina C. and {Willmer}, Christopher N.~A. and {Baker}, William M. and {Baum}, Stefi and {Bhatawdekar}, Rachana and {Bowler}, Rebecca and {Boyett}, Kristan and {Chen}, Zuyi and {Circosta}, Chiara and {Helton}, Jakob M. and {Ji}, Zhiyuan and {Kumari}, Nimisha and {Lyu}, Jianwei and {Nelson}, Erica and {Parlanti}, Eleonora and {Perna}, Michele and {Sandles}, Lester and {Scholtz}, Jan and {Suess}, Katherine A. and {Topping}, Michael W. and {{\"U}bler}, Hannah and {Wallace}, Imaan E.~B. and {Whitler}, Lily},
        title = "{JADES NIRSpec Spectroscopy of GN-z11: Lyman-{\ensuremath{\alpha}} emission and possible enhanced nitrogen abundance in a z = 10.60 luminous galaxy}",
      journal = {\aap},
         year = 2023,
        month = sep,
       volume = {677},
          eid = {A88},
        pages = {A88},
          doi = {10.1051/0004-6361/202346159},
archivePrefix = {arXiv},
       eprint = {2302.07256},
 primaryClass = {astro-ph.GA},
       adsurl = {https://ui.adsabs.harvard.edu/abs/2023A&A...677A..88B}
}

@ARTICLE{Feltre2026,
       author = {{Feltre}, A. and {Belfiore}, F. and {Cresci}, G. and {Corbelli}, E. and {Tomi{\v{c}}i{\'c}}, N. and {Mannucci}, F. and {Marconi}, A. and {Bertola}, E. and {Bracci}, C. and {Cataldi}, E. and {Ceci}, M. and {Curti}, M. and {D'Amato}, Q. and {Ginolfi}, M. and {Koch}, E. and {Lamperti}, I. and {Magrini}, L. and {Marconcini}, C. and {Plat}, A. and {Scialpi}, M. and {Tozzi}, G. and {Ulivi}, L. and {Venturi}, G. and {Zanchettin}, M.~V. and {Chakraborty}, A. and {Amiri}, A.},
        title = "{M$^{3}$D: Mosaicking M33 with MUSE datacubes: I. Unveiling the diversity of H II regions in M33 with MUSE}",
      journal = {\aap},
         year = 2026,
        month = feb,
       volume = {706},
          eid = {A367},
        pages = {A367},
          doi = {10.1051/0004-6361/202557122},
archivePrefix = {arXiv},
       eprint = {2509.15305},
 primaryClass = {astro-ph.GA},
       adsurl = {https://ui.adsabs.harvard.edu/abs/2026A&A...706A.367F}
}

@ARTICLE{Haid2018,
       author = {{Haid}, S. and {Walch}, S. and {Seifried}, D. and {W{\"u}nsch}, R. and {Dinnbier}, F. and {Naab}, T.},
        title = "{The relative impact of photoionizing radiation and stellar winds on different environments}",
      journal = {\mnras},
         year = 2018,
        month = aug,
       volume = {478},
       number = {4},
        pages = {4799-4815},
          doi = {10.1093/mnras/sty1315},
archivePrefix = {arXiv},
       eprint = {1804.10218},
 primaryClass = {astro-ph.GA},
       adsurl = {https://ui.adsabs.harvard.edu/abs/2018MNRAS.478.4799H}
}

@ARTICLE{Georgy2012,
       author = {{Georgy}, C. and {Ekstr{\"o}m}, S. and {Meynet}, G. and {Massey}, P. and {Levesque}, E.~M. and {Hirschi}, R. and {Eggenberger}, P. and {Maeder}, A.},
        title = "{Grids of stellar models with rotation. II. WR populations and supernovae/GRB progenitors at Z = 0.014}",
      journal = {\aap},
         year = 2012,
        month = jun,
       volume = {542},
          eid = {A29},
        pages = {A29},
          doi = {10.1051/0004-6361/201118340},
archivePrefix = {arXiv},
       eprint = {1203.5243},
 primaryClass = {astro-ph.SR},
       adsurl = {https://ui.adsabs.harvard.edu/abs/2012A&A...542A..29G}
}

@ARTICLE{Barclay2024,
       author = {{Barclay}, Krister D.~G. and {Rosu}, Sophie and {Richardson}, Noel D. and {Chen{\'e}}, Andr{\'e}-Nicolas and {St-Louis}, Nicole and {Ignace}, Richard and {Moffat}, Anthony F.~J.},
        title = "{Using CHIRON spectroscopy to test the hypothesis of a precessing orbit for the WN4 star EZ CMa}",
      journal = {\mnras},
         year = 2024,
        month = jan,
       volume = {527},
       number = {2},
        pages = {2198-2208},
          doi = {10.1093/mnras/stad3289},
archivePrefix = {arXiv},
       eprint = {2310.15986},
 primaryClass = {astro-ph.SR},
       adsurl = {https://ui.adsabs.harvard.edu/abs/2024MNRAS.527.2198B}
}

@ARTICLE{Moffat2026,
       author = {{Moffat}, Anthony F.~J. and {Ignace}, Richard and {Chen{\'e}}, Andr{\'e}-Nicolas and {Lenoir-Craig}, Guillaume},
        title = "{BRITE Nanosat Photometry Reveals Bright Spots in the Single Wolf─Rayet Star EZ CMa That Can Drive Spectral-line-emitting Corotating Interaction Regions}",
      journal = {\apj},
         year = 2026,
        month = mar,
       volume = {999},
       number = {1},
          eid = {45},
        pages = {45},
          doi = {10.3847/1538-4357/ae3187},
       adsurl = {https://ui.adsabs.harvard.edu/abs/2026ApJ...999...45M}
}

@ARTICLE{Rodriguez2002,
       author = {{Rodr{\'\i}guez}, M.},
        title = "{Iron abundance in H II regions}",
      journal = {\aap},
         year = 2002,
        month = jul,
       volume = {389},
        pages = {556-567},
          doi = {10.1051/0004-6361:20011823},
archivePrefix = {arXiv},
       eprint = {astro-ph/0203394},
 primaryClass = {astro-ph},
       adsurl = {https://ui.adsabs.harvard.edu/abs/2002A&A...389..556R}
}

@ARTICLE{Orte-Garcia2025,
       author = {{Orte-Garc{\'\i}a}, M. and {Esteban}, C. and {M{\'e}ndez-Delgado}, J.~E. and {Garc{\'\i}a-Rojas}, J. and {Arellano-C{\'o}rdova}, K.~Z. and {Rosales-Ortega}, F.~F. and {Reyes-Rodr{\'\i}guez}, E.},
        title = "{Chlorine abundances in star-forming regions of the local Universe}",
      journal = {\aap},
         year = 2025,
        month = may,
       volume = {697},
          eid = {A130},
        pages = {A130},
          doi = {10.1051/0004-6361/202553950},
archivePrefix = {arXiv},
       eprint = {2503.17180},
 primaryClass = {astro-ph.GA},
       adsurl = {https://ui.adsabs.harvard.edu/abs/2025A&A...697A.130O}
}

@ARTICLE{Luisi2021,
       author = {{Luisi}, Matteo and {Anderson}, Loren D. and {Schneider}, Nicola and {Simon}, Robert and {Kabanovic}, Slawa and {G{\"u}sten}, Rolf and {Zavagno}, Annie and {Broos}, Patrick S. and {Buchbender}, Christof and {Guevara}, Cristian and {Jacobs}, Karl and {Justen}, Matthias and {Klein}, Bernd and {Linville}, Dylan and {R{\"o}llig}, Markus and {Russeil}, Delphine and {Stutzki}, J{\"u}rgen and {Tiwari}, Maitraiyee and {Townsley}, Leisa K. and {Tielens}, Alexander G.~G.~M.},
        title = "{Stellar feedback and triggered star formation in the prototypical bubble RCW 120}",
      journal = {Science Advances},
         year = 2021,
        month = apr,
       volume = {7},
       number = {15},
        pages = {eabe9511},
          doi = {10.1126/sciadv.abe9511},
archivePrefix = {arXiv},
       eprint = {2104.04568},
 primaryClass = {astro-ph.GA},
       adsurl = {https://ui.adsabs.harvard.edu/abs/2021SciA....7.9511L}
}

@ARTICLE{Pabst2019,
       author = {{Pabst}, C. and {Higgins}, R. and {Goicoechea}, J.~R. and {Teyssier}, D. and {Berne}, O. and {Chambers}, E. and {Wolfire}, M. and {Suri}, S.~T. and {Guesten}, R. and {Stutzki}, J. and {Graf}, U.~U. and {Risacher}, C. and {Tielens}, A.~G.~G.~M.},
        title = "{Disruption of the Orion molecular core 1 by wind from the massive star {\ensuremath{\theta}}$^{1}$ Orionis C}",
      journal = {\nat},
         year = 2019,
        month = jan,
       volume = {565},
       number = {7741},
        pages = {618-621},
          doi = {10.1038/s41586-018-0844-1},
archivePrefix = {arXiv},
       eprint = {1901.04221},
 primaryClass = {astro-ph.GA},
       adsurl = {https://ui.adsabs.harvard.edu/abs/2019Natur.565..618P}
}

@ARTICLE{Gruendl2000,
       author = {{Gruendl}, Robert A. and {Chu}, You-Hua and {Dunne}, Bryan C. and {Points}, Sean D.},
        title = "{A Morphological Diagnostic for Dynamical Evolution of Wolf-Rayet Bubbles}",
      journal = {\aj},
         year = 2000,
        month = nov,
       volume = {120},
       number = {5},
        pages = {2670-2678},
          doi = {10.1086/316830},
archivePrefix = {arXiv},
       eprint = {astro-ph/0007385},
 primaryClass = {astro-ph},
       adsurl = {https://ui.adsabs.harvard.edu/abs/2000AJ....120.2670G}
}

@ARTICLE{Meyer2020,
       author = {{Meyer}, D.~M.-A. and {Oskinova}, L.~M. and {Pohl}, M. and {Petrov}, M.},
        title = "{On the ring nebulae around runaway Wolf-Rayet stars}",
      journal = {\mnras},
         year = 2020,
        month = aug,
       volume = {496},
       number = {3},
        pages = {3906-3911},
          doi = {10.1093/mnras/staa1700},
archivePrefix = {arXiv},
       eprint = {2006.06027},
 primaryClass = {astro-ph.SR},
       adsurl = {https://ui.adsabs.harvard.edu/abs/2020MNRAS.496.3906M}
}

@ARTICLE{Villa-Durango2025,
       author = {{Villa-Durango}, M{\'o}nica A. and {Barrera-Ballesteros}, Jorge and {Rom{\'a}n-Z{\'u}{\~n}iga}, Carlos G. and {Moran}, Emma R. and {Ybarra}, Jason E. and {M{\'e}ndez-Delgado}, J. Eduardo and {Drory}, Niv and {Kreckel}, Kathryn and {Ibarra-Medel}, Hector and {S{\'a}nchez}, S.~F. and {Johnston}, Evelyn J. and {Roman-Lopes}, A. and {Hernandez}, Jes{\'u}s and {Fern{\'a}ndez-Trincado}, Jos{\'e} G. and {Stutz}, Amelia M. and {Henney}, William J. and {Ghosh}, A. and {Sarbadhicary}, Sumit K. and {Lugo-Aranda}, A.~Z. and {Bizyaev}, Dmitry and {Jones}, Amy M. and {Blanc}, Guillermo A.},
        title = "{SDSS-V Local Volume Mapper (LVM): revealing the structure of the Rosette Nebula}",
      journal = {\mnras},
         year = 2025,
        month = oct,
       volume = {543},
       number = {2},
        pages = {1196-1213},
          doi = {10.1093/mnras/staf1530},
archivePrefix = {arXiv},
       eprint = {2509.10665},
 primaryClass = {astro-ph.GA},
       adsurl = {https://ui.adsabs.harvard.edu/abs/2025MNRAS.543.1196V}
}

@ARTICLE{Ibarra-Medel2026,
       author = {{Ibarra-Medel}, H.~J. and {Lugo-Aranda}, A.~Z. and {Zerme{\~n}o}, R. de J. and {S{\'a}nchez}, Sebasti{\'a}n F. and {Casta{\~n}eda-Carlos}, Lesly and {M{\'e}ndez-Delgado}, J. Eduardo and {Kreckel}, K. and {van der Marel}, Roeland P. and {Orozco-Duarte}, R. and {Wofford}, Aida and {Negrete}, Castalia Alenka and {Cruz-Gonz{\'a}lez}, Irene and {Rom{\'a}n-Z{\'u}{\~n}iga}, Carlos G. and {Blanc}, Guillermo A. and {Johnston}, Evelyn J. and {Katkov}, Ivan and {Mej{\'\i}a-Narv{\'a}ez}, Alfredo J. and {Wong}, Tony and {Egorov}, Oleg V.},
        title = "{SDSS-V Local Volume Mapper (LVM): Dithered Data Cube Reconstruction with 3dcubegen}",
      journal = {arXiv e-prints},
         year = 2026,
        month = aug,
          eid = {arXiv:2608.02597},
        pages = {arXiv:2608.02597},
archivePrefix = {arXiv},
       eprint = {2608.02597},
 primaryClass = {astro-ph.IM},
       adsurl = {https://ui.adsabs.harvard.edu/abs/2026arXiv260802597I}
}

@ARTICLE{Orozco-Duarte2026,
       author = {{Orozco-Duarte}, R. and {M{\'e}ndez-Delgado}, J.~E. and {Toal{\'a}}, J.~A. and {Sabin}, L. and {Morisset}, C. and {S{\'a}nchez}, S.~F. and {Ibarra-Medel}, H. and {Henney}, W.~J. and {Lugo-Aranda}, A.~Z. and {Singh}, A. and {Johnston}, E.~J. and {Roman-Lopes}, A. and {Rom{\'a}n-Z{\'u}{\~n}iga}, C.~G. and {Cruz-Gonzalez}, I. and {Stringfellow}, Guy S. and {Pe{\~n}a}, M. and {Wofford}, A. and {Egorova}, E. and {Arangur{\'e}}, O. and {Casta{\~n}eda-Carlos}, L.~C. and {Torres-Peimbert}, S. and {Hern{\'a}ndez-Mart{\'\i}nez}, L. and {Brownstein}, J.~R. and {Zerme{\~n}o}, R. de J. and {Katkov}, I. Yu. and {Egorov}, Oleg V. and {Mej{\'\i}a-Narv{\'a}ez}, A.~J. and {Blanc}, G.~A. and {M{\'o}nica} and {Villa-Durango}, A.},
        title = "{SDSS-V LVM: Revealing the Physical and Chemical Structure of the Helix Nebula}",
      journal = {arXiv e-prints},
         year = 2026,
        month = jun,
          eid = {arXiv:2606.11394},
        pages = {arXiv:2606.11394},
          doi = {10.48550/arXiv.2606.11394},
archivePrefix = {arXiv},
       eprint = {2606.11394},
 primaryClass = {astro-ph.GA},
       adsurl = {https://ui.adsabs.harvard.edu/abs/2026arXiv260611394O}
}

@ARTICLE{Sattler2026,
       author = {{Sattler}, Natascha and {M{\'e}ndez-Delgado}, J. Eduardo and {Kreckel}, Kathryn and {Morisset}, Christophe and {Egorov}, Oleg and {Egorova}, Evgeniya and {Nemer}, Ahmad and {Liang}, Fu-Heng and {Sander}, A.~A.~C. and {Roman-Lopes}, Alexandre and {Rom{\'a}n-Z{\'u}{\~n}iga}, Carlos G. and {Johnston}, Evelyn J. and {S{\'a}nchez}, Sebasti{\'a}n F. and {Fern{\'a}ndez-Trincado}, Jos{\'e} G. and {Drory}, Niv and {Singh}, Amrita and {Bizyaev}, Dmitry and {Sarbadhicary}, Sumit K. and {Garc{\'\i}a}, Pablo and {Mej{\'\i}a-Narv{\'a}ez}, Alfredo and {Blanc}, Guillermo A.},
        title = "{SDSS-V LVM: Resolving physical conditions in the Trifid Nebula}",
      journal = {\aap},
         year = 2026,
        month = feb,
       volume = {706},
          eid = {A81},
        pages = {A81},
          doi = {10.1051/0004-6361/202558091},
archivePrefix = {arXiv},
       eprint = {2512.02802},
 primaryClass = {astro-ph.GA},
       adsurl = {https://ui.adsabs.harvard.edu/abs/2026A&A...706A..81S}
}

@ARTICLE{Fernandez-Martin2012,
       author = {{Fern{\'a}ndez-Mart{\'\i}n}, A. and {Mart{\'\i}n-Gord{\'o}n}, D. and {V{\'\i}lchez}, J.~M. and {P{\'e}rez Montero}, E. and {Riera}, A. and {S{\'a}nchez}, S.~F.},
        title = "{Ionization structure and chemical abundances of the Wolf-Rayet nebula NGC 6888 with integral field spectroscopy}",
      journal = {\aap},
         year = 2012,
        month = may,
       volume = {541},
          eid = {A119},
        pages = {A119},
          doi = {10.1051/0004-6361/201118421},
archivePrefix = {arXiv},
       eprint = {1204.5742},
 primaryClass = {astro-ph.GA},
       adsurl = {https://ui.adsabs.harvard.edu/abs/2012A&A...541A.119F}
}

@ARTICLE{Blanc2026,
       author = {{Blanc}, Guillermo A. and {Drory}, Niv and {S{\'a}nchez}, Sebasti{\'a}n F. and {Konidaris}, Nicholas P. and {Kreckel}, Kathryn and {Wong}, Tony and {Pellegrini}, Eric W. and {Froning}, Cynthia S. and {Herbst}, Tom and {Johnston}, Evelyn J. and et al.},
        title = "{The SDSS-V Local Volume Mapper (LVM): Technical Overview}",
      journal = {arXiv e-prints},
         year = 2026,
        month = oct,
          eid = {arXiv:2610.31936},
        pages = {arXiv:2610.31936},
          doi = {10.48550/arXiv.2610.31936},
archivePrefix = {arXiv},
       eprint = {2610.31936},
 primaryClass = {astro-ph.IM},
       adsurl = {https://ui.adsabs.harvard.edu/abs/2026arXiv261031936B}
}

@ARTICLE{Pruijt2025,
       author = {{Pruijt}, Brigitte G.~A. and {Monreal-Ibero}, Ana and {Weilbacher}, Peter M. and {Walsh}, Jeremy R. and {Kamann}, Sebastian and {Soemitro}, Azlizan A. and {Kusakabe}, Haruka and {Boogaard}, Leindert},
        title = "{Nitrogen enrichment through stellar chemical feedback at parsec scale in NGC 5253 as seen with MUSE─NFM}",
      journal = {\mnras},
         year = 2026,
        month = jun,
       volume = {549},
       number = {1},
          eid = {stag794},
        pages = {stag794},
          doi = {10.1093/mnras/stag794},
archivePrefix = {arXiv},
       eprint = {2509.07810},
 primaryClass = {astro-ph.GA},
       adsurl = {https://ui.adsabs.harvard.edu/abs/2026MNRAS.549ag794P}
}

@ARTICLE{Hung2021,
       author = {{Hung}, Clara Shang and {Ou}, Po-Sheng and {Chu}, You-Hua and {Gruendl}, Robert A. and {Li}, Chuan-Jui},
        title = "{A Multiwavelength Survey of Wolf-Rayet Nebulae in the Large Magellanic Cloud}",
      journal = {\apjs},
         year = 2021,
        month = feb,
       volume = {252},
       number = {2},
          eid = {21},
        pages = {21},
          doi = {10.3847/1538-4365/abcc00},
archivePrefix = {arXiv},
       eprint = {2101.01622},
 primaryClass = {astro-ph.GA},
       adsurl = {https://ui.adsabs.harvard.edu/abs/2021ApJS..252...21H}
}

@ARTICLE{Fesen2025,
       author = {{Fesen}, Robert A. and {Peitsch}, Manuel C. and {Pugh}, Martin R. and {Falls}, Bray and {Drechsler}, Marcel},
        title = "{The Ejecta Nebula Around the Wolf{\textendash}Rayet Star WR 71}",
      journal = {\aj},
         year = 2025,
        month = sep,
       volume = {170},
       number = {3},
          eid = {174},
        pages = {174},
          doi = {10.3847/1538-3881/adf3af},
archivePrefix = {arXiv},
       eprint = {2507.17946},
 primaryClass = {astro-ph.HE},
       adsurl = {https://ui.adsabs.harvard.edu/abs/2025AJ....170..174F}
}

@ARTICLE{Naze2003,
       author = {{Naz{\'e}}, Y. and {Rauw}, G. and {Manfroid}, J. and {Chu}, Y.-H. and {Vreux}, J.-M.},
        title = "{WR bubbles and He II emission}",
      journal = {\aap},
         year = 2003,
        month = sep,
       volume = {408},
        pages = {171-186},
          doi = {10.1051/0004-6361:20030847},
archivePrefix = {arXiv},
       eprint = {astro-ph/0306084},
 primaryClass = {astro-ph},
       adsurl = {https://ui.adsabs.harvard.edu/abs/2003A&A...408..171N}
}

@ARTICLE{Kollmeier2026,
       author = {{Kollmeier}, Juna A. and {Rix}, Hans-Walter and {Aerts}, Conny and {Aird}, James and {Vera Alfaro}, Pablo and {Almeida}, Andr{\'e}s and {Anderson}, Scott F. and {Arseneau}, Stefan M. and {Assef}, Roberto J. and {Aviram}, Shir and {Aydar}, Catarina and {Badenes}, Carles and {Bandyopadhyay}, Avrajit and {Barger}, Kat and {Barkhouser}, Robert H. and {Bauer}, Franz E. and {Behmard}, Aida and {Bender}, Chad and {Besser}, Felipe and {Bhattarai}, Binod and {Bilgi}, Pavaman and {Bird}, Jonathan and {Bizyaev}, Dmitry and {Blanc}, Guillermo A. and {Blanton}, Michael R. and {Bochanski}, John and {Bovy}, Jo and {Brandon}, Christopher and {Brandt}, William Nielsen and {Brownstein}, Joel R. and {Buchner}, Johannes and {Burchett}, Joseph N. and {Carlberg}, Joleen and {Casey}, Andrew R. and {Castaneda-Carlos}, Lesly and {Chakraborty}, Priyanka and {Chanam{\'e}}, Julio and {Chandra}, Vedant and {Cherinka}, Brian and {Chilingarian}, Igor and {Comparat}, Johan and {Cosens}, Maren and {Covey}, Kevin and {Crane}, Jeffrey D. and {Crumpler}, Nicole R. and {Cruz-Gonzalez}, Irene and {Cunha}, Katia and {Cunningham}, Tim and {Dai}, Xinyu and {Darling}, Jeremy and {Davidson}, Jr., James W. and {Davis}, Megan C. and {De Lee}, Nathan and {Deacon}, Niall and {M{\'e}ndez Delgado}, Jos{\'e} Eduardo and {Demasi}, Sebastian and {Demianenko}, Mariia and {Derwent}, Mark and {D'Onghia}, Elena and {Di Mille}, Francesco and {Dias}, Bruno and {Donor}, John and {Dow}, Peter N. and {Drory}, Niv and {Dwelly}, Tom and {Egorov}, Oleg and {Egorova}, Evgeniya and {El-Badry}, Kareem and {Engelman}, Mike and {Eracleous}, Mike and {Fan}, Xiaohui and {Farr}, Emily and {Fries}, Logan and {Frinchaboy}, Peter and {Froning}, Cynthia S. and {G{\"a}nsicke}, Boris T. and {Garc{\'\i}a}, Pablo and {Gelfand}, Joseph and {Gentile Fusillo}, Nicola Pietro and {Glover}, Simon and {Grabowski}, Katie and {Grebel}, Eva K. and {Green}, Paul J. and {Grier}, Catherine and {Gupta}, Pramod and {Gray}, Aidan C. and {H{\"a}berle}, Maximilian and {Hall}, Patrick B. and {Hammond}, Randolph P. and {Hawkins}, Keith and {Harding}, Albert C. and {Heged{\H{u}}s}, Viola and {Herbst}, Tom and {Hermes}, J.~J. and {Rodr{\'\i}guez Hidalgo}, Paola and {Hilder}, Thomas and {Hogg}, David W. and {Holtzman}, Jon A. and {Horta}, Danny and {Huang}, Yang and {Hwang}, Hsiang-Chih and {Ibarra-Medel}, Hector Javier and {Imig}, Julie and {Inight}, Keith and {Jana}, Arghajit and {Ji}, Alexander P. and {Jim{\'e}nez-Arranz}, {\'O}scar and {Jofre}, Paula and {Johns}, Matt and {Johnson}, Jennifer and {Johnson}, James W. and {Johnston}, Evelyn J. and {Jones}, Amy M. and {Katkov}, Ivan and {Knapp}, Gillian R. and {Koekemoer}, Anton M. and {Kounkel}, Marina and {Kreckel}, Kathryn and {Krishnarao}, Dhanesh and {Krumpe}, Mirko and {Kumari}, Nimisha and {Kupfer}, Thomas and {Lacerna}, Ivan and {Laporte}, Chervin and {Lepine}, Sebastien and {Li}, Jing and {Liu}, Xin and {Loebman}, Sarah and {Long}, Knox and {Roman-Lopes}, Alexandre and {Lu}, Yuxi and {Majewski}, Steven Raymond and {Maoz}, Dan and {McKinnon}, Kevin A. and {Medan}, Ilija and {Merloni}, Andrea and {Minniti}, Dante and {Morrison}, Sean and {Myers}, Natalie and {M{\'e}sz{\'a}ros}, Szabolcs and {Nandra}, Kirpal and {Nayak}, Prasanta K. and {Ness}, Melissa K. and {Nidever}, David L. and {O'Brien}, Thomas and {Oeur}, Micah and {Oravetz}, Audrey and {Oravetz}, Daniel and {Otto}, Jonah and {Pallathadka}, Gautham Adamane and {Palunas}, Povilas and {Pan}, Kaike and {Pappalardo}, Daniel and {Pandey}, Rakesh and {Negrete Pe{\~n}aloza}, Castalia Alenka and {Pinsonneault}, Marc H. and {Pogge}, Richard W. and {Taghizadeh Popp}, Manuchehr and {Price-Whelan}, Adrian M. and {Pulatova}, Nadiia and {Qiu}, Dan and {Ramirez}, Solange and {Rankine}, Amy and {Ricci}, Claudio and {Runnoe}, Jessie C. and {Sanchez}, Sebastian and {Salvato}, Mara and {Sarbadhicary}, Sumit K. and {Sattler}, Natascha and {Saydjari}, Andrew K. and {Sayres}, Conor and {Schinnerer}, Eva and {Schlaufman}, Kevin C. and {Schneider}, Donald P. and {Schreiber}, Matthias R. and {Schwope}, Axel and {Serna}, Javier and {Shen}, Yue and {Sif{\'o}n}, Crist{\'o}bal and {Singh}, Amrita and {Sinha}, Amaya and {Smee}, Stephen and {Song}, Ying-Yi and {Souto}, Diogo and {Stassun}, Keivan G. and {Steinmetz}, Matthias and {Stone-Martinez}, Alexander and {Stringfellow}, Guy and {Stutz}, Amelia and {S{\'a}nchez-Gallego}, Jos{\'e} and {Tan}, Jonathan C. and {Tayar}, Jamie and {Thai}, Riley and {Thakar}, Ani and {Ting}, Yuan-Sen and {Tkachenko}, Andrew and {Tovmassian}, Gagik and {Trakhtenbrot}, Benny and {Fern{\'a}ndez-Trincado}, Jos{\'e} G. and {Troup}, Nicholas},
        title = "{Sloan Digital Sky Survey. V. Pioneering Panoptic Spectroscopy}",
      journal = {\aj},
         year = 2026,
        month = jan,
       volume = {171},
       number = {1},
          eid = {52},
        pages = {52},
          doi = {10.3847/1538-3881/ae0576},
archivePrefix = {arXiv},
       eprint = {2507.06989},
 primaryClass = {astro-ph.IM},
       adsurl = {https://ui.adsabs.harvard.edu/abs/2026AJ....171...52K}
}

@ARTICLE{Sanders2006,
       author = {{Sanders}, J.~S.},
        title = "{Contour binning: a new technique for spatially resolved X-ray spectroscopy applied to Cassiopeia A}",
      journal = {\mnras},
         year = 2006,
        month = sep,
       volume = {371},
       number = {2},
        pages = {829-842},
          doi = {10.1111/j.1365-2966.2006.10716.x},
archivePrefix = {arXiv},
       eprint = {astro-ph/0606528},
 primaryClass = {astro-ph},
       adsurl = {https://ui.adsabs.harvard.edu/abs/2006MNRAS.371..829S}
}

@ARTICLE{Tuquet2024,
       author = {{Tuquet}, Selin and {St-Louis}, Nicole and {Drissen}, Laurent and {Raaijmakers}, Sylvain and {Rousseau-Nepton}, Laurie and {Martin}, Ren{\'e} Pierre and {Robert}, Carmelle and {Amram}, Philippe},
        title = "{Ring nebulae around Wolf-Rayet stars in M33 as seen by SITELLE}",
      journal = {\mnras},
         year = 2024,
        month = jun,
       volume = {530},
       number = {4},
        pages = {4153-4202},
          doi = {10.1093/mnras/stae786},
archivePrefix = {arXiv},
       eprint = {2403.12754},
 primaryClass = {astro-ph.SR},
       adsurl = {https://ui.adsabs.harvard.edu/abs/2024MNRAS.530.4153T}
}

@ARTICLE{Ramachandran2019,
       author = {{Ramachandran}, V. and {Hamann}, W.-R. and {Oskinova}, L.~M. and {Gallagher}, J.~S. and {Hainich}, R. and {Shenar}, T. and {Sander}, A.~A.~C. and {Todt}, H. and {Fulmer}, L.},
        title = "{Testing massive star evolution, star formation history, and feedback at low metallicity. Spectroscopic analysis of OB stars in the SMC Wing}",
      journal = {\aap},
         year = 2019,
        month = may,
       volume = {625},
          eid = {A104},
        pages = {A104},
          doi = {10.1051/0004-6361/201935365},
archivePrefix = {arXiv},
       eprint = {1903.01762},
 primaryClass = {astro-ph.SR},
       adsurl = {https://ui.adsabs.harvard.edu/abs/2019A&A...625A.104R}
}

@ARTICLE{Firmani1980,
       author = {{Firmani}, C. and {Koenigsberger}, G. and {Bisiacchi}, G.~F. and {Moffat}, A.~F.~J. and {Isserstedt}, J.},
        title = "{The binary nature of the single-line Wolf-Rayet star EZ CMa=HD 50896.}",
      journal = {\apj},
         year = 1980,
        month = jul,
       volume = {239},
        pages = {607-621},
          doi = {10.1086/158148},
       adsurl = {https://ui.adsabs.harvard.edu/abs/1980ApJ...239..607F}
}

@ARTICLE{Toala2011,
       author = {{Toal{\'a}}, J.~A. and {Arthur}, S.~J.},
        title = "{Radiation-hydrodynamic Models of the Evolving Circumstellar Medium around Massive Stars}",
      journal = {\apj},
         year = 2011,
        month = aug,
       volume = {737},
       number = {2},
          eid = {100},
        pages = {100},
          doi = {10.1088/0004-637X/737/2/100},
archivePrefix = {arXiv},
       eprint = {1106.4493},
 primaryClass = {astro-ph.SR},
       adsurl = {https://ui.adsabs.harvard.edu/abs/2011ApJ...737..100T}
}

@ARTICLE{Toala2017,
       author = {{Toal{\'a}}, J.~A. and {Marston}, A.~P. and {Guerrero}, M.~A. and {Chu}, Y. -H. and {Gruendl}, R.~A.},
        title = "{Hot Gas in the Wolf-Rayet Nebula NGC 3199}",
      journal = {\apj},
         year = 2017,
        month = sep,
       volume = {846},
       number = {1},
          eid = {76},
        pages = {76},
          doi = {10.3847/1538-4357/aa8554},
archivePrefix = {arXiv},
       eprint = {1708.02177},
 primaryClass = {astro-ph.SR},
       adsurl = {https://ui.adsabs.harvard.edu/abs/2017ApJ...846...76T}
}

@ARTICLE{Toala2015,
       author = {{Toal{\'a}}, J.~A. and {Guerrero}, M.~A. and {Ramos-Larios}, G. and {Guzm{\'a}n}, V.},
        title = "{WISE morphological study of Wolf-Rayet nebulae}",
      journal = {\aap},
         year = 2015,
        month = jun,
       volume = {578},
          eid = {A66},
        pages = {A66},
          doi = {10.1051/0004-6361/201525706},
archivePrefix = {arXiv},
       eprint = {1503.06878},
 primaryClass = {astro-ph.SR},
       adsurl = {https://ui.adsabs.harvard.edu/abs/2015A&A...578A..66T}
}

@ARTICLE{Toala2015_NGC2359,
       author = {{Toal{\'a}}, J.~A. and {Guerrero}, M.~A. and {Chu}, Y.-H. and {Gruendl}, R.~A.},
        title = "{On the diffuse X-ray emission from the Wolf-Rayet bubble NGC 2359}",
      journal = {\mnras},
         year = 2015,
        month = jan,
       volume = {446},
       number = {1},
        pages = {1083-1089},
          doi = {10.1093/mnras/stu2163},
archivePrefix = {arXiv},
       eprint = {1410.2037},
 primaryClass = {astro-ph.SR},
       adsurl = {https://ui.adsabs.harvard.edu/abs/2015MNRAS.446.1083T}
}

@ARTICLE{Toala2012a,
       author = {{Toal{\'a}}, J.~A. and {Guerrero}, M.~A. and {Chu}, Y. -H. and {Gruendl}, R.~A. and {Arthur}, S.~J. and {Smith}, R.~C. and {Snowden}, S.~L.},
        title = "{X-Ray Emission from the Wolf-Rayet Bubble S 308}",
      journal = {\apj},
         year = 2012,
        month = aug,
       volume = {755},
       number = {1},
          eid = {77},
        pages = {77},
          doi = {10.1088/0004-637X/755/1/77},
archivePrefix = {arXiv},
       eprint = {1201.2879},
 primaryClass = {astro-ph.SR},
       adsurl = {https://ui.adsabs.harvard.edu/abs/2012ApJ...755...77T}
}

@ARTICLE{Treffers1982,
       author = {{Treffers}, R.~R. and {Chu}, Y. -H.},
        title = "{Galactic ring nebulae associated with Wolf-rayet stars. V. The stellar wind blown bubbles.}",
      journal = {\apj},
         year = 1982,
        month = mar,
       volume = {254},
        pages = {569-577},
          doi = {10.1086/159767},
       adsurl = {https://ui.adsabs.harvard.edu/abs/1982ApJ...254..569T}
}

@ARTICLE{Schonrich2010,
       author = {{Sch{\"o}nrich}, Ralph and {Binney}, James and {Dehnen}, Walter},
        title = "{Local kinematics and the local standard of rest}",
      journal = {\mnras},
         year = 2010,
        month = apr,
       volume = {403},
       number = {4},
        pages = {1829-1833},
          doi = {10.1111/j.1365-2966.2010.16253.x},
archivePrefix = {arXiv},
       eprint = {0912.3693},
 primaryClass = {astro-ph.GA},
       adsurl = {https://ui.adsabs.harvard.edu/abs/2010MNRAS.403.1829S}
}

@ARTICLE{Lozinskaya1981,
       author = {{Lozinskaya}, T.~A. and {Tutukov}, A.~V.},
        title = "{On the Nature of Wolf-Rayet Stars with Ring Nebulae}",
      journal = {Nauchnye Informatsii},
         year = 1981,
        month = jan,
       volume = {49},
        pages = {21},
       adsurl = {https://ui.adsabs.harvard.edu/abs/1981NInfo..49...21L}
}

@BOOK{Herschel1847,
       author = {{Herschel}, Sir, John Frederick William},
        title = "{Results of astronomical observations made during the years 1834, 5, 6, 7, 8, at the Cape of Good Hope; being the completion of a telescopic survey of the whole surface of the visible heavens, commenced in 1825}",
         year = 1847,
       adsurl = {https://ui.adsabs.harvard.edu/abs/1847raom.book.....H}
}

@ARTICLE{Crampton1971,
       author = {{Crampton}, D.},
        title = "{Wolf-Rayet stars in H II regions.}",
      journal = {\mnras},
         year = 1971,
        month = jan,
       volume = {153},
        pages = {303-314},
          doi = {10.1093/mnras/153.3.303},
       adsurl = {https://ui.adsabs.harvard.edu/abs/1971MNRAS.153..303C}
}

@ARTICLE{Sokal2016,
       author = {{Sokal}, Kimberly R. and {Johnson}, Kelsey E. and {Indebetouw}, R{\'e}my and {Massey}, Philip},
        title = "{The Prevalence and Impact of Wolf-Rayet Stars in Emerging Massive Star Clusters}",
      journal = {\apj},
         year = 2016,
        month = aug,
       volume = {826},
       number = {2},
          eid = {194},
        pages = {194},
          doi = {10.3847/0004-637X/826/2/194},
archivePrefix = {arXiv},
       eprint = {1605.08044},
 primaryClass = {astro-ph.GA},
       adsurl = {https://ui.adsabs.harvard.edu/abs/2016ApJ...826..194S}
}

@ARTICLE{Johnson1965,
       author = {{Johnson}, Hugh M. and {Hogg}, David E.},
        title = "{NGC 2359, NGC 6888, and Wolf-Rayet Stars.}",
      journal = {\apj},
         year = 1965,
        month = oct,
       volume = {142},
        pages = {1033},
          doi = {10.1086/148373},
       adsurl = {https://ui.adsabs.harvard.edu/abs/1965ApJ...142.1033J}
}

@ARTICLE{Garcia-Segura1996a,
       author = {{Garcia-Segura}, G. and {Langer}, N. and {Mac Low}, M. -M.},
        title = "{The hydrodynamic evolution of circumstellar gas around massive stars. II. The impact of the time sequence O star -> RSG -> WR star.}",
      journal = {\aap},
         year = 1996,
        month = dec,
       volume = {316},
        pages = {133-146},
       adsurl = {https://ui.adsabs.harvard.edu/abs/1996A&A...316..133G}
}

@ARTICLE{Gonzalez-Tora2025,
       author = {{Gonz{\'a}lez-Tor{\`a}}, G. and {Sander}, A.~A.~C. and {Egorova}, E. and {Lefever}, R.~R. and {Ramachandran}, V. and {Egorov}, O.~V. and {Josiek}, J. and {Sch{\"o}sser}, E.~C. and {Bernini-Peron}, M. and {Kreckel}, K. and {Wofford}, A. and {Telford}, O.~G. and {Senchyna}, P. and {Leitherer}, C. and {Liang}, F.-H. and {Blanc}, G.~A. and {Drory}, N. and {Fern{\'a}ndez-Trincado}, J.~G. and {Johnston}, E.~J. and {Mej{\'\i}a-Narv{\'a}ez}, A.~J. and {Sanchez}, S.~F.},
        title = "{SDSS-V LVM: Detectability of Wolf-Rayet stars and their He II ionizing flux in low-metallicity environments: I. The weak-lined, early-type WN3 stars in the SMC}",
      journal = {\aap},
         year = 2025,
        month = nov,
       volume = {703},
          eid = {L11},
        pages = {L11},
          doi = {10.1051/0004-6361/202557041},
archivePrefix = {arXiv},
       eprint = {2509.04569},
 primaryClass = {astro-ph.GA},
       adsurl = {https://ui.adsabs.harvard.edu/abs/2025A&A...703L..11G}
}

@ARTICLE{Dwarkadas2023,
       author = {{Dwarkadas}, Vikram V.},
        title = "{On the Evolution of, and Hot Gas in, Wind-Blown Bubbles around Massive Stars - Wind Bubbles Are Not Energy-Conserving}",
      journal = {Galaxies},
         year = 2023,
        month = jun,
       volume = {11},
       number = {3},
          eid = {78},
        pages = {78},
          doi = {10.3390/galaxies11030078},
archivePrefix = {arXiv},
       eprint = {2306.11192},
 primaryClass = {astro-ph.HE},
       adsurl = {https://ui.adsabs.harvard.edu/abs/2023Galax..11...78D}
}

@ARTICLE{Miller1993,
       author = {{Miller}, Grant J. and {Chu}, You-Hua},
        title = "{A New Survey of Nebulae around Galactic Wolf-Rayet Stars in the Northern Sky}",
      journal = {\apjs},
         year = 1993,
        month = mar,
       volume = {85},
        pages = {137},
          doi = {10.1086/191757},
       adsurl = {https://ui.adsabs.harvard.edu/abs/1993ApJS...85..137M}
}

@ARTICLE{Stock2014,
       author = {{Stock}, D.~J. and {Barlow}, M.~J.},
        title = "{Herschel-PACS measurements of nitrogen enrichment in nebulae around Wolf-Rayet stars}",
      journal = {\mnras},
         year = 2014,
        month = jul,
       volume = {441},
       number = {4},
        pages = {3065-3074},
          doi = {10.1093/mnras/stu724},
archivePrefix = {arXiv},
       eprint = {1404.2597},
 primaryClass = {astro-ph.GA},
       adsurl = {https://ui.adsabs.harvard.edu/abs/2014MNRAS.441.3065S}
}

@ARTICLE{Kehrig2013,
       author = {{Kehrig}, C. and {P{\'e}rez-Montero}, E. and {V{\'\i}lchez}, J.~M. and {Brinchmann}, J. and {Kunth}, D. and {Garc{\'\i}a-Benito}, R. and {Crowther}, P.~A. and {Hern{\'a}ndez-Fern{\'a}ndez}, J. and {Durret}, F. and {Contini}, T. and {Fern{\'a}ndez-Mart{\'\i}n}, A. and {James}, B.~L.},
        title = "{Uncovering multiple Wolf-Rayet star clusters and the ionized ISM in Mrk 178: the closest metal-poor Wolf-Rayet H II galaxy}",
      journal = {\mnras},
         year = 2013,
        month = jul,
       volume = {432},
       number = {4},
        pages = {2731-2745},
          doi = {10.1093/mnras/stt630},
archivePrefix = {arXiv},
       eprint = {1304.5154},
 primaryClass = {astro-ph.CO},
       adsurl = {https://ui.adsabs.harvard.edu/abs/2013MNRAS.432.2731K}
}

@ARTICLE{Chu1981,
       author = {{Chu}, Y. -H.},
        title = "{Galactic ring nebulae associated with Wolf-rayet stars. I. Introduction and classification.}",
      journal = {\apj},
         year = 1981,
        month = oct,
       volume = {249},
        pages = {195-200},
          doi = {10.1086/159275},
       adsurl = {https://ui.adsabs.harvard.edu/abs/1981ApJ...249..195C}
}

@ARTICLE{Sharpless1959,
       author = {{Sharpless}, Stewart},
        title = "{A Catalogue of H II Regions.}",
      journal = {\apjs},
         year = 1959,
        month = dec,
       volume = {4},
        pages = {257},
          doi = {10.1086/190049},
       adsurl = {https://ui.adsabs.harvard.edu/abs/1959ApJS....4..257S}
}

@ARTICLE{Stock2010,
       author = {{Stock}, D.~J. and {Barlow}, M.~J.},
        title = "{A search for ejecta nebulae around Wolf-Rayet stars using the SHS H{\ensuremath{\alpha}} survey}",
      journal = {\mnras},
         year = 2010,
        month = dec,
       volume = {409},
       number = {4},
        pages = {1429-1440},
          doi = {10.1111/j.1365-2966.2010.17124.x},
archivePrefix = {arXiv},
       eprint = {1006.0625},
 primaryClass = {astro-ph.GA},
       adsurl = {https://ui.adsabs.harvard.edu/abs/2010MNRAS.409.1429S}
}

@ARTICLE{Freyer2006,
       author = {{Freyer}, Tim and {Hensler}, Gerhard and {Yorke}, Harold W.},
        title = "{Massive Stars and the Energy Balance of the Interstellar Medium. II. The 35 M$_{solar}$ Star and a Solution to the ``Missing Wind Problem''}",
      journal = {\apj},
         year = 2006,
        month = feb,
       volume = {638},
       number = {1},
        pages = {262-280},
          doi = {10.1086/498734},
archivePrefix = {arXiv},
       eprint = {astro-ph/0512110},
 primaryClass = {astro-ph},
       adsurl = {https://ui.adsabs.harvard.edu/abs/2006ApJ...638..262F}
}

@ARTICLE{Zhekov2014,
       author = {{Zhekov}, Svetozar A.},
        title = "{X-rays from wind-blown bubbles: an XMM-Newton detection of NGC 2359}",
      journal = {\mnras},
         year = 2014,
        month = sep,
       volume = {443},
       number = {1},
        pages = {12-18},
          doi = {10.1093/mnras/stu1138},
archivePrefix = {arXiv},
       eprint = {1406.2463},
 primaryClass = {astro-ph.HE},
       adsurl = {https://ui.adsabs.harvard.edu/abs/2014MNRAS.443...12Z}
}

@ARTICLE{Marston2001,
       author = {{Marston}, A.~P.},
        title = "{First Detections of Molecular Gas Associated with the Wolf-Rayet Ring Nebula NGC 3199}",
      journal = {\apj},
         year = 2001,
        month = dec,
       volume = {563},
       number = {2},
        pages = {875-882},
          doi = {10.1086/323950},
       adsurl = {https://ui.adsabs.harvard.edu/abs/2001ApJ...563..875M}
}

@ARTICLE{Perryman1997,
       author = {{Perryman}, M.~A.~C. and {Lindegren}, L. and {Kovalevsky}, J. and {Hoeg}, E. and {Bastian}, U. and {Bernacca}, P.~L. and {Cr{\'e}z{\'e}}, M. and {Donati}, F. and {Grenon}, M. and {Grewing}, M. and {van Leeuwen}, F. and {van der Marel}, H. and {Mignard}, F. and {Murray}, C.~A. and {Le Poole}, R.~S. and {Schrijver}, H. and {Turon}, C. and {Arenou}, F. and {Froeschl{\'e}}, M. and {Petersen}, C.~S.},
        title = "{The HIPPARCOS Catalogue}",
      journal = {\aap},
         year = 1997,
        month = jul,
       volume = {323},
        pages = {L49-L52},
       adsurl = {https://ui.adsabs.harvard.edu/abs/1997A&A...323L..49P}
}

@ARTICLE{Toala2016,
       author = {{Toal{\'a}}, J.~A. and {Guerrero}, M.~A. and {Chu}, Y. -H. and {Arthur}, S.~J. and {Tafoya}, D. and {Gruendl}, R.~A.},
        title = "{X-ray emission from the Wolf-Rayet bubble NGC 6888 - II. XMM-Newton EPIC observations}",
      journal = {\mnras},
         year = 2016,
        month = mar,
       volume = {456},
       number = {4},
        pages = {4305-4314},
          doi = {10.1093/mnras/stv2819},
archivePrefix = {arXiv},
       eprint = {1512.01000},
 primaryClass = {astro-ph.SR},
       adsurl = {https://ui.adsabs.harvard.edu/abs/2016MNRAS.456.4305T}
}

@ARTICLE{Reyes-Perez2015,
       author = {{Reyes-P{\'e}rez}, J. and {Morisset}, C. and {Pe{\~n}a}, M. and {Mesa-Delgado}, A.},
        title = "{A consistent spectral model of WR 136 and its associated bubble NGC 6888}",
      journal = {\mnras},
         year = 2015,
        month = sep,
       volume = {452},
       number = {2},
        pages = {1764-1778},
          doi = {10.1093/mnras/stv1423},
archivePrefix = {arXiv},
       eprint = {1507.00051},
 primaryClass = {astro-ph.SR},
       adsurl = {https://ui.adsabs.harvard.edu/abs/2015MNRAS.452.1764R}
}

@ARTICLE{Lozinskaya1983,
       author = {{Lozinskaya}, T.~A.},
        title = "{The Ring Nebulae Associated with Wolf-Rayet Stars - Stellar Wind or Ejected Shells}",
      journal = {Soviet Astronomy Letters},
         year = 1983,
        month = apr,
       volume = {9},
        pages = {247-249},
       adsurl = {https://ui.adsabs.harvard.edu/abs/1983SvAL....9..247L}
}

@INPROCEEDINGS{Chu1991,
       author = {{Chu}, Y.~H.},
        title = "{Ring Nebulae around Massive Stars (review)}",
    booktitle = {Wolf-Rayet Stars and Interrelations with Other Massive Stars in Galaxies},
         year = 1991,
       editor = {{van der Hucht}, Karel A. and {Hidayat}, Bambang},
       series = {IAU Symposium},
       volume = {143},
        month = jan,
        pages = {349},
       adsurl = {https://ui.adsabs.harvard.edu/abs/1991IAUS..143..349C}
}

@ARTICLE{Bailer-Jones2021,
       author = {{Bailer-Jones}, C.~A.~L. and {Rybizki}, J. and {Fouesneau}, M. and {Demleitner}, M. and {Andrae}, R.},
        title = "{Estimating Distances from Parallaxes. V. Geometric and Photogeometric Distances to 1.47 Billion Stars in Gaia Early Data Release 3}",
      journal = {\aj},
         year = 2021,
        month = mar,
       volume = {161},
       number = {3},
          eid = {147},
        pages = {147},
          doi = {10.3847/1538-3881/abd806},
archivePrefix = {arXiv},
       eprint = {2012.05220},
 primaryClass = {astro-ph.SR},
       adsurl = {https://ui.adsabs.harvard.edu/abs/2021AJ....161..147B}
}

@ARTICLE{Gaiadr3,
       author = {{Gaia Collaboration} and {Vallenari}, A. and {Brown}, A.~G.~A. and {Prusti}, T. and {de Bruijne}, J.~H.~J. and {Arenou}, F. and {Babusiaux}, C. and {Biermann}, M. and {Creevey}, O.~L. and {Ducourant}, C. and {Evans}, D.~W. and {Eyer}, L. and {Guerra}, R. and {Hutton}, A. and {Jordi}, C. and {Klioner}, S.~A. and {Lammers}, U.~L. and {Lindegren}, L. and {Luri}, X. and {Mignard}, F. and {Panem}, C. and {Pourbaix}, D. and {Randich}, S. and {Sartoretti}, P. and {Soubiran}, C. and {Tanga}, P. and {Walton}, N.~A. and {Bailer-Jones}, C.~A.~L. and {Bastian}, U. and {Drimmel}, R. and {Jansen}, F. and {Katz}, D. and {Lattanzi}, M.~G. and {van Leeuwen}, F. and {Bakker}, J. and {Cacciari}, C. and {Casta{\~n}eda}, J. and {De Angeli}, F. and {Fabricius}, C. and {Fouesneau}, M. and {Fr{\'e}mat}, Y. and {Galluccio}, L. and {Guerrier}, A. and {Heiter}, U. and {Masana}, E. and {Messineo}, R. and {Mowlavi}, N. and {Nicolas}, C. and {Nienartowicz}, K. and {Pailler}, F. and {Panuzzo}, P. and {Riclet}, F. and {Roux}, W. and {Seabroke}, G.~M. and {Sordo}, R. and {Th{\'e}venin}, F. and {Gracia-Abril}, G. and {Portell}, J. and {Teyssier}, D. and {Altmann}, M. and {Andrae}, R. and {Audard}, M. and {Bellas-Velidis}, I. and {Benson}, K. and {Berthier}, J. and {Blomme}, R. and {Burgess}, P.~W. and {Busonero}, D. and {Busso}, G. and {C{\'a}novas}, H. and {Carry}, B. and {Cellino}, A. and {Cheek}, N. and {Clementini}, G. and {Damerdji}, Y. and {Davidson}, M. and {de Teodoro}, P. and {Nu{\~n}ez Campos}, M. and {Delchambre}, L. and {Dell'Oro}, A. and {Esquej}, P. and {Fern{\'a}ndez-Hern{\'a}ndez}, J. and {Fraile}, E. and {Garabato}, D. and {Garc{\'\i}a-Lario}, P. and {Gosset}, E. and {Haigron}, R. and {Halbwachs}, J. -L. and {Hambly}, N.~C. and {Harrison}, D.~L. and {Hern{\'a}ndez}, J. and {Hestroffer}, D. and {Hodgkin}, S.~T. and {Holl}, B. and {Jan{\ss}en}, K. and {Jevardat de Fombelle}, G. and {Jordan}, S. and {Krone-Martins}, A. and {Lanzafame}, A.~C. and {L{\"o}ffler}, W. and {Marchal}, O. and {Marrese}, P.~M. and {Moitinho}, A. and {Muinonen}, K. and {Osborne}, P. and {Pancino}, E. and {Pauwels}, T. and {Recio-Blanco}, A. and {Reyl{\'e}}, C. and {Riello}, M. and {Rimoldini}, L. and {Roegiers}, T. and {Rybizki}, J. and {Sarro}, L.~M. and {Siopis}, C. and {Smith}, M. and {Sozzetti}, A. and {Utrilla}, E. and {van Leeuwen}, M. and {Abbas}, U. and {{\'A}brah{\'a}m}, P. and {Abreu Aramburu}, A. and {Aerts}, C. and {Aguado}, J.~J. and {Ajaj}, M. and {Aldea-Montero}, F. and {Altavilla}, G. and {{\'A}lvarez}, M.~A. and {Alves}, J. and {Anders}, F. and {Anderson}, R.~I. and {Anglada Varela}, E. and {Antoja}, T. and {Baines}, D. and {Baker}, S.~G. and {Balaguer-N{\'u}{\~n}ez}, L. and {Balbinot}, E. and {Balog}, Z. and {Barache}, C. and {Barbato}, D. and {Barros}, M. and {Barstow}, M.~A. and {Bartolom{\'e}}, S. and {Bassilana}, J. -L. and {Bauchet}, N. and {Becciani}, U. and {Bellazzini}, M. and {Berihuete}, A. and {Bernet}, M. and {Bertone}, S. and {Bianchi}, L. and {Binnenfeld}, A. and {Blanco-Cuaresma}, S. and {Blazere}, A. and {Boch}, T. and {Bombrun}, A. and {Bossini}, D. and {Bouquillon}, S. and {Bragaglia}, A. and {Bramante}, L. and {Breedt}, E. and {Bressan}, A. and {Brouillet}, N. and {Brugaletta}, E. and {Bucciarelli}, B. and {Burlacu}, A. and {Butkevich}, A.~G. and {Buzzi}, R. and {Caffau}, E. and {Cancelliere}, R. and {Cantat-Gaudin}, T. and {Carballo}, R. and {Carlucci}, T. and {Carnerero}, M.~I. and {Carrasco}, J.~M. and {Casamiquela}, L. and {Castellani}, M. and {Castro-Ginard}, A. and {Chaoul}, L. and {Charlot}, P. and {Chemin}, L. and {Chiaramida}, V. and {Chiavassa}, A. and {Chornay}, N. and {Comoretto}, G. and {Contursi}, G. and {Cooper}, W.~J. and {Cornez}, T. and {Cowell}, S. and {Crifo}, F. and {Cropper}, M. and {Crosta}, M. and {Crowley}, C. and {Dafonte}, C. and {Dapergolas}, A. and {David}, M. and {David}, P. and {de Laverny}, P. and {De Luise}, F. and {De March}, R.},
        title = "{Gaia Data Release 3. Summary of the content and survey properties}",
      journal = {\aap},
         year = 2023,
        month = jun,
       volume = {674},
          eid = {A1},
        pages = {A1},
          doi = {10.1051/0004-6361/202243940},
archivePrefix = {arXiv},
       eprint = {2208.00211},
 primaryClass = {astro-ph.GA},
       adsurl = {https://ui.adsabs.harvard.edu/abs/2023A&A...674A...1G}
}

@ARTICLE{Moffat1998,
       author = {{Moffat}, A.~F.~J. and {Marchenko}, S.~V. and {Seggewiss}, W. and {van der Hucht}, K.~A. and {Schrijver}, H. and {Stenholm}, B. and {Lundstrom}, I. and {Setia Gunawan}, D.~Y.~A. and {Sutantyo}, W. and {van den Heuvel}, E.~P.~J. and {de Cuyper}, J. -P. and {Gomez}, A.~E.},
        title = "{Wolf-Rayet stars and O-star runaways with HIPPARCOS. I. Kinematics}",
      journal = {\aap},
         year = 1998,
        month = mar,
       volume = {331},
        pages = {949-958},
       adsurl = {https://ui.adsabs.harvard.edu/abs/1998A&A...331..949M}
}

@ARTICLE{Chu2003,
       author = {{Chu}, You-Hua and {Guerrero}, Mart{\'\i}n A. and {Gruendl}, Robert A. and {Garc{\'\i}a-Segura}, Guillermo and {Wendker}, Heinrich J.},
        title = "{Hot Gas in the Circumstellar Bubble S308}",
      journal = {\apj},
         year = 2003,
        month = dec,
       volume = {599},
       number = {2},
        pages = {1189-1195},
          doi = {10.1086/379607},
archivePrefix = {arXiv},
       eprint = {astro-ph/0309192},
 primaryClass = {astro-ph},
       adsurl = {https://ui.adsabs.harvard.edu/abs/2003ApJ...599.1189C}
}

@ARTICLE{Congiu2023,
       author = {{Congiu}, Enrico and {Blanc}, Guillermo A. and {Belfiore}, Francesco and {Santoro}, Francesco and {Scheuermann}, Fabian and {Kreckel}, Kathryn and {Emsellem}, Eric and {Groves}, Brent and {Pan}, Hsi-An and {Bigiel}, Frank and {Dale}, Daniel A. and {Glover}, Simon C.~O. and {Grasha}, Kathryn and {Egorov}, Oleg V. and {Leroy}, Adam and {Schinnerer}, Eva and {Watkins}, Elizabeth J. and {Williams}, Thomas G.},
        title = "{PHANGS-MUSE: Detection and Bayesian classification of  40 000 ionised nebulae in nearby spiral galaxies}",
      journal = {\aap},
         year = 2023,
        month = apr,
       volume = {672},
          eid = {A148},
        pages = {A148},
          doi = {10.1051/0004-6361/202245153},
archivePrefix = {arXiv},
       eprint = {2302.03062},
 primaryClass = {astro-ph.GA},
       adsurl = {https://ui.adsabs.harvard.edu/abs/2023A&A...672A.148C}
}

@ARTICLE{Nicholls2017,
       author = {{Nicholls}, David C. and {Sutherland}, Ralph S. and {Dopita}, Michael A. and {Kewley}, Lisa J. and {Groves}, Brent A.},
        title = "{Abundance scaling in stars, nebulae and galaxies}",
      journal = {\mnras},
         year = 2017,
        month = apr,
       volume = {466},
       number = {4},
        pages = {4403-4422},
          doi = {10.1093/mnras/stw3235},
archivePrefix = {arXiv},
       eprint = {1612.03546},
 primaryClass = {astro-ph.GA},
       adsurl = {https://ui.adsabs.harvard.edu/abs/2017MNRAS.466.4403N}
}

@ARTICLE{Vincenzo2016,
       author = {{Vincenzo}, F. and {Belfiore}, F. and {Maiolino}, R. and {Matteucci}, F. and {Ventura}, P.},
        title = "{Nitrogen and oxygen abundances in the Local Universe}",
      journal = {\mnras},
         year = 2016,
        month = jun,
       volume = {458},
       number = {4},
        pages = {3466-3477},
          doi = {10.1093/mnras/stw532},
archivePrefix = {arXiv},
       eprint = {1603.00460},
 primaryClass = {astro-ph.GA},
       adsurl = {https://ui.adsabs.harvard.edu/abs/2016MNRAS.458.3466V}
}

@ARTICLE{ValeAsari2016,
       author = {{Vale Asari}, N. and {Stasi{\'n}ska}, G. and {Morisset}, C. and {Cid Fernandes}, R.},
        title = "{BOND: Bayesian Oxygen and Nitrogen abundance Determinations in giant H II regions using strong and semistrong lines}",
      journal = {\mnras},
         year = 2016,
        month = aug,
       volume = {460},
       number = {2},
        pages = {1739-1757},
          doi = {10.1093/mnras/stw971},
archivePrefix = {arXiv},
       eprint = {1605.01057},
 primaryClass = {astro-ph.GA},
       adsurl = {https://ui.adsabs.harvard.edu/abs/2016MNRAS.460.1739V}
}

@ARTICLE{Berg2020,
       author = {{Berg}, Danielle A. and {Pogge}, Richard W. and {Skillman}, Evan D. and {Croxall}, Kevin V. and {Moustakas}, John and {Rogers}, Noah S.~J. and {Sun}, Jiayi},
        title = "{CHAOS IV: Gas-phase Abundance Trends from the First Four CHAOS Galaxies}",
      journal = {\apj},
         year = 2020,
        month = apr,
       volume = {893},
       number = {2},
          eid = {96},
        pages = {96},
          doi = {10.3847/1538-4357/ab7eab},
archivePrefix = {arXiv},
       eprint = {2001.05002},
 primaryClass = {astro-ph.GA},
       adsurl = {https://ui.adsabs.harvard.edu/abs/2020ApJ...893...96B}
}

@ARTICLE{Esteban2018,
       author = {{Esteban}, C. and {Garc{\'\i}a-Rojas}, J.},
        title = "{Revisiting the radial abundance gradients of nitrogen and oxygen of the Milky Way}",
      journal = {\mnras},
         year = 2018,
        month = aug,
       volume = {478},
       number = {2},
        pages = {2315-2336},
          doi = {10.1093/mnras/sty1168},
archivePrefix = {arXiv},
       eprint = {1805.00714},
 primaryClass = {astro-ph.GA},
       adsurl = {https://ui.adsabs.harvard.edu/abs/2018MNRAS.478.2315E}
}

@ARTICLE{Mendez-Delgado2023,
       author = {{M{\'e}ndez-Delgado}, J.~E. and {Esteban}, C. and {Garc{\'\i}a-Rojas}, J. and {Arellano-C{\'o}rdova}, K.~Z. and {Kreckel}, K. and {G{\'o}mez-Llanos}, V. and {Egorov}, O.~V. and {Peimbert}, M. and {Orte-Garc{\'\i}a}, M.},
        title = "{Density biases and temperature relations for DESIRED H II regions}",
      journal = {\mnras},
         year = 2023,
        month = aug,
       volume = {523},
       number = {2},
        pages = {2952-2973},
          doi = {10.1093/mnras/stad1569},
archivePrefix = {arXiv},
       eprint = {2305.13136},
 primaryClass = {astro-ph.GA},
       adsurl = {https://ui.adsabs.harvard.edu/abs/2023MNRAS.523.2952M}
}

@ARTICLE{Mathis1992,
       author = {{Mathis}, J.~S. and {Cassinelli}, J.~P. and {van der Hucht}, K.~A. and {Prusti}, T. and {Wesselius}, P.~R. and {Williams}, P.~M.},
        title = "{An Infrared Study of Three Wolf-Rayet Ring Nebulae}",
      journal = {\apj},
         year = 1992,
        month = jan,
       volume = {384},
        pages = {197},
          doi = {10.1086/170863},
       adsurl = {https://ui.adsabs.harvard.edu/abs/1992ApJ...384..197M}
}

@ARTICLE{Dyson1989,
       author = {{Dyson}, J.~E. and {Ghanbari}, J.},
        title = "{The Wolf-Rayet nebula NGC 3199 - an interstellar snow plough ?}",
      journal = {\aap},
         year = 1989,
        month = dec,
       volume = {226},
        pages = {270-277},
       adsurl = {https://ui.adsabs.harvard.edu/abs/1989A&A...226..270D}
}

@ARTICLE{Chu1988,
       author = {{Chu}, You-Hua},
        title = "{Small-Scale Kinematic Structures in Ring Nebulae around Wolf-Rayet Stars}",
      journal = {\pasp},
         year = 1988,
        month = aug,
       volume = {100},
        pages = {986},
          doi = {10.1086/132260},
       adsurl = {https://ui.adsabs.harvard.edu/abs/1988PASP..100..986C}
}

@ARTICLE{Whitehead1988,
       author = {{Whitehead}, M.~J. and {Meaburn}, J. and {Goudis}, C.~D.},
        title = "{The nature of the Wolf-Rayet nebula NGC 3199.}",
      journal = {\aap},
         year = 1988,
        month = may,
       volume = {196},
        pages = {261-265},
       adsurl = {https://ui.adsabs.harvard.edu/abs/1988A&A...196..261W}
}

@ARTICLE{Kwitter1984,
       author = {{Kwitter}, K.~B.},
        title = "{Nitrogen and helium enrichment in four Wolf-Rayet ring nebulae.}",
      journal = {\apj},
         year = 1984,
        month = dec,
       volume = {287},
        pages = {840-844},
          doi = {10.1086/162742},
       adsurl = {https://ui.adsabs.harvard.edu/abs/1984ApJ...287..840K}
}

@ARTICLE{Curti2017,
       author = {{Curti}, M. and {Cresci}, G. and {Mannucci}, F. and {Marconi}, A. and {Maiolino}, R. and {Esposito}, S.},
        title = "{New fully empirical calibrations of strong-line metallicity indicators in star-forming galaxies}",
      journal = {\mnras},
         year = 2017,
        month = feb,
       volume = {465},
       number = {2},
        pages = {1384-1400},
          doi = {10.1093/mnras/stw2766},
archivePrefix = {arXiv},
       eprint = {1610.06939},
 primaryClass = {astro-ph.GA},
       adsurl = {https://ui.adsabs.harvard.edu/abs/2017MNRAS.465.1384C}
}

@ARTICLE{Wilkin1996,
       author = {{Wilkin}, Francis P.},
        title = "{Exact Analytic Solutions for Stellar Wind Bow Shocks}",
      journal = {\apjl},
         year = 1996,
        month = mar,
       volume = {459},
        pages = {L31},
          doi = {10.1086/309939},
       adsurl = {https://ui.adsabs.harvard.edu/abs/1996ApJ...459L..31W}
}

@BOOK{Dyson1997,
       author = {{Dyson}, J.~E. and {Williams}, D.~A.},
        title = "{The physics of the interstellar medium}",
         year = 1997,
         publisher = {CRC Press},
          doi = {10.1201/9780585368115},
       adsurl = {https://ui.adsabs.harvard.edu/abs/1997pism.book.....D}
}

@ARTICLE{Baranov1971,
       author = {{Baranov}, V.~B. and {Krasnobaev}, K.~V. and {Kulikovskii}, A.~G.},
        title = "{A Model of the Interaction of the Solar Wind with the Interstellar Medium}",
      journal = {Soviet Physics Doklady},
         year = 1971,
        month = mar,
       volume = {15},
        pages = {791},
       adsurl = {https://ui.adsabs.harvard.edu/abs/1971SPhD...15..791B}
}

@ARTICLE{RickardsVaught2024,
       author = {{Rickards Vaught}, Ryan J. and {Sandstrom}, Karin M. and {Belfiore}, Francesco and {Kreckel}, Kathryn and {M{\'e}ndez-Delgado}, J. Eduardo and {Emsellem}, Eric and {Groves}, Brent and {Blanc}, Guillermo A. and {Dale}, Daniel A. and {Egorov}, Oleg V. and {Glover}, Simon C.~O. and {Grasha}, Kathryn and {Klessen}, Ralf S. and {Neumann}, Justus and {Williams}, Thomas G.},
        title = "{Investigating the Drivers of Electron Temperature Variations in H II Regions with Keck-KCWI and VLT-MUSE}",
      journal = {\apj},
         year = 2024,
        month = may,
       volume = {966},
       number = {1},
          eid = {130},
        pages = {130},
          doi = {10.3847/1538-4357/ad303c},
archivePrefix = {arXiv},
       eprint = {2309.17440},
 primaryClass = {astro-ph.GA},
       adsurl = {https://ui.adsabs.harvard.edu/abs/2024ApJ...966..130R}
}

@ARTICLE{Mendoza2023,
       author = {{Mendoza}, Claudio and {M{\'e}ndez-Delgado}, Jos{\'e} E. and {Bautista}, Manuel and {Garc{\'\i}a-Rojas}, Jorge and {Morisset}, Christophe},
        title = "{Atomic Data Assessment with PyNeb: Radiative and Electron Impact Excitation Rates for [Fe II] and [Fe III]}",
      journal = {Atoms},
         year = 2023,
        month = apr,
       volume = {11},
       number = {4},
          eid = {63},
        pages = {63},
          doi = {10.3390/atoms11040063},
archivePrefix = {arXiv},
       eprint = {2304.01298},
 primaryClass = {astro-ph.GA},
       adsurl = {https://ui.adsabs.harvard.edu/abs/2023Atoms..11...63M}
}

@ARTICLE{Chu1982a,
       author = {{Chu}, Y.~H. and {Gull}, T.~R. and {Treffers}, R.~R. and {Kwitter}, K.~B. and {Troland}, T.~H.},
        title = "{Galactic ring nebulae associated with Wolf-rayet stars. IV. The ring nebula S 308 and its interstellar environment.}",
      journal = {\apj},
         year = 1982,
        month = mar,
       volume = {254},
        pages = {562-568},
          doi = {10.1086/159766},
       adsurl = {https://ui.adsabs.harvard.edu/abs/1982ApJ...254..562C}
}

@ARTICLE{Esteban2016,
       author = {{Esteban}, C. and {Mesa-Delgado}, A. and {Morisset}, C. and {Garc{\'\i}a-Rojas}, J.},
        title = "{The chemical composition of Galactic ring nebulae around massive stars}",
      journal = {\mnras},
         year = 2016,
        month = aug,
       volume = {460},
       number = {4},
        pages = {4038-4062},
          doi = {10.1093/mnras/stw1243},
archivePrefix = {arXiv},
       eprint = {1605.07800},
 primaryClass = {astro-ph.SR},
       adsurl = {https://ui.adsabs.harvard.edu/abs/2016MNRAS.460.4038E}
}

@ARTICLE{Drory2024,
       author = {{Drory}, Niv and {Blanc}, Guillermo A. and {Kreckel}, Kathryn and {S{\'a}nchez}, Sebasti{\'a}n F. and {Mej{\'\i}a-Narv{\'a}ez}, Alfredo and {Johnston}, Evelyn J. and {Jones}, Amy M. and {Pellegrini}, Eric W. and {Konidaris}, Nicholas P. and {Herbst}, Tom and {S{\'a}nchez-Gallego}, Jos{\'e} and {Kollmeier}, Juna A. and {de Almeida}, Florence and {Barrera-Ballesteros}, Jorge K. and {Bizyaev}, Dmitry and {Brownstein}, Joel R. and {i Saguer}, Mar Canal and {Cherinka}, Brian and {Cioni}, Maria-Rosa L. and {Congiu}, Enrico and {Cosens}, Maren and {Dias}, Bruno and {Donor}, John and {Egorov}, Oleg and {Egorova}, Evgeniia and {Froning}, Cynthia S. and {Garc{\'\i}a}, Pablo and {Glover}, Simon C.~O. and {Greve}, Hannah and {H{\"a}berle}, Maximilian and {Hoy}, Kevin and {Ibarra}, Hector and {Li}, Jing and {Klessen}, Ralf S. and {Krishnarao}, Dhanesh and {Kumari}, Nimisha and {Long}, Knox S. and {M{\'e}ndez-Delgado}, Jos{\'e} Eduardo and {Popa}, Silvia Anastasia and {Ramirez}, Solange and {Rix}, Hans-Walter and {S{\'a}nchez}, Aurora Mata and {Sankrit}, Ravi and {Sattler}, Natascha and {Sayres}, Conor and {Singh}, Amrita and {Stringfellow}, Guy and {Wachter}, Stefanie and {Watkins}, Elizabeth Jayne and {Wong}, Tony and {Wofford}, Aida},
        title = "{The SDSS-V Local Volume Mapper (LVM): Scientific Motivation and Project Overview}",
      journal = {\aj},
         year = 2024,
        month = nov,
       volume = {168},
       number = {5},
          eid = {198},
        pages = {198},
          doi = {10.3847/1538-3881/ad6de9},
archivePrefix = {arXiv},
       eprint = {2405.01637},
 primaryClass = {astro-ph.GA},
       adsurl = {https://ui.adsabs.harvard.edu/abs/2024AJ....168..198D}
}

@ARTICLE{Kreckel2024,
       author = {{Kreckel}, K. and {Egorov}, O.~V. and {Egorova}, E. and {Blanc}, G.~A. and {Drory}, N. and {Kounkel}, M. and {M{\'e}ndez-Delgado}, J.~E. and {Rom{\'a}n-Z{\'u}{\~n}iga}, C.~G. and {S{\'a}nchez}, S.~F. and {Stringfellow}, G.~S. and {Stutz}, A.~M. and {Zari}, E. and {Barrera-Ballesteros}, J.~K. and {Bizyaev}, D. and {Brownstein}, J.~R. and {Congiu}, E. and {Fern{\'a}ndez-Trincado}, J.~G. and {Garc{\'\i}a}, P. and {Hillenbrand}, L.~A. and {Ibarra-Medel}, H.~J. and {Jin}, Y. and {Johnston}, E.~J. and {Jones}, A.~M. and {Kim}, J. Serena and {Kollmeier}, J.~A. and {Kong}, S. and {Krishnarao}, D. and {Kumari}, N. and {Li}, J. and {Long}, K.~S. and {Mata-S{\'a}nchez}, A. and {Mej{\'\i}a-Narv{\'a}ez}, A. and {Popa}, S.~A. and {Rix}, H. -W. and {Sattler}, N. and {Serna}, J. and {Singh}, A. and {S{\'a}nchez-Gallego}, J.~R. and {Wofford}, A. and {Wong}, T.},
        title = "{SDSS-V Local Volume Mapper (LVM): A glimpse into Orion}",
      journal = {\aap},
         year = 2024,
        month = sep,
       volume = {689},
          eid = {A352},
        pages = {A352},
          doi = {10.1051/0004-6361/202449943},
archivePrefix = {arXiv},
       eprint = {2405.14943},
 primaryClass = {astro-ph.GA},
       adsurl = {https://ui.adsabs.harvard.edu/abs/2024A&A...689A.352K}
}

@INPROCEEDINGS{Konidaris2024,
       author = {{Konidaris}, Nicholas P. and {Herbst}, Thomas and {Froning}, Cynthia and {Wachter}, Stefanie and {Ram{\'\i}rez}, Solange and {Kollmeier}, Juna and {Rix}, Hans-Walter and {Drory}, Niv and {Blanc}, Guillermo and {S{\'a}nchez-Gallego}, Jose and {Godoy Alfaro}, Carlos and {Ahn}, Hojae and {Aslan}, Leon and {Besser}, Felipe and {Bilgi}, Pavan and {Bizenberger}, Peter and {Bizyaev}, Dmitry and {Brady}, Julia and {Brown}, Rebecca and {Briegel}, Florian and {Flores Cabrales}, Mauricio and {Case}, Scott and {Donor}, John and {Feger}, Tobias and {Gaessler}, Wolfgang and {H{\"a}berle}, Maximilian and {Houston}, Ellen and {Hull}, Charlie and {Jones}, Amy and {Kim}, Changgon and {Kowal}, Vince and {Kripak}, Yevgen and {Kreckel}, Kathryn and {Kuhlberg}, Markus and {Lanz}, Alicia and {Lesser}, Michael and {Mathar}, Richard and {Mohr}, Lars and {Morales}, Francisco and {Pak}, Soojong and {Palunas}, Povilas and {Pogge}, Richard and {Ritz}, Christopher and {Robertson}, David and {Rodriguez}, Marcelo and {Rohloff}, Ralf-Rainer and {Uomoto}, Alan and {Yeong}, Ming and {Zapata}, Abner and {Zhelem}, Ross},
        title = "{The SDSS-V Local Volume Mapper Instrument}",
    booktitle = {Ground-based and Airborne Instrumentation for Astronomy X},
         year = 2024,
       editor = {{Bryant}, Julia J. and {Motohara}, Kentaro and {Vernet}, Jo{\"e}l. R.~D.},
       series = {Society of Photo-Optical Instrumentation Engineers (SPIE) Conference Series},
       volume = {13096},
        month = jul,
          eid = {130961Z},
        pages = {130961Z},
          doi = {10.1117/12.3019892},
       adsurl = {https://ui.adsabs.harvard.edu/abs/2024SPIE13096E..1ZK}
}

@ARTICLE{Miralles-Caballero2016,
       author = {{Miralles-Caballero}, D. and {D{\'\i}az}, A.~I. and {L{\'o}pez-S{\'a}nchez}, {\'A}. R. and {Rosales-Ortega}, F.~F. and {Monreal-Ibero}, A. and {P{\'e}rez-Montero}, E. and {Kehrig}, C. and {Garc{\'\i}a-Benito}, R. and {S{\'a}nchez}, S.~F. and {Walcher}, C.~J. and {Galbany}, L. and {Iglesias-P{\'a}ramo}, J. and {V{\'\i}lchez}, J.~M. and {Gonz{\'a}lez Delgado}, R.~M. and {van de Ven}, G. and {Barrera-Ballesteros}, J. and {Lyubenova}, M. and {Meidt}, S. and {Falcon-Barroso}, J. and {Mast}, D. and {Mendoza}, M.~A. and {CALIFA Collaboration}},
        title = "{First survey of Wolf-Rayet star populations over the full extension of nearby galaxies observed with CALIFA}",
      journal = {\aap},
         year = 2016,
        month = aug,
       volume = {592},
          eid = {A105},
        pages = {A105},
          doi = {10.1051/0004-6361/201527179},
archivePrefix = {arXiv},
       eprint = {1605.03991},
 primaryClass = {astro-ph.GA},
       adsurl = {https://ui.adsabs.harvard.edu/abs/2016A&A...592A.105M}
}

@ARTICLE{Liang2020,
       author = {{Liang}, Fu-Heng and {Li}, Cheng and {Li}, Niu and {Yan}, Renbin and {Mo}, Houjun and {Zhang}, Wei and {Machuca}, Camilo and {Roman-Lopes}, Alexandre},
        title = "{Wolf-Rayet Galaxies in SDSS-IV MaNGA. I. Catalog Construction and Sample Properties}",
      journal = {\apj},
         year = 2020,
        month = jun,
       volume = {896},
       number = {2},
          eid = {121},
        pages = {121},
          doi = {10.3847/1538-4357/ab9596},
archivePrefix = {arXiv},
       eprint = {2001.00431},
 primaryClass = {astro-ph.GA},
       adsurl = {https://ui.adsabs.harvard.edu/abs/2020ApJ...896..121L}
}

@ARTICLE{Hamann2006,
       author = {{Hamann}, W. -R. and {Gr{\"a}fener}, G. and {Liermann}, A.},
        title = "{The Galactic WN stars. Spectral analyses with line-blanketed model atmospheres versus stellar evolution models with and without rotation}",
      journal = {\aap},
         year = 2006,
        month = oct,
       volume = {457},
       number = {3},
        pages = {1015-1031},
          doi = {10.1051/0004-6361:20065052},
archivePrefix = {arXiv},
       eprint = {astro-ph/0608078},
 primaryClass = {astro-ph},
       adsurl = {https://ui.adsabs.harvard.edu/abs/2006A&A...457.1015H}
}

@ARTICLE{Crowther2007,
       author = {{Crowther}, Paul A.},
        title = "{Physical Properties of Wolf-Rayet Stars}",
      journal = {\araa},
         year = 2007,
        month = sep,
       volume = {45},
       number = {1},
        pages = {177-219},
          doi = {10.1146/annurev.astro.45.051806.110615},
archivePrefix = {arXiv},
       eprint = {astro-ph/0610356},
 primaryClass = {astro-ph},
       adsurl = {https://ui.adsabs.harvard.edu/abs/2007ARA&A..45..177C}
}

@ARTICLE{Maeder1992,
       author = {{Maeder}, Andre},
        title = "{Stellar yields as a function of initial metallicity and mass limit for black hole formation}",
      journal = {\aap},
         year = 1992,
        month = oct,
       volume = {264},
       number = {1},
        pages = {105-120},
       adsurl = {https://ui.adsabs.harvard.edu/abs/1992A&A...264..105M}
}

@ARTICLE{Dray2003,
       author = {{Dray}, Lynnette M. and {Tout}, Christopher A. and {Karakas}, Amanda I. and {Lattanzio}, John C.},
        title = "{Chemical enrichment by Wolf-Rayet and asymptotic giant branch stars}",
      journal = {\mnras},
         year = 2003,
        month = feb,
       volume = {338},
       number = {4},
        pages = {973-989},
          doi = {10.1046/j.1365-8711.2003.06142.x},
       adsurl = {https://ui.adsabs.harvard.edu/abs/2003MNRAS.338..973D}
}

@ARTICLE{Yarovova2023,
       author = {{Yarovova}, Anastasiya D. and {Egorov}, Oleg V. and {Moiseev}, Alexei V. and {Maryeva}, Olga V.},
        title = "{Unveiling the nitrogen-rich massive star in the metal-poor galaxy NGC 4068}",
      journal = {\mnras},
         year = 2023,
        month = jan,
       volume = {518},
       number = {2},
        pages = {2256-2272},
          doi = {10.1093/mnras/stac2949},
archivePrefix = {arXiv},
       eprint = {2209.12522},
 primaryClass = {astro-ph.GA},
       adsurl = {https://ui.adsabs.harvard.edu/abs/2023MNRAS.518.2256Y}
}

@ARTICLE{James2009,
       author = {{James}, B.~L. and {Tsamis}, Y.~G. and {Barlow}, M.~J. and {Westmoquette}, M.~S. and {Walsh}, J.~R. and {Cuisinier}, F. and {Exter}, K.~M.},
        title = "{A VLT VIMOS study of the anomalous BCD Mrk996: mapping the ionized gas kinematics and abundances}",
      journal = {\mnras},
         year = 2009,
        month = sep,
       volume = {398},
       number = {1},
        pages = {2-22},
          doi = {10.1111/j.1365-2966.2009.15172.x},
archivePrefix = {arXiv},
       eprint = {0903.2280},
 primaryClass = {astro-ph.GA},
       adsurl = {https://ui.adsabs.harvard.edu/abs/2009MNRAS.398....2J}
}

@ARTICLE{Brinchmann2008,
       author = {{Brinchmann}, J. and {Kunth}, D. and {Durret}, F.},
        title = "{Galaxies with Wolf-Rayet signatures in the low-redshift Universe. A survey using the Sloan Digital Sky Survey}",
      journal = {\aap},
         year = 2008,
        month = jul,
       volume = {485},
       number = {3},
        pages = {657-677},
          doi = {10.1051/0004-6361:200809783},
archivePrefix = {arXiv},
       eprint = {0805.1073},
 primaryClass = {astro-ph},
       adsurl = {https://ui.adsabs.harvard.edu/abs/2008A&A...485..657B}
}

@ARTICLE{Esteban1992,
       author = {{Esteban}, C. and {Vilchez}, J.~M. and {Smith}, L.~J. and {Clegg}, R.~E.~S.},
        title = "{Spatially resolved spectroscopy of WR ring nebulae. III. Newresults and chemical properties of the sample.}",
      journal = {\aap},
         year = 1992,
        month = jun,
       volume = {259},
        pages = {629-648},
       adsurl = {https://ui.adsabs.harvard.edu/abs/1992A&A...259..629E}
}

@INPROCEEDINGS{Vilchez1991,
       author = {{Vilchez}, J.~M. and {Esteban}, C.},
        title = "{Abundances in WR Nebulae}",
    booktitle = {Wolf-Rayet Stars and Interrelations with Other Massive Stars in Galaxies},
         year = 1991,
       editor = {{van der Hucht}, Karel A. and {Hidayat}, Bambang},
       volume = {143},
        month = jan,
        pages = {379},
       adsurl = {https://ui.adsabs.harvard.edu/abs/1991IAUS..143..379V}
}

@ARTICLE{Walsh1989,
       author = {{Walsh}, J.~R. and {Roy}, Jean-Rene},
        title = "{Optical spectroscopic and abundance mapping of the amorphous galaxy NGC 5253.}",
      journal = {\mnras},
         year = 1989,
        month = jul,
       volume = {239},
        pages = {297-324},
          doi = {10.1093/mnras/239.2.297},
       adsurl = {https://ui.adsabs.harvard.edu/abs/1989MNRAS.239..297W}
}

@ARTICLE{Lopez-Sanchez2011,
       author = {{L{\'o}pez-S{\'a}nchez}, {\'A}. R. and {Mesa-Delgado}, A. and {L{\'o}pez-Mart{\'\i}n}, L. and {Esteban}, C.},
        title = "{The ionized gas at the centre of IC 10: a possible localized chemical pollution by Wolf-Rayet stars}",
      journal = {\mnras},
         year = 2011,
        month = mar,
       volume = {411},
       number = {3},
        pages = {2076-2092},
          doi = {10.1111/j.1365-2966.2010.17847.x},
archivePrefix = {arXiv},
       eprint = {1010.1806},
 primaryClass = {astro-ph.CO},
       adsurl = {https://ui.adsabs.harvard.edu/abs/2011MNRAS.411.2076L}
}

@ARTICLE{Perez-Montero2013,
       author = {{P{\'e}rez-Montero}, Enrique and {Kehrig}, Carolina and {Brinchmann}, Jarle and {V{\'\i}lchez}, Jos{\'e} M. and {Kunth}, Daniel and {Durret}, Florence},
        title = "{Are Wolf-Rayet Stars Able to Pollute the Interstellar Medium of Galaxies? Results from Integral Field Spectroscopy}",
      journal = {Advances in Astronomy},
         year = 2013,
        month = jan,
       volume = {2013},
          eid = {837392},
        pages = {837392},
          doi = {10.1155/2013/837392},
archivePrefix = {arXiv},
       eprint = {1309.4339},
 primaryClass = {astro-ph.CO},
       adsurl = {https://ui.adsabs.harvard.edu/abs/2013AdAst2013E..18P}
}

@ARTICLE{Chu1982b,
       author = {{Chu}, Y. -H.},
        title = "{Galactic ring nebulae associated with Wolf-rayet stars. VI. NGC 3199,anon (MR 26), RCW 58, and RCW 104.}",
      journal = {\apj},
         year = 1982,
        month = mar,
       volume = {254},
        pages = {578-586},
          doi = {10.1086/159768},
       adsurl = {https://ui.adsabs.harvard.edu/abs/1982ApJ...254..578C}
}

@ARTICLE{Deharveng1974,
       author = {{Deharveng}, L. and {Maucherat}, M.},
        title = "{Observations of the shell nebula NGC 3199.}",
      journal = {\aap},
         year = 1974,
        month = sep,
       volume = {34},
        pages = {465-469},
       adsurl = {https://ui.adsabs.harvard.edu/abs/1974A&A....34..465D}
}

@ARTICLE{Smirnov-Pinchukov2021,
       author = {{Smirnov-Pinchukov}, G.~V. and {Egorov}, O.~V.},
        title = "{Measurements of the Expansion Velocities of Ionized-Gas Superbubbles in Nearby Galaxies Based on Integral Field Spectroscopy Data}",
      journal = {Astrophysical Bulletin},
         year = 2021,
        month = oct,
       volume = {76},
       number = {4},
        pages = {367-380},
          doi = {10.1134/S1990341321040131},
archivePrefix = {arXiv},
       eprint = {2111.07951},
 primaryClass = {astro-ph.GA},
       adsurl = {https://ui.adsabs.harvard.edu/abs/2021AstBu..76..367S}
}

@ARTICLE{Cappellari2004,
       author = {{Cappellari}, Michele and {Emsellem}, Eric},
        title = "{Parametric Recovery of Line-of-Sight Velocity Distributions from Absorption-Line Spectra of Galaxies via Penalized Likelihood}",
      journal = {\pasp},
         year = 2004,
        month = feb,
       volume = {116},
       number = {816},
        pages = {138-147},
          doi = {10.1086/381875},
archivePrefix = {arXiv},
       eprint = {astro-ph/0312201},
 primaryClass = {astro-ph},
       adsurl = {https://ui.adsabs.harvard.edu/abs/2004PASP..116..138C}
}

@ARTICLE{pyneb,
       author = {{Luridiana}, V. and {Morisset}, C. and {Shaw}, R.~A.},
        title = "{PyNeb: a new tool for analyzing emission lines. I. Code description and validation of results}",
      journal = {\aap},
         year = 2015,
        month = jan,
       volume = {573},
          eid = {A42},
        pages = {A42},
          doi = {10.1051/0004-6361/201323152},
archivePrefix = {arXiv},
       eprint = {1410.6662},
 primaryClass = {astro-ph.IM},
       adsurl = {https://ui.adsabs.harvard.edu/abs/2015A&A...573A..42L}
}

@ARTICLE{Izotov2006,
	author = {{Izotov}, Y.~I. and {Stasi{\'n}ska}, G. and {Meynet}, G. and {Guseva}, N.~G. and {Thuan}, T.~X.},
	title = "{The chemical composition of metal-poor emission-line galaxies in the Data Release 3 of the Sloan Digital Sky Survey}",
	journal = {\aap},
	year = 2006,
	month = mar,
	volume = {448},
	number = {3},
	pages = {955-970},
	doi = {10.1051/0004-6361:20053763},
	archivePrefix = {arXiv},
	eprint = {astro-ph/0511644},
	primaryClass = {astro-ph},
	adsurl = {https://ui.adsabs.harvard.edu/abs/2006A&A...448..955I}
}

@article{Allen2008,
	author = {Allen, Mark G and Groves, Brent A and Dopita, Michael A and Sutherland, Ralph S and Kewley, Lisa J},
	title = {{The MAPPINGS III Library of Fast Radiative Shock Models}},
	journal = {\apjs},
	year = {2008},
	volume = {178},
	number = {1},
	pages = {20--55}
}

@ARTICLE{BPT,
	author = {{Baldwin}, J.~A. and {Phillips}, M.~M. and {Terlevich}, R.},
	title = "{Classification parameters for the emission-line spectra of extragalactic objects}",
	journal = {\pasp},
	year = 1981,
	month = feb,
	volume = 93,
	pages = {5-19},
	doi = {10.1086/130766},
	adsurl = {http://adsabs.harvard.edu/abs/1981PASP...93....5B}
}

@ARTICLE{Kauffmann2003,
	author = {{Kauffmann}, G. and {Heckman}, T.~M. and {Tremonti}, C. and 
	{Brinchmann}, J. and {Charlot}, S. and {White}, S.~D.~M. and 
	{Ridgway}, S.~E. and {Brinkmann}, J. and {Fukugita}, M. and 
	{Hall}, P.~B. and {Ivezi{\'c}}, {\v Z}. and {Richards}, G.~T. and 
	{Schneider}, D.~P.},
	title = "{The host galaxies of active galactic nuclei}",
	journal = {\mnras},
	eprint = {astro-ph/0304239},
	year = 2003,
	month = dec,
	volume = 346,
	pages = {1055-1077},
	doi = {10.1111/j.1365-2966.2003.07154.x},
	adsurl = {http://adsabs.harvard.edu/abs/2003MNRAS.346.1055K}
}

@ARTICLE{Kewley2001,
	author = {{Kewley}, L.~J. and {Dopita}, M.~A. and {Sutherland}, R.~S. and 
	{Heisler}, C.~A. and {Trevena}, J.},
	title = "{Theoretical Modeling of Starburst Galaxies}",
	journal = {\apj},
	eprint = {astro-ph/0106324},
	year = 2001,
	month = jul,
	volume = 556,
	pages = {121-140},
	doi = {10.1086/321545},
	adsurl = {http://adsabs.harvard.edu/abs/2001ApJ...556..121K}
}

@ARTICLE{Cardelli1989,
	author = {{Cardelli}, J.~A. and {Clayton}, G.~C. and {Mathis}, J.~S.},
	title = "{The relationship between infrared, optical, and ultraviolet extinction}",
	journal = {\apj},
	year = 1989,
	month = oct,
	volume = 345,
	pages = {245-256},
	doi = {10.1086/167900},
	adsurl = {http://adsabs.harvard.edu/abs/1989ApJ...345..245C}
}

@ARTICLE{Veilleux1987,
	author = {{Veilleux}, Sylvain and {Osterbrock}, Donald E.},
	title = "{Spectral Classification of Emission-Line Galaxies}",
	journal = {\apjs},
	year = 1987,
	month = feb,
	volume = {63},
	pages = {295},
	doi = {10.1086/191166},
	adsurl = {https://ui.adsabs.harvard.edu/abs/1987ApJS...63..295V}
}

@ARTICLE{Alarie2019,
	author = {{Alarie}, A. and {Morisset}, C.},
	title = "{Extensive Online Shock Model Database}",
	journal = {\rmxaa},
	year = 2019,
	month = oct,
	volume = {55},
	pages = {377-394},
	doi = {10.22201/ia.01851101p.2019.55.02.21},
	archivePrefix = {arXiv},
	eprint = {1908.08579},
	primaryClass = {astro-ph.GA},
	adsurl = {https://ui.adsabs.harvard.edu/abs/2019RMxAA..55..377A}
}

@BOOK{Osterbrock2006,
	author = {{Osterbrock}, D.~E. and {Ferland}, G.~J.},
	title = "{Astrophysics of gaseous nebulae and active galactic nuclei}",
	booktitle = {Astrophysics of gaseous nebulae and active galactic nuclei, 2nd.~ed.~by D.E.~Osterbrock and G.J.~Ferland.~Sausalito, CA: University Science Books, 2006},
	year = 2006,
	publisher = {University Science Books},
	location = {Mill Valley, CA},
	edition = {2nd},
	adsurl = {http://adsabs.harvard.edu/abs/2006agna.book.....O}
}

@article{Weaver1977,
	author = {Weaver, R and McCray, Richard and Castor, J and Shapiro, P and Moore, R},
	title = {{Interstellar bubbles. II - Structure and evolution}},
	journal = {\apj},
	year = {1977},
	volume = {218},
	pages = {377--395},
	month = dec,
}

@ARTICLE{Schinnerer2024,
       author = {{Schinnerer}, E. and {Leroy}, A.~K.},
        title = "{Molecular Gas and the Star-Formation Process on Cloud Scales in Nearby Galaxies}",
      journal = {\araa},
         year = 2024,
        month = sep,
       volume = {62},
       number = {1},
        pages = {369-436},
          doi = {10.1146/annurev-astro-071221-052651},
archivePrefix = {arXiv},
       eprint = {2403.19843},
 primaryClass = {astro-ph.GA},
       adsurl = {https://ui.adsabs.harvard.edu/abs/2024ARA&A..62..369S}
}

@ARTICLE{Stock2011,
       author = {{Stock}, D.~J. and {Barlow}, M.~J. and {Wesson}, R.},
        title = "{The spectroscopic properties of the nebulae around seven Galactic and LMC Wolf-Rayet stars}",
      journal = {\mnras},
         year = 2011,
        month = dec,
       volume = {418},
       number = {4},
        pages = {2532-2547},
          doi = {10.1111/j.1365-2966.2011.19643.x},
archivePrefix = {arXiv},
       eprint = {1108.3800},
 primaryClass = {astro-ph.GA},
       adsurl = {https://ui.adsabs.harvard.edu/abs/2011MNRAS.418.2532S}
}

@ARTICLE{Wrigge2005,
       author = {{Wrigge}, Matthias and {Chu}, You-Hua and {Magnier}, Eugene A. and {Wendker}, Heinrich J.},
        title = "{X-Ray Emission from Wind-blown Bubbles. III. ASCA SIS Observations of NGC 6888}",
      journal = {\apj},
         year = 2005,
        month = nov,
       volume = {633},
       number = {1},
        pages = {248-256},
          doi = {10.1086/444530},
archivePrefix = {arXiv},
       eprint = {astro-ph/0507391},
 primaryClass = {astro-ph},
       adsurl = {https://ui.adsabs.harvard.edu/abs/2005ApJ...633..248W}
}

@ARTICLE{Herbst2024,
       author = {{Herbst}, T.~M. and {Bizenberger}, Peter and {Blanc}, Guillermo A. and {Briegel}, Florian and {Drory}, Niv and {Froning}, Cynthia S. and {Gaessler}, Wolfgang and {H{\"a}berle}, Maximilian and {Konidaris}, Nicholas P. and {Kuhlberg}, Markus and {Lanz}, Alicia and {Mathar}, Richard and {Mohr}, Lars and {Ramirez}, Solange and {Ritz}, Christopher and {Rohloff}, Ralf-Rainer and {S{\'a}nchez-Gallego}, Jos{\'e} and {Wachter}, Stefanie and {Ahn}, Hojae and {Besser}, Felipe and {Case}, Scott and {Feger}, Tobias and {Hebert}, Anthony and {Kollmeier}, Juna A. and {Pak}, Soojong and {Rix}, Hans-Walter and {Robertson}, David and {St{\k{e}}pie{\'n}}, Paula and {Zhelem}, Ross},
        title = "{The SDSS-V Local Volume Mapper Telescope System}",
      journal = {\aj},
         year = 2024,
        month = dec,
       volume = {168},
       number = {6},
          eid = {267},
        pages = {267},
          doi = {10.3847/1538-3881/ad7948},
       adsurl = {https://ui.adsabs.harvard.edu/abs/2024AJ....168..267H}
}

@ARTICLE{Kreckel2026,
       author = {{Kreckel}, K. and {Egorov}, O.~V. and {Drory}, N. and {Blanc}, G.~A. and {M{\'e}ndez-Delgado}, J.~E. and {Kabanovic}, S. and {Bizyaev}, D. and {Brownstein}, J.~R. and {Egorova}, E. and {Fern{\'a}ndez-Trincado}, J.~G. and {Garc{\'\i}a}, P. and {Gelfand}, J.~D. and {Johnston}, E.~J. and {Katkov}, I. and {Kollmeier}, J. and {Liang}, F.-H. and {Long}, K.~S. and {Lugo-Aranda}, A.~Z. and {Mej{\'\i}a-Narv{\'a}ez}, A.~J. and {Rix}, H.-W. and {Roman-Lopes}, A. and {Rom{\'a}n-Z{\'u}{\~n}iga}, C.~G. and {Sattler}, N. and {Sanchez}, S.~F. and {Zari}, E. and {Zerme{\~n}o}, R. de J.},
        title = "{SDSS-V LVM: Verifying what, and where, the ``Galactic center lobe'' is}",
      journal = {\aap},
         year = 2026,
        month = jun,
       volume = {710},
          eid = {A205},
        pages = {A205},
          doi = {10.1051/0004-6361/202659505},
archivePrefix = {arXiv},
       eprint = {2604.16601},
 primaryClass = {astro-ph.GA},
       adsurl = {https://ui.adsabs.harvard.edu/abs/2026A&A...710A.205K}
}

@ARTICLE{Mendez-Delgado2026,
       author = {{M{\'e}ndez-Delgado}, J. Eduardo and {Morisset}, Christophe and {Henney}, William J. and {Drory}, Niv and {Egorov}, Oleg V. and {S{\'a}nchez}, Sebasti{\'a}n F. and {Kollmeier}, Juna A. and {Kreckel}, Kathryn and {Blanc}, Guillermo and {Stasi{\'n}ska}, Gra{\.z}yna and {Johnston}, Evelyn J. and {Ibarra-Medel}, H{\'e}ctor J. and {Mej{\'\i}a-Narv{\'a}ez}, Alfredo J. and {Esteban}, C{\'e}sar and {Garc{\'\i}a-Rojas}, Jorge and {Singh}, Amrita and {Katkov}, Ivan Yu. and {Skillman}, Evan D. and {Orozco-Duarte}, Rogelio and {Zinchenko}, Igor A. and {Lugo-Aranda}, Alejandra Z. and {Wofford}, Aida and {Glover}, Simon C.~O. and {Egorova}, Evgeniya and {Zerme{\~n}o}, Rodolfo de J. and {Casta{\~n}eda-Carlos}, Lesly C. and {Liang}, Fu-Heng and {Sattler}, Natascha and {Cruz-Gonz{\'a}lez}, Irene and {Brownstein}, Joel R. and {Hilder}, Thomas and {Schneider}, Donald P.},
        title = "{There is no single density: star-forming regions and galaxies hold more dense ionized gas than long assumed}",
      journal = {arXiv e-prints},
         year = 2026,
        month = jul,
          eid = {arXiv:2607.07973},
        pages = {arXiv:2607.07973},
          doi = {10.48550/arXiv.2607.07973},
archivePrefix = {arXiv},
       eprint = {2607.07973},
 primaryClass = {astro-ph.GA},
       adsurl = {https://ui.adsabs.harvard.edu/abs/2026arXiv260707973M}
}

@ARTICLE{Berg2019,
       author = {{Berg}, Danielle A. and {Erb}, Dawn K. and {Henry}, Richard B.~C. and {Skillman}, Evan D. and {McQuinn}, Kristen B.~W.},
        title = "{The Chemical Evolution of Carbon, Nitrogen, and Oxygen in Metal-poor Dwarf Galaxies}",
      journal = {\apj},
         year = 2019,
        month = mar,
       volume = {874},
       number = {1},
          eid = {93},
        pages = {93},
          doi = {10.3847/1538-4357/ab020a},
archivePrefix = {arXiv},
       eprint = {1901.08160},
 primaryClass = {astro-ph.GA},
       adsurl = {https://ui.adsabs.harvard.edu/abs/2019ApJ...874...93B}
}

@ARTICLE{Izotov2007,
       author = {{Izotov}, Yuri I. and {Thuan}, Trinh X. and {Stasi{\'n}ska}, Gra{\.z}yna},
        title = "{The Primordial Abundance of $^{4}$He: A Self-consistent Empirical Analysis of Systematic Effects in a Large Sample of Low-Metallicity H II Regions}",
      journal = {\apj},
         year = 2007,
        month = jun,
       volume = {662},
       number = {1},
        pages = {15-38},
          doi = {10.1086/513601},
archivePrefix = {arXiv},
       eprint = {astro-ph/0702072},
 primaryClass = {astro-ph},
       adsurl = {https://ui.adsabs.harvard.edu/abs/2007ApJ...662...15I}
}

@ARTICLE{Comeron1997,
       author = {{Comeron}, F.},
        title = "{Dynamical evolution of wind-driven HII regions in strong density gradients.}",
      journal = {\aap},
         year = 1997,
        month = oct,
       volume = {326},
        pages = {1195-1214},
       adsurl = {https://ui.adsabs.harvard.edu/abs/1997A&A...326.1195C}
}

@ARTICLE{Henney2005,
       author = {{Henney}, W.~J. and {Arthur}, S.~J. and {Garc{\'\i}a-D{\'\i}az}, Ma. T.},
        title = "{Photoevaporation Flows in Blister H II Regions. I. Smooth Ionization Fronts and Application to the Orion Nebula}",
      journal = {\apj},
         year = 2005,
        month = jul,
       volume = {627},
       number = {2},
        pages = {813-833},
          doi = {10.1086/430593},
archivePrefix = {arXiv},
       eprint = {astro-ph/0504221},
 primaryClass = {astro-ph},
       adsurl = {https://ui.adsabs.harvard.edu/abs/2005ApJ...627..813H}
}

@ARTICLE{GRAVITYCollaboration2019,
       author = {{GRAVITY Collaboration} and {Abuter}, R. and {Amorim}, A. and {Baub{\"o}ck}, M. and {Berger}, J.~P. and {Bonnet}, H. and {Brandner}, W. and {Cl{\'e}net}, Y. and {Coud{\'e} Du Foresto}, V. and {de Zeeuw}, P.~T. and {Dexter}, J. and {Duvert}, G. and {Eckart}, A. and {Eisenhauer}, F. and {F{\"o}rster Schreiber}, N.~M. and {Garcia}, P. and {Gao}, F. and {Gendron}, E. and {Genzel}, R. and {Gerhard}, O. and {Gillessen}, S. and {Habibi}, M. and {Haubois}, X. and {Henning}, T. and {Hippler}, S. and {Horrobin}, M. and {Jim{\'e}nez-Rosales}, A. and {Jocou}, L. and {Kervella}, P. and {Lacour}, S. and {Lapeyr{\`e}re}, V. and {Le Bouquin}, J.-B. and {L{\'e}na}, P. and {Ott}, T. and {Paumard}, T. and {Perraut}, K. and {Perrin}, G. and {Pfuhl}, O. and {Rabien}, S. and {Rodriguez Coira}, G. and {Rousset}, G. and {Scheithauer}, S. and {Sternberg}, A. and {Straub}, O. and {Straubmeier}, C. and {Sturm}, E. and {Tacconi}, L.~J. and {Vincent}, F. and {von Fellenberg}, S. and {Waisberg}, I. and {Widmann}, F. and {Wieprecht}, E. and {Wiezorrek}, E. and {Woillez}, J. and {Yazici}, S.},
        title = "{A geometric distance measurement to the Galactic center black hole with 0.3\% uncertainty}",
      journal = {\aap},
         year = 2019,
        month = may,
       volume = {625},
          eid = {L10},
        pages = {L10},
          doi = {10.1051/0004-6361/201935656},
archivePrefix = {arXiv},
       eprint = {1904.05721},
 primaryClass = {astro-ph.GA},
       adsurl = {https://ui.adsabs.harvard.edu/abs/2019A&A...625L..10G}
}

@ARTICLE{Reid2019,
       author = {{Reid}, M.~J. and {Menten}, K.~M. and {Brunthaler}, A. and {Zheng}, X.~W. and {Dame}, T.~M. and {Xu}, Y. and {Li}, J. and {Sakai}, N. and {Wu}, Y. and {Immer}, K. and {Zhang}, B. and {Sanna}, A. and {Moscadelli}, L. and {Rygl}, K.~L.~J. and {Bartkiewicz}, A. and {Hu}, B. and {Quiroga-Nu{\~n}ez}, L.~H. and {van Langevelde}, H.~J.},
        title = "{Trigonometric Parallaxes of High-mass Star-forming Regions: Our View of the Milky Way}",
      journal = {\apj},
         year = 2019,
        month = nov,
       volume = {885},
       number = {2},
          eid = {131},
        pages = {131},
          doi = {10.3847/1538-4357/ab4a11},
archivePrefix = {arXiv},
       eprint = {1910.03357},
 primaryClass = {astro-ph.GA},
       adsurl = {https://ui.adsabs.harvard.edu/abs/2019ApJ...885..131R}
}

@ARTICLE{Peimbert1992,
       author = {{Peimbert}, M. and {Torres-Peimbert}, S. and {Ruiz}, M.~T.},
        title = "{The chemical composition of the galactic H II region M17.}",
      journal = {\rmxaa},
         year = 1992,
        month = oct,
       volume = {24},
        pages = {155-177},
       adsurl = {https://ui.adsabs.harvard.edu/abs/1992RMxAA..24..155P}
}

@ARTICLE{Singh2026,
       author = {{Singh}, Amrita and {Blanc}, Guillermo A. and {Kumari}, Nimisha and {M{\'e}ndez-Delgado}, J.~E. and {S{\'a}nchez}, Sebasti{\'a}n F. and {Morisset}, Christophe and {Congiu}, Enrico and {Kreckel}, Kathryn and {Roman-Lopes}, Alexandre and {Egorov}, Oleg and {Drory}, Niv and {Sankrit}, Ravi and {Mej{\'\i}a-Narv{\'a}ez}, Alfredo and {Egorova}, Evgeniya and {Jones}, Amy M. and {Bizyaev}, Dmitry and {Sattler}, Natascha and {Johnston}, Evelyn J. and {Minniti}, Dante and {Zerme{\~n}o}, Rodolfo de J. and {Fern{\'a}ndez-Trincado}, Jos{\'e} G. and {Kollmeier}, Juna A.},
        title = "{SDSS-V LVM: A Spatially Resolved Study of the Physical Conditions and the Chemical Abundance Discrepancy in the Lagoon Nebula (M 8)}",
      journal = {\apj},
         year = 2026,
        month = apr,
       volume = {1001},
       number = {2},
          eid = {238},
        pages = {238},
          doi = {10.3847/1538-4357/ae563a},
archivePrefix = {arXiv},
       eprint = {2603.22382},
 primaryClass = {astro-ph.GA},
       adsurl = {https://ui.adsabs.harvard.edu/abs/2026ApJ..1001..238S}
}

@ARTICLE{Cameron2023,
       author = {{Cameron}, Alex J. and {Katz}, Harley and {Rey}, Martin P. and {Saxena}, Aayush},
        title = "{Nitrogen enhancements 440 Myr after the big bang: supersolar N/O, a tidal disruption event, or a dense stellar cluster in GN-z11?}",
      journal = {\mnras},
         year = 2023,
        month = aug,
       volume = {523},
       number = {3},
        pages = {3516-3525},
          doi = {10.1093/mnras/stad1579},
archivePrefix = {arXiv},
       eprint = {2302.10142},
 primaryClass = {astro-ph.GA},
       adsurl = {https://ui.adsabs.harvard.edu/abs/2023MNRAS.523.3516C}
}

@ARTICLE{Yan2019,
       author = {{Yan}, Renbin and {Chen}, Yanping and {Lazarz}, Daniel and {Bizyaev}, Dmitry and {Maraston}, Claudia and {Stringfellow}, Guy S. and {McCarthy}, Kyle and {Meneses-Goytia}, Sofia and {Law}, David R. and {Thomas}, Daniel and {Falcon Barroso}, Jesus and {S{\'a}nchez-Gallego}, Jos{\'e} R. and {Schlafly}, Edward and {Zheng}, Zheng and {Argudo-Fern{\'a}ndez}, Maria and {Beaton}, Rachael L. and {Beers}, Timothy C. and {Bershady}, Matthew and {Blanton}, Michael R. and {Brownstein}, Joel and {Bundy}, Kevin and {Chambers}, Kenneth C. and {Cherinka}, Brian and {De Lee}, Nathan and {Drory}, Niv and {Galbany}, Llu{\'\i}s and {Holtzman}, Jon and {Imig}, Julie and {Kaiser}, Nick and {Kinemuchi}, Karen and {Liu}, Chao and {Luo}, A.-Li and {Magnier}, Eugene and {Majewski}, Steven and {Nair}, Preethi and {Oravetz}, Audrey and {Oravetz}, Daniel and {Pan}, Kaike and {Sobeck}, Jennifer and {Stassun}, Keivan and {Talbot}, Michael and {Tremonti}, Christy and {Waters}, Christopher and {Weijmans}, Anne-Marie and {Wilhelm}, Ronald and {Zasowski}, Gail and {Zhao}, Gang and {Zhao}, Yong-Heng},
        title = "{SDSS-IV MaStar: A Large and Comprehensive Empirical Stellar Spectral Library{\textemdash}First Release}",
      journal = {\apj},
         year = 2019,
        month = oct,
       volume = {883},
       number = {2},
          eid = {175},
        pages = {175},
          doi = {10.3847/1538-4357/ab3ebc},
archivePrefix = {arXiv},
       eprint = {1812.02745},
 primaryClass = {astro-ph.IM},
       adsurl = {https://ui.adsabs.harvard.edu/abs/2019ApJ...883..175Y}
}

@ARTICLE{Senchyna2024,
       author = {{Senchyna}, Peter and {Plat}, Adele and {Stark}, Daniel P. and {Rudie}, Gwen C. and {Berg}, Danielle and {Charlot}, St{\'e}phane and {James}, Bethan L. and {Mingozzi}, Matilde},
        title = "{GN-z11 in Context: Possible Signatures of Globular Cluster Precursors at Redshift 10}",
      journal = {\apj},
         year = 2024,
        month = may,
       volume = {966},
       number = {1},
          eid = {92},
        pages = {92},
          doi = {10.3847/1538-4357/ad235e},
archivePrefix = {arXiv},
       eprint = {2303.04179},
 primaryClass = {astro-ph.GA},
       adsurl = {https://ui.adsabs.harvard.edu/abs/2024ApJ...966...92S}
}

@ARTICLE{Sarbadhicary2026,
       author = {{Sarbadhicary}, Sumit K. and {Long}, Knox S. and {Raymond}, John C. and {Sankrit}, Ravi and {Egorov}, Oleg V. and {Roman-Lopes}, Alexandre and {Blanc}, Guillermo A. and {Gelfand}, Joseph D. and {Badenes}, Carles and {Drory}, Niv and {Fern{\'a}ndez-Trincado}, Jos{\'e} G. and {Garc{\'\i}a}, Pablo and {Johnston}, Evelyn J. and {Jones}, Amy M. and {Katkov}, Ivan Yu. and {Kreckel}, Kathryn and {Li}, Jing and {Mej{\'\i}a-Narv{\'a}ez}, Alfredo and {M{\'e}ndez-Delgado}, J. Eduardo and {Orozco-Duarte}, Rogelio and {Sanchez}, Sebastian and {Wong}, Tony and {SDSS-V LVM Collaboration}},
        title = "{SDSS-V LVM: Collisionless Shocks in the Supernova Remnant RCW86}",
      journal = {\apj},
         year = 2026,
        month = feb,
       volume = {998},
       number = {2},
          eid = {278},
        pages = {278},
          doi = {10.3847/1538-4357/ae3188},
archivePrefix = {arXiv},
       eprint = {2507.08257},
 primaryClass = {astro-ph.HE},
       adsurl = {https://ui.adsabs.harvard.edu/abs/2026ApJ...998..278S}
}

@ARTICLE{Sander2017,
       author = {{Sander}, A.~A.~C. and {Hamann}, W.-R. and {Todt}, H. and {Hainich}, R. and {Shenar}, T.},
        title = "{Coupling hydrodynamics with comoving frame radiative transfer. I. A unified approach for OB and WR stars}",
      journal = {\aap},
         year = 2017,
        month = jul,
       volume = {603},
          eid = {A86},
        pages = {A86},
          doi = {10.1051/0004-6361/201730642},
archivePrefix = {arXiv},
       eprint = {1704.08698},
 primaryClass = {astro-ph.SR},
       adsurl = {https://ui.adsabs.harvard.edu/abs/2017A&A...603A..86S}
}

@ARTICLE{Lefever2026,
       author = {{Lefever}, R.~R. and {Sander}, A.~A.~C. and {Bernini-Peron}, M. and {Gonz{\'a}lez-Tor{\`a}}, G. and {Hamann}, W.-R. and {Josiek}, J. and {Ramachandran}, V. and {Sch{\"o}sser}, E.~C. and {Todt}, H.},
        title = "{Dynamically consistent analysis of Galactic WN4b stars: Revised parameters and insights on Wolf─Rayet mass-loss treatments}",
      journal = {\aap},
         year = 2026,
        month = feb,
       volume = {707},
          eid = {A8},
        pages = {A8},
          doi = {10.1051/0004-6361/202558211},
archivePrefix = {arXiv},
       eprint = {2601.02498},
 primaryClass = {astro-ph.SR},
       adsurl = {https://ui.adsabs.harvard.edu/abs/2026A&A...707A...8L}
}

@ARTICLE{Groves2023,
       author = {{Groves}, B. and {Kreckel}, K. and {Santoro}, F. and {Belfiore}, F. and {Zavodnik}, E. and {Congiu}, E. and {Egorov}, O.~V. and {Emsellem}, E. and {Grasha}, K. and {Leroy}, A. and {Scheuermann}, F. and {Schinnerer}, E. and {Watkins}, E.~J. and {Barnes}, A.~T. and {Bigiel}, F. and {Dale}, D.~A. and {Glover}, S.~C.~O. and {Pessa}, I. and {Sanchez-Blazquez}, P. and {Williams}, T.~G.},
        title = "{The PHANGS-MUSE nebular catalogue}",
      journal = {\mnras},
         year = 2023,
        month = apr,
       volume = {520},
       number = {4},
        pages = {4902-4952},
          doi = {10.1093/mnras/stad114},
archivePrefix = {arXiv},
       eprint = {2301.03811},
 primaryClass = {astro-ph.GA},
       adsurl = {https://ui.adsabs.harvard.edu/abs/2023MNRAS.520.4902G}
}

@ARTICLE{Hunter2024,
       author = {{Hunter}, Deidre A. and {Elmegreen}, Bruce G. and {Madden}, Suzanne C.},
        title = "{The Interstellar Medium in Dwarf Irregular Galaxies}",
      journal = {\araa},
         year = 2024,
        month = sep,
       volume = {62},
       number = {1},
        pages = {113-155},
          doi = {10.1146/annurev-astro-052722-104109},
archivePrefix = {arXiv},
       eprint = {2402.17004},
 primaryClass = {astro-ph.GA},
       adsurl = {https://ui.adsabs.harvard.edu/abs/2024ARA&A..62..113H}
}

@ARTICLE{Sanchez2012,
       author = {{S{\'a}nchez}, S.~F. and {Kennicutt}, R.~C. and {Gil de Paz}, A. and {van de Ven}, G. and {V{\'\i}lchez}, J.~M. and {Wisotzki}, L. and {Walcher}, C.~J. and {Mast}, D. and {Aguerri}, J.~A.~L. and {Albiol-P{\'e}rez}, S. and {Alonso-Herrero}, A. and {Alves}, J. and {Bakos}, J. and {Bart{\'a}kov{\'a}}, T. and {Bland-Hawthorn}, J. and {Boselli}, A. and {Bomans}, D.~J. and {Castillo-Morales}, A. and {Cortijo-Ferrero}, C. and {de Lorenzo-C{\'a}ceres}, A. and {Del Olmo}, A. and {Dettmar}, R. -J. and {D{\'\i}az}, A. and {Ellis}, S. and {Falc{\'o}n-Barroso}, J. and {Flores}, H. and {Gallazzi}, A. and {Garc{\'\i}a-Lorenzo}, B. and {Gonz{\'a}lez Delgado}, R. and {Gruel}, N. and {Haines}, T. and {Hao}, C. and {Husemann}, B. and {Igl{\'e}sias-P{\'a}ramo}, J. and {Jahnke}, K. and {Johnson}, B. and {Jungwiert}, B. and {Kalinova}, V. and {Kehrig}, C. and {Kupko}, D. and {L{\'o}pez-S{\'a}nchez}, {\'A}. R. and {Lyubenova}, M. and {Marino}, R.~A. and {M{\'a}rmol-Queralt{\'o}}, E. and {M{\'a}rquez}, I. and {Masegosa}, J. and {Meidt}, S. and {Mendez-Abreu}, J. and {Monreal-Ibero}, A. and {Montijo}, C. and {Mour{\~a}o}, A.~M. and {Palacios-Navarro}, G. and {Papaderos}, P. and {Pasquali}, A. and {Peletier}, R. and {P{\'e}rez}, E. and {P{\'e}rez}, I. and {Quirrenbach}, A. and {Rela{\~n}o}, M. and {Rosales-Ortega}, F.~F. and {Roth}, M.~M. and {Ruiz-Lara}, T. and {S{\'a}nchez-Bl{\'a}zquez}, P. and {Sengupta}, C. and {Singh}, R. and {Stanishev}, V. and {Trager}, S.~C. and {Vazdekis}, A. and {Viironen}, K. and {Wild}, V. and {Zibetti}, S. and {Ziegler}, B.},
        title = "{CALIFA, the Calar Alto Legacy Integral Field Area survey. I. Survey presentation}",
      journal = {\aap},
         year = 2012,
        month = feb,
       volume = {538},
          eid = {A8},
        pages = {A8},
          doi = {10.1051/0004-6361/201117353},
archivePrefix = {arXiv},
       eprint = {1111.0962},
 primaryClass = {astro-ph.CO},
       adsurl = {https://ui.adsabs.harvard.edu/abs/2012A&A...538A...8S}
}

@ARTICLE{Gvaramadze2020,
       author = {{Gvaramadze}, V.~V.},
        title = "{WR6: A Rejuvenated Runaway Star}",
      journal = {Research Notes of the American Astronomical Society},
         year = 2020,
        month = dec,
       volume = {4},
       number = {12},
          eid = {213},
        pages = {213},
          doi = {10.3847/2515-5172/abceaf},
       adsurl = {https://ui.adsabs.harvard.edu/abs/2020RNAAS...4..213G}
}

@ARTICLE{Dsilva2022,
       author = {{Dsilva}, K. and {Shenar}, T. and {Sana}, H. and {Marchant}, P.},
        title = "{A spectroscopic multiplicity survey of Galactic Wolf-Rayet stars. II. The northern WNE sequence}",
      journal = {\aap},
         year = 2022,
        month = aug,
       volume = {664},
          eid = {A93},
        pages = {A93},
          doi = {10.1051/0004-6361/202142729},
archivePrefix = {arXiv},
       eprint = {2204.12518},
 primaryClass = {astro-ph.SR},
       adsurl = {https://ui.adsabs.harvard.edu/abs/2022A&A...664A..93D}
}

@ARTICLE{Deshmukh2024,
       author = {{Deshmukh}, K. and {Sana}, H. and {M{\'e}rand}, A. and {Bordier}, E. and {Langer}, N. and {Bodensteiner}, J. and {Dsilva}, K. and {Frost}, A.~J. and {Gosset}, E. and {Le Bouquin}, J. -B. and {Lefever}, R.~R. and {Mahy}, L. and {Patrick}, L.~R. and {Reggiani}, M. and {Sander}, A.~A.~C. and {Shenar}, T. and {Tramper}, F. and {Villase{\~n}or}, J.~I. and {Waisberg}, I.},
        title = "{Investigating 39 Galactic Wolf-Rayet stars with VLTI/GRAVITY: Uncovering a long-period binary desert}",
      journal = {\aap},
         year = 2024,
        month = dec,
       volume = {692},
          eid = {A109},
        pages = {A109},
          doi = {10.1051/0004-6361/202452352},
archivePrefix = {arXiv},
       eprint = {2409.15212},
 primaryClass = {astro-ph.SR},
       adsurl = {https://ui.adsabs.harvard.edu/abs/2024A&A...692A.109D}
}

@ARTICLE{Koenigsberger2020,
       author = {{Koenigsberger}, G. and {Schmutz}, W.},
        title = "{The nature of the companion in the Wolf-Rayet system EZ Canis Majoris}",
      journal = {\aap},
         year = 2020,
        month = jul,
       volume = {639},
          eid = {A18},
        pages = {A18},
          doi = {10.1051/0004-6361/201937305},
archivePrefix = {arXiv},
       eprint = {2005.06028},
 primaryClass = {astro-ph.SR},
       adsurl = {https://ui.adsabs.harvard.edu/abs/2020A&A...639A..18K}
}

@ARTICLE{Sanchez2025,
       author = {{S{\'a}nchez}, Sebasti{\'a}n F. and {Mej{\'\i}a-Narv{\'a}ez}, Alfredo and {Egorov}, Oleg V. and {Kreckel}, Kathryn and {Drory}, Niv and {Blanc}, Guillermo A. and {M{\'e}ndez-Delgado}, J. Eduardo and {Barrera-Ballesteros}, Jorge K. and {Ibarra-Medel}, Hector and {Bizyaev}, Dmitry and {Garc{\'\i}a}, Pablo and {Wofford}, Aida and {Lugo-Aranda}, Alejandra Z.},
        title = "{The SDSS-V Local Volume Mapper: Data Analysis Pipeline}",
      journal = {\aj},
         year = 2025,
        month = jan,
       volume = {169},
       number = {1},
          eid = {52},
        pages = {52},
          doi = {10.3847/1538-3881/ad93bb},
archivePrefix = {arXiv},
       eprint = {2411.09729},
 primaryClass = {astro-ph.IM},
       adsurl = {https://ui.adsabs.harvard.edu/abs/2025AJ....169...52S}
}

@ARTICLE{Hamann2019,
       author = {{Hamann}, W. -R. and {Gr{\"a}fener}, G. and {Liermann}, A. and {Hainich}, R. and {Sander}, A.~A.~C. and {Shenar}, T. and {Ramachandran}, V. and {Todt}, H. and {Oskinova}, L.~M.},
        title = "{The Galactic WN stars revisited. Impact of Gaia distances on fundamental stellar parameters}",
      journal = {\aap},
         year = 2019,
        month = may,
       volume = {625},
          eid = {A57},
        pages = {A57},
          doi = {10.1051/0004-6361/201834850},
archivePrefix = {arXiv},
       eprint = {1904.04687},
 primaryClass = {astro-ph.SR},
       adsurl = {https://ui.adsabs.harvard.edu/abs/2019A&A...625A..57H}
}

@ARTICLE{Egorov2023,
       author = {{Egorov}, Oleg V. and {Kreckel}, Kathryn and {Glover}, Simon C.~O. and {Groves}, Brent and {Belfiore}, Francesco and {Emsellem}, Eric and {Klessen}, Ralf S. and {Leroy}, Adam K. and {Meidt}, Sharon E. and {Sarbadhicary}, Sumit K. and {Schinnerer}, Eva and {Watkins}, Elizabeth J. and {Whitmore}, Brad C. and {Barnes}, Ashley T. and {Congiu}, Enrico and {Dale}, Daniel A. and {Grasha}, Kathryn and {Larson}, Kirsten L. and {Lee}, Janice C. and {M{\'e}ndez-Delgado}, J. Eduardo and {Thilker}, David A. and {Williams}, Thomas G.},
        title = "{Quantifying the energy balance between the turbulent ionised gas and young stars}",
      journal = {\aap},
         year = 2023,
        month = oct,
       volume = {678},
          eid = {A153},
        pages = {A153},
          doi = {10.1051/0004-6361/202346919},
archivePrefix = {arXiv},
       eprint = {2307.10277},
 primaryClass = {astro-ph.GA},
       adsurl = {https://ui.adsabs.harvard.edu/abs/2023A&A...678A.153E}
}

@article{Hayden-Pawson2022,
    title = {The {KLEVER} survey: nitrogen abundances at z   2 and probing the existence of a fundamental nitrogen relation},
    volume = {512},
    issn = {0035-8711},
    shorttitle = {The {KLEVER} survey},
    url = {https://ui.adsabs.harvard.edu/abs/2022MNRAS.512.2867H},
    doi = {10.1093/mnras/stac584},
    urldate = {2026-08-28},
    journal = {Monthly Notices of the Royal Astronomical Society},
    publisher = {OUP},
    author = {Hayden-Pawson, Connor and Curti, Mirko and Maiolino, Roberto and Cirasuolo, Michele and Belfiore, Francesco and Cappellari, Michele and Concas, Alice and Cresci, Giovanni and Cullen, Fergus and Kobayashi, Chiaki and Mannucci, Filippo and Marconi, Alessandro and Meneghetti, Massimo and Mercurio, Amata and Peng, Yingjie and Swinbank, Mark and Vincenzo, Fiorenzo},
    month = may,
    year = {2022},
    note = {ADS Bibcode: 2022MNRAS.512.2867H},
    pages = {2867--2889},
}

@article{Hunter2024a,
	title = {Testing kinematic distances under a realistic {Galactic} potential: {Investigating} systematic errors in the kinematic distance method arising from a non-axisymmetric potential},
	volume = {692},
	copyright = {https://creativecommons.org/licenses/by/4.0},
	issn = {0004-6361, 1432-0746},
	shorttitle = {Testing kinematic distances under a realistic {Galactic} potential},
	url = {https://www.aanda.org/10.1051/0004-6361/202450000},
	doi = {10.1051/0004-6361/202450000},
	urldate = {2026-09-08},
	journal = {Astronomy \& Astrophysics},
	author = {Hunter, Glen H. and Sormani, Mattia C. and Beckmann, Jan P. and Vasiliev, Eugene and Glover, Simon C. O. and Klessen, Ralf S. and Soler, Juan D. and Brucy, Noé and Girichidis, Philipp and Göller, Junia and Ohlin, Loke and Tress, Robin and Molinari, Sergio and Gerhard, Ortwin and Benedettini, Milena and Smith, Rowan and Hennebelle, Patrick and Testi, Leonardo},
	month = dec,
	year = {2024},
	pages = {A216},
}

@article{Delgado-Inglada2014,
	title = {Ionization correction factors for planetary nebulae - {I}. {Using} optical spectra},
	volume = {440},
	issn = {0035-8711},
	url = {https://ui.adsabs.harvard.edu/abs/2014MNRAS.440..536D},
	doi = {10.1093/mnras/stu341},
	urldate = {2025-11-26},
	journal = {Monthly Notices of the Royal Astronomical Society},
	publisher = {OUP},
	author = {Delgado-Inglada, Gloria and Morisset, Christophe and Stasińska, Grażyna},
	month = may,
	year = {2014},
	note = {ADS Bibcode: 2014MNRAS.440..536D},
	pages = {536--554},
}

@article{Garnett1992,
	title = {Electron temperature variations and the measurement of nebular abundances},
	volume = {103},
	doi = {10.1086/116146},
	journal = {The Astronomical Journal},
	author = {Garnett, Donald R},
	year = {1992},
	pages = {1330},
}
